\documentclass[mathpazo]{cicp}
\usepackage{algorithm}
\usepackage{algpseudocode}
\usepackage{float}
\usepackage[dvipsnames]{xcolor}
\usepackage{amsmath, bm}
\usepackage{braket}

\usepackage{indentfirst}
\usepackage{subfigure}
\usepackage{array}
\usepackage{multirow}
\usepackage{makecell}
\usepackage{booktabs}
\usepackage{lineno}

\usepackage{amsthm}

\usepackage[
    colorlinks=false,
    linkcolor=black,
    anchorcolor=black,
    citecolor=black,
    urlcolor=black
]{hyperref}
\usepackage{cleveref}

\usepackage{geometry}
\usepackage{tikz}
\usetikzlibrary{arrows.meta,positioning,calc}

\newcommand{\dd}{\mathrm{d}}
\newcommand{\ii}{\mathrm{i}}
\newcommand{\ee}{\mathrm{e}}
\newcommand{\kb}[2]{|#1\rangle\langle #2|}

\begin{document}

\title{A unified quantum framework for the reducible Korteweg--de Vries equations via inverse scattering}

\author[Chen L Y et~al.]
{Leyu Chen\affil{1,2}, Jiaming Sun\affil{1}, Jinhao Yuan\affil{1,2}, Yuyan Ye\affil{1}, Tiegang Liu\affil{1,2,3}, Jin-Peng Liu\affil{4,5,6}, Zhen Wang\affil{1}, and Kun Wang\affil{1,2,3}\comma\corrauth}

\address{
    \affilnum{1}\ School of Mathematical Sciences, Beihang University, Beijing 100191, P.R. China. \\
    \affilnum{2}\ LMIB, Beihang University, Beijing 100191, P.R. China. \\
    \affilnum{3}\ International Research Center for Mathematics and Interdisciplinary Sciences, Hangzhou International Innovation Institute of Beihang University, Hangzhou 311115, P.R. China. \\
    \affilnum{4}\ Yau Mathematical Sciences Center, Tsinghua University, Beijing 100084, P.R. China. \\
    \affilnum{5}\ Institute for Applied Mathematics, Tsinghua University, Beijing 100084, P.R. China. \\
    \affilnum{6}\ Beijing Institute of Mathematical Sciences and Applications, Beijing 101408, P.R. China.
}

\emails{
    {\tt wangkun@buaa.edu.cn} (K.~Wang).
}

\begin{abstract}

This paper develops a unified quantum framework for reducible variable-coefficient Korteweg--de Vries (KdV) equations via inverse scattering.
A change of variables reduces these equations to the standard KdV equation, whose solution can be mapped back to the original physical field.
For the standard KdV equation, the reference field is mapped to scattering data by solving a Lippmann--Schwinger equation via the quantum singular value transformation (QSVT).
After decoupled linear time evolution, the field is reconstructed by solving a differentiated Marchenko equation via QSVT.
This exact spectral evolution avoids iterative time marching and offers a potential advantage for long-time simulations.
We establish a finite-grid error bound and estimate the computational complexity of the quantum algorithm.
Numerical results from small-scale circuit tests to large-grid simulations confirm the accuracy of the framework.
The framework combines inverse scattering with quantum linear solvers and offers a route to quantum simulation of nonlinear waves in other integrable systems.

\end{abstract}

\maketitle

\section{Introduction}

The Korteweg--de Vries (KdV) equation is a canonical model of nonlinear dispersive waves, describing long-wave propagation in shallow water and a broad range of weakly nonlinear, dispersive media~\cite{korteweg_1895_on,grimshaw_1979_slowly}.
The balance between nonlinearity and dispersion supports solitons that propagate without change of form and survive collisions with only a phase shift~\cite{zabusky_1965_interaction}, and under a generic localized initial profile these solitons coexist with dispersive radiation~\cite{grunert_2009_long-time}.
When the background medium varies in time or space---a slowly modulated channel depth or bottom topography~\cite{johnson_1973_on}, a stretching or contracting background~\cite{chan_1989_nonpropagating}, or a combination with gain, damping and advection~\cite{joshi_1987_painleve}---the model acquires variable coefficients, giving rise to a family of variable-coefficient KdV equations.
Accurate long-time simulations of these models are expensive: classical time-marching accumulates discretization error at each step, and the cost grows rapidly with the required resolution and evolution time~\cite{kassam_2005_fourth-order}.

\begin{figure}[t]\centering
\includegraphics[width=\textwidth]{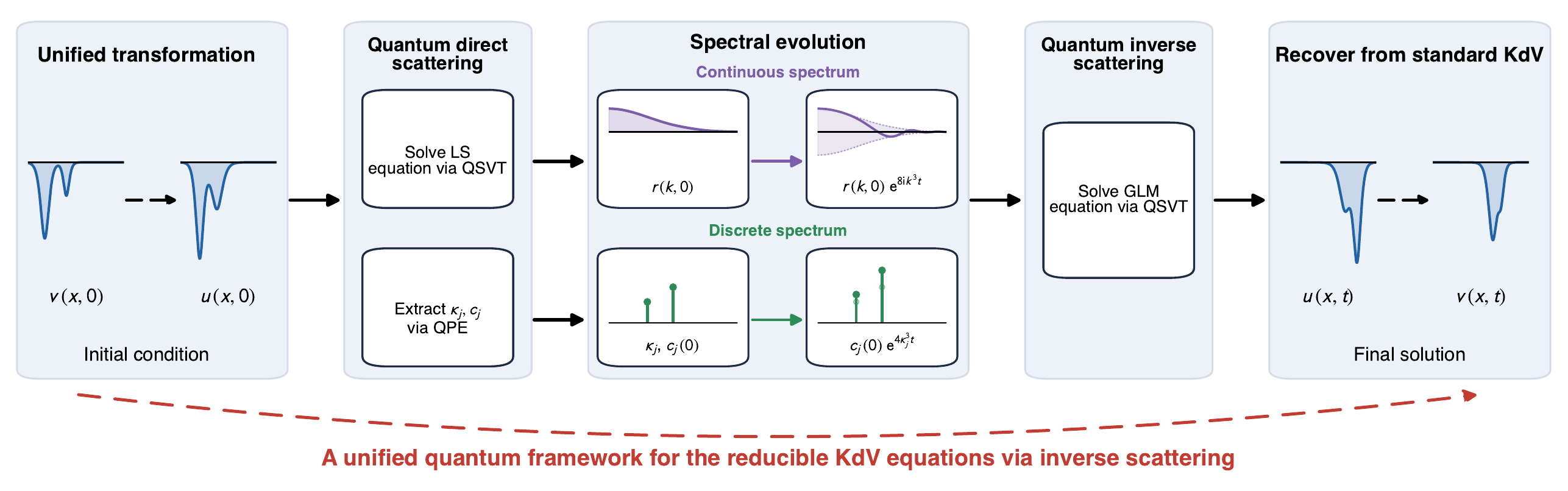}
\caption{Overview of the unified quantum framework for the reducible KdV equations via inverse scattering, from the physical initial profile $v(x,0)$ to the reference field $u$ and back to the physical field $v(x,t)$ through quantum direct scattering, spectral evolution and inverse scattering.}
\label{fig:overview}
\end{figure}

Quantum computing~\cite{feynman_1982_simulating,deutsch_1985_quantum,nielsen_2010_quantum}, an emerging computational paradigm, offers the potential for large-scale scientific computation and has demonstrated quantum advantage over classical computing including integer factorization and cryptography~\cite{shor_1997_polynomial-time,hallgren_2007_polynomial-time,bennett_2014_quantum}, linear system solving~\cite{harrow_2009_quantum,childs_2017_quantum,gilyen_2019_quantum,subasi_2019_quantum,lin_2020_optimal,costa_2022_optimal}, and quantum system simulation~\cite{lloyd_1996_universal,alan_2005_simulated,buluta_2009_quantum,georgescu_2014_quantum}.
For linear partial differential equations, systematic frameworks such as the linear combination of Hamiltonian simulation~\cite{an_2023_linear,low_2025_optimal,an_2026_quantum} have numerous emerging applications~\cite{yang_2025_circuit-efficient,lu_2025_infinite-dimensional,meng_2026_toward,chen_2026_quantum,liang_2026_structure-preserving}; Schr\"{o}dingerization~\cite{jin_2023_quantum,jin_2024_quantum,jin_2024_analog} also provides efficient quantum simulation~\cite{jin_2024_quantum_2,jin_2024_quantum_3,jin_2024_quantum_4,jin_2025_quantum,jin_2026_quantum}.
Nonlinear partial differential equations, however, pose a formidable challenge: standard quantum circuits implement linear unitary operations, whereas nonlinear dynamics are not directly unitary~\cite{tennie_2025_quantum}.

To resolve this mismatch, numerous strategies have been developed.
One route lifts the nonlinear dynamics into a higher-dimensional linear space amenable to quantum evolution, including Carleman linearization~\cite{liu_2021_efficient,sanavio_2024_three,gonzalez-conde_2025_quantum,wu_2025_quantum}, the Koopman operator~\cite{giannakis_2022_embedding,zhang_2025_data-driven}, the Liouville equation~\cite{jin_2023_time,succi_2024_ensemble}, the Schr\"{o}dinger-Pauli equation~\cite{meng_2023_quantum,meng_2024_simulating}, the homotopy analysis method~\cite{xue_2025_quantum,bharadwaj_2025_quantum,choi_2026_lindbladian,yuan_2026_quantum} and quantum lattice-gas models~\cite{yepez_2001_quantum}; the lift yields a systematic quantum representation at the cost of increased dimensionality, truncation overhead and accumulated error.
The other route keeps the original dimension and interleaves quantum linear-algebra subroutines with classical feedback or variational optimization~\cite{lubasch_2020_variational,leong_2022_variational,bharadwaj_2023_hybrid}; in exchange it incurs time-stepping error, repeated measurements, optimization instability and degraded long-time accuracy.

For the KdV equation in particular, quantum algorithms have been proposed for various aspects, including quantum lattice-gas representations of classical solitons~\cite{vahala_2003_quantum}, classical--quantum simulations of single and multiple solitons~\cite{staino_2025_classical-quantum}, quantum algorithms for shocks and traveling waves~\cite{basu_2025_on}, explicit oracle circuits~\cite{gaitan_2024_circuit}, quantum finite-difference solvers~\cite{chagneau_2023_quantum} and linearizations based on Carleman embedding~\cite{wu_2025_quantum} and homotopy analysis~\cite{xue_2025_quantum,yuan_2026_quantum}.
Despite this progress, these approaches leave room for improvement in the respects noted above: they accumulate error with the evolution time, incur repeated measurement overhead, or rely on structures that do not exploit the integrability of KdV.

This work therefore develops a quantum approach to the KdV equation via inverse scattering, building on the framework introduced for the nonlinear Schr\"odinger equation~\cite{zhu_2026_quantum}.
Because KdV is integrable~\cite{gardner_1967_method,lax_1968_integrals}, its nonlinear dynamics in physical space map to a linear, decoupled evolution of scattering data in an auxiliary spectral space, from which the standard solution is reconstructed by the Marchenko equation~\cite{ablowitz_1981_solitons,chadan_1989_inverse}.
Moreover, an equivalence-transformation theory shows that four variable-coefficient subclasses reduce to the standard KdV equation under suitable coefficient conditions~\cite{winternitz_1992_allowed,vaneeva_2013_group,vaneeva_2017_equivalence}, so a single direct-scattering and reconstruction pipeline serves them all.
Following this framework, summarized in Fig.~\ref{fig:overview}, we solve the outgoing Lippmann--Schwinger equation by QSVT to obtain the right reflection coefficient~\cite{lippmann_1950_variational}, extract the bound states by quantum phase estimation with amplitude amplification~\cite{brassard_2002_quantum}, evolve the scattering data by an exactly decomposed cubic-phase circuit, and reconstruct the field by a two-stage QSVT inversion of the differentiated Marchenko equation.
We provide explicit tabulated block encodings for both systems, stencil-free field recovery, a finite-grid output guarantee linking field accuracy to oracle and measurement precision, and an analysis of computational cost and conditional quantum advantage.
Numerical experiments validate the framework through a constructive small-grid closed loop and five standard KdV reference cases spanning soliton, radiation, mixed and near-threshold spectra.

This paper is organized as follows.
Section~\ref{sec:unified-en} presents the standard KdV equation and the unified reduction of the four variable-coefficient subclasses.
Section~\ref{sec:classical} reviews classical inverse scattering.
Section~\ref{sec:quantum} develops the quantum framework for the full pipeline.
Section~\ref{sec:complexity} analyzes the computational error and complexity.
Section~\ref{sec:numerics} validates the effectiveness of
the proposed quantum framework through numerical simulations, and Section~\ref{sec:conclusion} concludes with future directions.

\section{Unified reduction of variable-coefficient KdV equations to the standard KdV equation}
\label{sec:unified-en}

In this section, we introduce the standard KdV equation and four reducible variable-coefficient subclasses, and define a unified transformation that maps each subclass to the standard equation.

\subsection{The standard KdV equation and the unified reduction}
\label{sec:unified-eq}

Consider the standard KdV equation~\cite{korteweg_1895_on} on the real line in the normalization
\begin{equation}
  u_t - 6 u u_x + u_{xxx} = 0, \qquad u(x,0) = u_0(x)\ \text{rapidly decaying}.
  \label{eq:kdv}
\end{equation}
Throughout, ``rapidly decaying'' is understood in the precise sense of the Faddeev condition \cite{gardner_1967_method,ablowitz_1981_solitons,teschl_2000_jacobi} for a profile $\phi$,
\begin{equation}
 \int_{\mathbb R}(1+|s|)\,|\phi(s)|\,\dd s<\infty .
 \label{eq:faddeev-standard}
\end{equation}

Next we introduce the unified equation from which all four subclasses are obtained:
\begin{equation}
  v_t - 6\,b(t)g(t)\,v\,Qv + b(t)\,Q^3v + \left(\frac{g'(t)}{g(t)} + 2c(t)\right)v
  + \left(c(t)\,\chi(x) + \delta(t)\right)\,Qv = 0 .
  \label{eq:unified-eq}
\end{equation}
Here $Q = q(x)\partial_x$ with $q$ time-independent and $g(t) \neq 0$, and the derived quantities are
\begin{equation}
    \chi(x) = \int_0^x q^{-1}(s)\,\dd s, \qquad
  \sigma(t) = \ee^{-\int_0^t c(s)\dd s},\qquad
  d(t) = \int_0^t \sigma(s)\,\delta(s)\,\dd s,\qquad
  \tau(t) = \int_0^t b(s)\,\sigma(s)^3\,\dd s .
  \label{eq:unified-sdt}
\end{equation}
Here $\chi$ is the effective spatial coordinate, $\sigma$ the amplitude renormalization, $d$ the transport shift, and $\tau$ the effective time of the reference evolution.
The unified equation is assembled from the common point-transformation structure of the subclasses~\cite{vaneeva_2013_group,joshi_1987_painleve}, and specializes to each subclass under the coefficient assignments of Table~\ref{tab:classes}.

\begin{proposition}[Pullback of a standard KdV solution]
\label{prop:reduction}
Assume real, sufficiently smooth coefficients on a time interval $I$ containing $0$, with $g\ne0$, $0<\sigma<\infty$, $q\in C^2(\mathbb R)$ strictly positive, and $\chi(\pm\infty)=\pm\infty$.
Let $u$ be a sufficiently smooth solution of Eq.~\eqref{eq:kdv} on $\tau(I)$ whose initial value satisfies the Faddeev condition \eqref{eq:faddeev-standard}.
Then
\begin{equation}
  v(x,t)=\frac{\sigma(t)^2}{g(t)}u\left(\sigma(t)\chi(x)-d(t),\tau(t)\right)
  \label{eq:unified-sol}
\end{equation}
solves Eq.~\eqref{eq:unified-eq} with reference initial value $u_0(X)=g(0)v_0(\chi^{-1}(X))$.
Since $\dd X=\dd x/q(x)$ along $X=\chi(x)$, the required Faddeev scattering condition for the physical initial value can be written as
\begin{equation}
 \int_{\mathbb R}(1+|\chi(x)|)|g(0)v_0(x)|\frac{\dd x}{q(x)}<\infty.
 \label{eq:transformed-faddeev}
\end{equation}
\end{proposition}

\begin{proof}
Set $A=\sigma^2/g$ and $X=\sigma\chi-d$.
Then $A'/A=-2c-g'/g$, $X_t=-c\sigma\chi-\sigma\delta$, $QX=\sigma$, and $\tau'=b\sigma^3$.
Once these terms cancel, the residual is
\begin{equation}
 \mathcal P[v]=\frac{b\sigma^5}{g}(u_\tau-6uu_X+u_{XXX})=0,
 \label{eq:pullback-residual}
\end{equation}
where $\mathcal P$ denotes the left-hand side of Eq.~\eqref{eq:unified-eq}.
\end{proof}

\begin{remark}
For the time mapping of Proposition~\ref{prop:reduction}, the construction permits $b$ to vanish and change sign, so that $\tau$ need not be monotone; global invertibility of the time coordinate then requires an additional monotonicity assumption.
We accordingly always evaluate $\tau(t)$ rather than invert $t(\tau)$.
For the spatial mapping, the global-invertibility condition $\chi(\pm\infty)=\pm\infty$ ensures that the coordinate change covers the whole line.
However, this by itself does not imply the integrability condition (Eq.~\eqref{eq:transformed-faddeev}), which must still be verified for the physical initial data.
\end{remark}

For the standard KdV equation, Eq.~\eqref{eq:unified-eq} reduces to the identity map ($b=g=1$, $c=\delta=0$, $q=1$, hence $\sigma=1$, $d=0$, $\tau=t$).
Table~\ref{tab:classes} summarizes the coefficient assignments for the four subclasses, which are detailed below.

\begin{table}[htbp]
\centering\small
\caption{Coefficient choices for Eq.~\eqref{eq:unified-eq}; each subclass admits the solution representation in Eq.~\eqref{eq:unified-sol}.}
\label{tab:classes}
\begin{tabular}{@{}llllll@{}}
\toprule
Subclass & $b(t)$ & $g(t)$ & $c(t)$ & $\delta(t)$ & $q(x)$ \\
\midrule
I: common time modulation (Sec.~\ref{sec:class-coef-time}) & $a(t)$ & $1$ & $0$ & $0$ & $1$ \\
II: compatible time-dependent coefficients (Sec.~\ref{sec:class-general}) & $\beta$ & $\alpha/(6\beta)$ & $0$ & $\delta(t)$ & $1$ \\
III: non-isospectral stretching (Sec.~\ref{sec:class-stretch}) & $1$ & $1$ & $c(t)$ & $0$ & $1$ \\
IV: spatial reparametrization (Sec.~\ref{sec:class-spatial}) & $1$ & $1$ & $0$ & $0$ & $q>0$ \\
\bottomrule
\end{tabular}
\end{table}

\subsection{Class I: common time modulation}
\label{sec:class-coef-time}
Slowly varying solitary waves have been studied using KdV equations with variable coefficients~\cite{grimshaw_1979_slowly}. We first consider the special case in which one function $a(t)$ multiplies both the nonlinear and dispersive terms,
\begin{equation}
  v_t + a(t)\,(-6vv_x + v_{xxx}) = 0,
  \label{eq:class1}
\end{equation}
where $\tau_1'(t)=a(t)$ is the effective-time rate.
A change in the sign of $a$ reverses the direction in which the standard KdV flow is traversed.
The model reduces exactly to the standard KdV equation via
\begin{equation}
    v(x,t) = u(x,\tau_1(t)), \qquad \tau_1(t) = \int_0^t a(s)\,\dd s,
    \label{eq:class1-map}
\end{equation}
where $u$ solves Eq.~\eqref{eq:kdv}.

\subsection{Class II: compatible time-dependent coefficients}
\label{sec:class-general}

A background medium that gains or loses energy and transports the wave with a mean current motivates KdV equations with time-dependent gain, damping and transport~\cite{grimshaw_1979_slowly}.
Allowing the nonlinear, dispersive, zeroth-order and transport terms to have independent time-dependent coefficients yields
\begin{equation}
  v_t-\alpha(t)\,vv_x+\beta(t)\,v_{xxx}+\gamma(t)\,v+\delta(t)\,v_x=0,
  \label{eq:class2}
\end{equation}
where $\gamma$ controls amplitude change and $\delta$ controls transport.
Classical equivalence theory shows that a point transformation reduces such an equation to the standard KdV equation only within a distinguished coefficient subfamily~\cite{vaneeva_2013_group,joshi_1987_painleve}.
For Eq.~\eqref{eq:class2}, this subfamily is characterized by the compatibility conditions
\begin{equation}
  \alpha=6\beta g,\qquad g'=\gamma g,\qquad g\ne0,
  \label{eq:class2-compat}
\end{equation}
and we consider this maximal reducible subfamily within the zero-background point transformations of the form of Eq.~\eqref{eq:class2-map}, rather than arbitrary coefficients.
The ratio $\alpha/(6\beta)$ in Table~\ref{tab:classes} is used only where $\beta\ne0$; when $\alpha$ and $\beta$ vanish simultaneously, $g$ is defined independently by $g'=\gamma g$ rather than by the ratio.
Under the compatibility conditions of Eq.~\eqref{eq:class2-compat}, the reduction to the standard KdV equation reads
\begin{equation}
  v(x,t)=\frac{1}{g(t)}\,u\bigl(x-d(t),\tau_2(t)\bigr),\qquad
  g(t)=g(0)\ee^{\int_0^t\gamma(s)\,\dd s},\qquad
  d(t)=\int_0^t\delta(s)\,\dd s,\qquad
  \tau_2(t)=\int_0^t\beta(s)\,\dd s,
  \label{eq:class2-map}
\end{equation}
where $u$ solves Eq.~\eqref{eq:kdv}, and $g(0)=\alpha(0)/(6\beta(0))$ when $\beta(0)\ne0$.
The gain factor $g$ removes gain or damping, the moving coordinate $x-d$ removes transport, and $\tau_2$ acts as an effective dispersion clock.

\subsection{Class III: non-isospectral stretching}
\label{sec:class-stretch}

Variable-coefficient KdV equations can also have a time-dependent physical spectrum~\cite{chan_1989_nonpropagating}. A uniform stretching of the reference spatial coordinate leads to the non-isospectral model
\begin{equation}
  v_t - 6vv_x + v_{xxx} + c(t)\,(xv_x + 2v) = 0,
  \label{eq:class3}
\end{equation}
in which the spectral parameters of the associated Schr\"odinger operator drift according to $\lambda_t = -2c\lambda$ instead of remaining constant.
The model reduces to the standard KdV equation via
\begin{equation}
  v(x,t) = \sigma(t)^2\,u\bigl(\sigma(t)x, \tau_3(t)\bigr),\qquad
  \sigma(t) = \ee^{-\int_0^t c(s)\,\dd s},\qquad
  \tau_3(t) = \int_0^t \sigma(s)^3\,\dd s.
  \label{eq:class3-map}
\end{equation}
For each spectral index $\mu$, the physical wavenumber $k_\mu(t)=\sigma(t)p_\mu$ drifts while its reference label $p_\mu$ remains frozen.

\subsection{Class IV: spatial reparametrization}
\label{sec:class-spatial}

Variable topography motivates KdV models with spatially varying coefficients~\cite{grimshaw_1979_slowly,johnson_1973_on}.
Here we prescribe a spatial coordinate change and obtain an exactly reducible equation
\begin{equation}
  v_t - 6\,q(x)\,v\,v_x + \bigl(q(x)\partial_x\bigr)^3 v = 0,
  \label{eq:class4}
\end{equation}
which follows from Eq.~\eqref{eq:unified-eq} with $b=g=1$, $c=\delta=0$, and $Q=q(x)\partial_x$, where $q(x)>0$ is time-independent and fixes the spatial scale through $\chi'=1/q$.
The reduction to the standard KdV equation reads
\begin{equation}
  v(x,t) = u\bigl(\chi(x), t\bigr),\qquad
  \chi(x)=\int_0^x q^{-1}(s)\,\dd s,\qquad \chi(\pm\infty)=\pm\infty,
  \label{eq:class4-map}
\end{equation}
where $u$ solves Eq.~\eqref{eq:kdv} and $\chi$ is the effective spatial coordinate; unlike the third subclass, no spectral deformation is introduced.

\section{Classical inverse scattering for the standard KdV equation}
\label{sec:classical}

In this section, we present the classical inverse scattering transform for the standard KdV equation, Eq.~\eqref{eq:kdv}: the direct transform maps real decaying initial data to scattering data, whose linear evolution feeds the Marchenko reconstruction~\cite{gardner_1967_method,lax_1968_integrals,ablowitz_1981_solitons,novikov_1984_theory}.

The starting point is the Lax pair representation of Eq.~\eqref{eq:kdv}, namely the operator identity $\mathcal L_t=[\mathcal B,\mathcal L]$ with
\begin{equation}
  \mathcal L(t) = -\partial_x^2 + u(x,t), \qquad
  \mathcal B = -4\partial_x^3 + 6u\,\partial_x + 3u_x,
  \label{eq:laxpair}
\end{equation}
the flow of which is isospectral.
The direct scattering transform maps $u_0$ to the scattering data of $\mathcal L$.

\subsection{Direct scattering transform}

Treating $u_0$ as the potential of the stationary Schr\"odinger operator $\mathcal L$, the spectral problem $\mathcal{L}\psi = \lambda\psi$ on the line yields two kinds of spectral data: a continuous spectrum $\lambda = k^2 > 0$ of scattering states, and a discrete spectrum of finitely many eigenvalues $\lambda_j = -\kappa_j^2 < 0$ corresponding to $N_s$ bound states~\cite{wang_2024_number}.

Beginning with the continuous spectrum, for a plane wave incident from $+\infty$, the right-incident scattering state $\psi_R(x,k)$ solves $\mathcal L\psi_R=k^2\psi_R$ with unit incident amplitude and asymptotics
\begin{equation}
  \psi_R(x,k) \sim \begin{cases}
    t(k)\,\ee^{-\ii kx}, & x\to-\infty,\\
    \ee^{-\ii kx}+r_R(k)\,\ee^{\ii kx}, & x\to+\infty.
  \end{cases}
  \label{eq:scattering-asymptotics}
\end{equation}
With the Jost convention $f_\pm(x,k)\sim \ee^{\pm\ii kx}$ as $x\to\pm\infty$, this state can be written as $\psi_R=t(k)f_-(x,k)$~\cite{grunert_2009_long-time}.
Here $r_R(k)$ and $t(k)$ denote the reflection and transmission coefficients, with reflected and transmitted flux fractions $|r_R(k)|^2$ and $|t(k)|^2$; throughout, we write $r=r_R$ unless a side is indicated.
The left-incident scattering state $\psi_L=t(k)f_+(x,k)$ has asymptotics
\begin{equation}
    \psi_L(x,k) \sim \begin{cases}
    \ee^{\ii kx}+r_L(k)\,\ee^{-\ii kx}, & x\to-\infty,\\
    t(k)\,\ee^{\ii kx}, & x\to+\infty.
  \end{cases}
\end{equation}
For a real potential, probability-flux conservation reads $|t(k)|^2+|r_R(k)|^2=1$, and analogously on the left.
For each incidence direction, the reality of the potential gives
\begin{equation}
 r_{R,L}(-k)=\overline{r_{R,L}(k)}.
 \label{eq:reality}
\end{equation}
Thus the data at negative wavenumbers are determined by those at positive wavenumbers for the same incidence direction.

Each bound state determines a soliton with speed $4\kappa_j^2$ and depth $2\kappa_j^2$ measured below the zero background in the sign convention of Eq.~\eqref{eq:kdv}.
The norming constant determines the position of an isolated soliton.
Let $\phi_j=f_+(\cdot,\ii\kappa_j)$ with $\lim_{x\to+\infty}\ee^{\kappa_jx}\phi_j(x)=1$. The right norming constant is
\begin{equation}
  c_j = c_{R,j} = \left(\int_{-\infty}^{\infty} |\phi_j|^2\,\dd x\right)^{-1/2},
  \label{eq:norming}
\end{equation}
so that, e.g., $c_j^2 = 2\kappa_j\,\ee^{2\kappa_j x_0}$ for a one-soliton potential centered at $x_0$.
The left norming constant $c_{L,j}$ is defined analogously for the mirrored potential $u_{\rm mir}(x)=u_0(-x)$, whose right-scattering data are the left data of $u_0$.
Numerically, the eigenvalues $\{\kappa_j\}$ and their norming constants $\{c_j\}$ can be computed efficiently by classical methods such as Chebyshev collocation or contour-based methods~\cite{trefethen_2000_spectral,trogdon_2016_riemann,prins_2022_reliable}.

The direct transform is a global, nonlinear map: each value $r(k)$ depends on the entire profile $u_0$, and the scattering data of a sum of profiles do not superpose.
For real initial potentials satisfying Eq.~\eqref{eq:faddeev-standard}, the right scattering data $\{r_R(k),\kappa_j,c_{R,j}\}$ uniquely determine $u_0$.

Note that the spectral problem $\mathcal L\psi=k^2\psi$ is equivalent to the first-order transfer system $\Psi'=M(x)\Psi$ with $\Psi=(\psi,\psi_x)^{\mathsf T}$ at $t=0$ and
\begin{equation}
 M(x)=\begin{pmatrix}0&1\\ u_0(x)-k^2&0\end{pmatrix}.
 \label{eq:transfer}
\end{equation}
If $M$ were anti-Hermitian, the path-ordered spatial propagation $\exp(\int M\,\dd x)$ would be unitary and the transfer system could be integrated directly, as is possible for the Zakharov--Shabat system~\cite{zakharov_1972_exact}.
For the KdV equation, however, $M$ is real but neither Hermitian nor anti-Hermitian, so its transfer matrices are not unitary and direct propagation preserves no natural norm.
We therefore take a different route: the self-adjointness of $\mathcal L$ guarantees a real spectrum and a well-defined outgoing Green's function, and the spectral problem is recast as an integral equation of Lippmann--Schwinger (LS) type~\cite{lippmann_1950_variational}.
For $k>0$, the right-incident state solves the outgoing LS equation
\begin{equation}
  \psi_R(x,k)=\ee^{-\ii kx}+\int G_0(x-s;k)u_0(s)\psi_R(s,k)\,\dd s,
  \qquad G_0(x;k)=\frac{\ee^{\ii k|x|}}{2\ii k},
  \label{eq:ls}
\end{equation}
with reflection coefficient
\begin{equation}
  r_R(k)=\frac{1}{2\ii k}\int \ee^{-\ii kx}u_0(x)\psi_R(x,k)\,\dd x.
  \label{eq:rk-classical}
\end{equation}
Left incidence uses the same outgoing Green's function, with $\ee^{\ii kx}$ in both the incident wave and the extraction integral.
In particular, $u_0=0$ gives exactly the prescribed incident wave and zero reflection on both sides.
Classically, the LS system is discretized into a dense linear system and solved directly~\cite{atkinson_1997_the}, or integrated as the Jost ordinary differential equation~\cite{osborne_1991_nonlinear,grudsky_2023_realization}.

\subsection{Spectral time evolution}

After the direct scattering transform, we obtain the initial scattering data $\{r(k,0),\kappa_j,c_j(0)\}$, whose time evolution is decoupled and linear:
\begin{equation}
\begin{aligned}
 r(k,t) &= r(k,0)\,\ee^{8\ii k^3 t}, & c_j(t) &= c_j(0)\,\ee^{4\kappa_j^3 t},\\
 r_L(k,t) &= r_L(k,0)\,\ee^{-8\ii k^3t}, & c_{L,j}(t) &= c_{L,j}(0)\,\ee^{-4\kappa_j^3t},
\end{aligned}
\label{eq:evolution}
\end{equation}
with $\kappa_j$ fixed throughout.
The signs follow from $\mathcal{B} \ee^{\pm\ii kx}=\pm4\ii k^3 \ee^{\pm\ii kx}$ at infinity, since the incident amplitude is held fixed.

\begin{remark}[Translation of the scattering data]
For a translated potential $\Phi_d(x)=\Phi(x-d)$,
\begin{equation}
 r_{R,d}=\ee^{-2\ii kd}r_R,\quad r_{L,d}=\ee^{2\ii kd}r_L,\qquad
 c_{R,j,d}=\ee^{\kappa_jd}c_{R,j},\quad c_{L,j,d}=\ee^{-\kappa_jd}c_{L,j}.
 \label{eq:translation-contract}
\end{equation}
Thus spatial translation acts diagonally on the scattering data, with opposite signs for right and left incidence reflecting the two propagation directions and real factors for the norming constants reflecting bound-state localization.
In class~II the translation is already built into the reference-coordinate map $x=X+d$; applying the factors of Eq.~\eqref{eq:translation-contract} on top of it would double-count the shift.
\end{remark}

\subsection{Reconstruction by the Marchenko equation}
\label{sec:ist}

Once the scattering data $\{r(k,t),\kappa_j,c_j(t)\}$ have been obtained from the direct transform and evolved according to Eq.~\eqref{eq:evolution}, the standard solution can be reconstructed from the Gelfand--Levitan--Marchenko equation~\cite{chadan_1989_inverse} determined by the right scattering data.
With $y\ge0$ measured from the reconstruction point $x$, this is a scalar Fredholm integral equation of the second kind~\cite{atkinson_1997_the} for the transformation kernel $K(x,y)$:
\begin{equation}
  K(x,y) + \int_0^{\infty} K(x,z)\,F(2x+y+z)\,\dd z = -F(2x+y),\qquad y\ge 0,
  \label{eq:glm}
\end{equation}
with the kernel assembled from the evolved scattering data,
\begin{equation}
  F(s) = \frac{1}{2\pi}\int_{-\infty}^{\infty} r(k,t)\,\ee^{\ii k s}\,\dd k
  + \sum_{j=1}^{N_s} c_j^2(t)\,\ee^{-\kappa_j s}.
  \label{eq:kernel}
\end{equation}
The solution of Eq.~\eqref{eq:kdv} is then recovered by
\begin{equation}
    u(x,t) = -2\,\frac{\dd}{\dd x}K(x,0).
    \label{eq:glm-recovery}
\end{equation}

The two contributions to the kernel have direct physical meaning: the continuous part is the inverse Fourier transform of the evolved reflection coefficient and reconstructs the dispersive radiation, while the discrete part is a sum of exponentials that reconstructs the solitons.
Although the inverse problem is not a mere inverse Fourier transform, the Marchenko equation is linear in the unknown kernel once the scattering data are fixed; the map from the scattering data to the reconstructed field is generally nonlinear. All nonlinearity of the KdV flow has been absorbed into the forward and inverse maps, and the time evolution in between is purely diagonal.
For numerical evaluation, quadrature discretization reduces Eq.~\eqref{eq:glm} to a finite linear system, which can be solved directly~\cite{atkinson_1997_the}, efficiently by a low-rank Marchenko method~\cite{ablowitz_1981_solitons}, or by an FFT-based iterative solver after the standard Hankel-to-Toeplitz reversal~\cite{chan_2007_iterative}.

A more elegant device to recover $u(x,t)$ is to differentiate the Marchenko equation itself, rather than differentiating its solution. With $L(x,y):=\partial_xK(x,y)$ and the differentiated kernel
\begin{equation}
  F'(s)=\frac{1}{2\pi}\int_{-\infty}^{\infty}\ii k\,r(k,t)\,\ee^{\ii ks}\,\dd k-\sum_{j=1}^{N_s}\kappa_j c_j^2(t)\,\ee^{-\kappa_j s},
  \label{eq:kernel-prime}
\end{equation}
differentiating Eq.~\eqref{eq:glm} in $x$ yields the differentiated Marchenko equation
\begin{equation}
  L(x,y) + \int_0^{\infty} L(x,z)\,F(2x+y+z)\,\dd z
  = -2F'(2x+y) - 2\int_0^{\infty} F'(2x+y+z)\,K(x,z)\,\dd z ,
  \label{eq:glm-derivative}
\end{equation}
and the field is read off directly as
\begin{equation}
  u(x,t) = -2\,L(x,0).
  \label{eq:glm-derivative-recovery}
\end{equation}
The coefficient operator acting on $L$ is identical to the one acting on $K$ in Eq.~\eqref{eq:glm}; only the right-hand side is modified.
The same quadrature matrix---and hence the same linear solver---therefore serves both unknowns: after solving Eq.~\eqref{eq:glm} for $K$, a single further solve of Eq.~\eqref{eq:glm-derivative} with the differentiated right-hand side yields $L$. The field is obtained directly from $L(x,0)$, without finite-difference differentiation of $K$ or the truncation error it would introduce.
The same device applied to the mirrored problem gives the left-incidence field as $u(x,t)=-2L_{\rm mir}(-x,0)$, with $L_{\rm mir}=\partial_xK_{\rm mir}$.

\begin{remark}[Scaling identities and grid conventions]
\label{rem:scaling}
For the general transformation, set $z=\chi(x)$ and $W(z,t)=g(t)v(x(z),t)=\sigma^2u(\sigma z-d,\tau)$.
The physical spectral operator is $-Q^2+gv$ on $L^2(\dd x/q)$, and is not generally $-Q^2+v$.
For reference wavenumber $p=k/\sigma$, the physical reflection coefficient, bound-state parameters and norming constants are
\begin{align}
 r_R^W(k,t)&=\ee^{-2\ii pd}r_{R,0}(p)\ee^{8\ii p^3\tau},&
 \kappa_j^W&=\sigma\kappa_{j0},\\
 c_{R,j}^W(t)&=\sqrt\sigma\,c_{R,j0}\ee^{4\kappa_{j0}^3\tau+\kappa_{j0}d},&
 c_{L,j}^W(t)&=\sqrt\sigma\,c_{L,j0}\ee^{-4\kappa_{j0}^3\tau-\kappa_{j0}d}.
 \label{eq:general-scattering-map}
\end{align}
The factors $\sqrt\sigma$ follow from $L^2$ normalization; by contrast, the squared norming constants $c_j^2$ are multiplied by $\sigma$.

In class~III, $d=0$ and the physical kernel $F$ and the reference kernel $F_{\rm ref}$ satisfy $F(s,t)=\sigma F_{\rm ref}(\sigma s,\tau)$; consequently, under $x=X/\sigma$, $y_p=Y_p/\sigma$, and $w_p=w_p^*/\sigma$, the product of each kernel entry and quadrature weight is invariant, which yields the same discrete matrix for corresponding windows and reference times.
For class~IV, global invertibility of $\chi$ requires both $\int_0^\infty q^{-1}\dd x=\infty$ and $\int_{-\infty}^0 q^{-1}\dd x=\infty$: for example, $q=1+x^2>0$ gives $\chi=\arctan x$ with finite image, so whole-line scattering cannot be used unchanged.

Stretching also rescales the physical waveform: for $\sigma<1$ the pulse is broader by a factor $1/\sigma$ and lower in amplitude by a factor $\sigma^2$, whereas for $\sigma>1$ it is narrower by the same width factor and higher by the same amplitude factor; in each case the error obeys $\|v-\tilde v\|_\infty=\sigma^2\|u-\tilde u\|_\infty$.
With $\kappa_j(t)=\sigma(t)\kappa_{j0}$, the center velocity of each soliton is $\dot x_{c,j}(t)=c(t)x_{c,j}(t)+4\kappa_j(t)^2$; using $4\kappa_j^2$ alone omits the spatial stretching contribution.
Finally, an original-grid weighted variational discretization generally loses the exact Hankel structure of the kernel; classical numerical methods therefore usually resample on the reference grid, as in the numerical experiments reported later.
\end{remark}

\section{Quantum algorithms for the KdV equation via inverse scattering}
\label{sec:quantum}

In this section, we construct the quantum counterparts of the classical pipeline of Section~\ref{sec:classical}: the continuous spectrum is obtained by a QSVT inversion of the open-line LS system followed by a coherent-overlap readout, the discrete spectrum is obtained by quantum phase estimation, the spectral data are evolved by a diagonal phase circuit, and the differentiated Marchenko equation is solved by a second QSVT interface.

\subsection{KdV direct scattering}
\label{sec:kdv-direct}

\subsubsection{Discretization of the outgoing Lippmann--Schwinger equation}
\label{sec:lsqsvt}

The first step is to solve the right-incident LS problem at the positive spectral nodes; the negative-wavenumber data then follow by the conjugation symmetry of Eq.~\eqref{eq:reality} rather than by solving a second scattering problem for negative wavenumbers.
Since the LS reformulation (Eq.~\eqref{eq:ls}) turns each spectral point into a linear system, we discretize it on the uniform spatial grid
\begin{equation}
 h=\frac{2L}{N},\qquad
 x_j=-L+jh=x_{\min}+jh,\qquad N=2^n,\quad j=0,1,\dots,N-1.
 \label{eq:xgrid}
\end{equation}
The half-length $L$ is chosen so that the discarded tail satisfies
\begin{equation}
 \int_{|x|>L}|u_0(x)|\,\dd x \le \varepsilon_{\rm tail},
 \label{eq:tail-budget}
\end{equation}
for a prescribed tail tolerance $\varepsilon_{\rm tail}$.
For a potential decaying over a length scale $\ell$ outside the window, $\int_{|x|>L}|u_0(x)|\,\dd x\lesssim 2\ell\,|u_0(\pm L)|$, so the rule $|u_0(\pm L)|\le\varepsilon_{\rm tail}/(2\ell)$ suffices.

The spectral grid uses
symmetric midpoint nodes
\begin{equation}
 \delta k=\frac{\pi}{2L},\qquad
 k_\mu=\left(\mu-\frac{N_k-1}{2}\right)\delta k
       =k_{\min}+\mu\delta k,\qquad N_k=2^m,\quad \mu=0,1,\dots,N_k-1.
 \label{eq:kgrid}
\end{equation}
The nodes with $\mu=N_k/2,\dots,N_k-1$ have positive wavenumber; these
$N_+=N_k/2$ positive spectral nodes are the ones used below.
The discretized integral equation then reads
\begin{equation}
 \mathcal A(k)\ket{\psi_{R,k}}=\ket{e_{-k}},\quad
 \mathcal A(k)=I-T(k)U,\quad
 T_{jl}(k)=h\frac{\ee^{\ii k|x_j-x_l|}}{2\ii k},\quad U=\operatorname{diag}(u_j),
 \label{eq:lsdiscrete}
\end{equation}
where $\ket{\psi_{R,k}}=\sum_{j=0}^{N-1}\psi_{R,k}(x_j)\ket j$ is the unknown discrete right-incident scattering state, approximating the continuous right-incident scattering state $\psi_R(x,k)$ of Eq.~\eqref{eq:scattering-asymptotics} on this spatial grid; its components are the physical scattering-state samples divided by $\sqrt N$. With $\ket{e_{\pm k}}=N^{-1/2}\sum_{j=0}^{N-1}\ee^{\pm\ii kx_j}\ket j$, the incident vector is $\ket{e_{-k}}$, while $\bra{e_k}$ is the dual reference state used in the readout.

With $n$ qubits for the spatial register and $m$ qubits for the spectral register, the preparation oracle produces
\begin{equation}
  \begin{aligned}
 \ket{0}^{\otimes m}\ket{0}^{\otimes n}
 \xrightarrow{\mathrm{PREP}\Bigl(\frac{1}{\sqrt{N_+}}\sum_{\mu:k_\mu>0}\ket{\mu}\Bigr) \otimes I^{\otimes n}} & \frac1{\sqrt{N_+}}\sum_{\mu:k_\mu>0}\ket{\mu}\ket{0}^{\otimes n} \\
 \xrightarrow{\sum_{\mu:k_\mu>0}\kb{\mu}{\mu}\otimes\mathrm{PREP}(\ket{e_{-k_\mu}})}
 & \frac1{\sqrt{N_+}}\sum_{\mu:k_\mu>0}\ket{\mu}\ket{e_{-k_\mu}}.
 \end{aligned}
 \label{eq:ls-prep}
\end{equation}
Here $\mathrm{PREP}(\ket\psi)$ denotes the unitary that prepares $\ket\psi$ from $\ket0$. The first PREP creates the uniform superposition over the positive spectral labels, and the SELECT oracle $\sum_{\mu:k_\mu>0}\kb{\mu}{\mu}\otimes\mathrm{PREP}(\ket{e_{-k_\mu}})$ then prepares the plane wave branchwise.
The phase $-k_\mu x_j$ is a product of affine functions of the two index bit strings, so this branchwise preparation uses $O(mn+m+n)$ phase gates on uniform registers, at a cost distinct from that of loading arbitrary potential values.
Eq.~\eqref{eq:lsdiscrete} is then solved for all spectral nodes simultaneously by QSVT inversion with ancilla qubits:
\begin{equation}
 \frac1{\sqrt{N_+}}\sum_{\mu:k_\mu>0}\ket{\mu}\ket{e_{-k_\mu}}\ket{0}_{\mathrm{anc}}
 \xrightarrow{\text{inverse QSVT of } \mathcal A(k_\mu)}
 \frac{\beta_D}{\sqrt{N_+}}\sum_{\mu:k_\mu>0}\ket{\mu}\mathcal A(k_\mu)^{-1}
 \ket{e_{-k_\mu}}\ket{0}_{\rm anc}+\ket{\perp},
 \label{eq:ls-qsvt}
\end{equation}
where $\beta_D$ is the inverse-amplitude scale of the inversion.
Then the reflection coefficient of Eq.~\eqref{eq:rk-classical} is evaluated as the discrete overlap with the incident-wave dual $\bra{e_k}$ of the potential-weighted scattering state,
\begin{equation}
 r_R(k)=\frac{hN}{2\ii k}\bra{e_k}U\ket{\psi_{R,k}}.
 \label{eq:rk}
\end{equation}
The prefactor $hN$ matches the normalization convention above.

\begin{remark}[Small-$k$ conditioning of the LS operator and its threshold-split treatment]
\label{rem:ls-conditioning}
The conditioning of $\mathcal A(k)$ is dominated at small $k$ by the threshold pole of the one-dimensional free resolvent:
$T(k)=\frac{h}{2\ii k}[\mathbf 1\mathbf 1^{\mathsf T}+\ii kD_1+O(k^2)]$ (with $\mathbf 1$ the all-ones vector and $D_1$ the first-order correction of the Green matrix) exposes a rank-one term, whence $\sigma_{\max}(\mathcal A(k))\approx h (N\sum_j |u_j|^2)^{1/2}/(2k)$, while $\sigma_{\min}$ tends to a constant for generic potentials and is suppressed as $k/\sqrt{k^2+\kappa^2}$ near a bound state, which is most severe for a shallow bound state $\kappa_0$.
The condition number therefore grows as an inverse power of $k$, and the uniform encoding bound $\alpha_T\ge h(2N-1)/(2k_{\rm ret})$, with $k_{\rm ret}$ the smallest retained spectral node, adds a further factor $1/k$ to the effective ratio $\alpha_A/s_D$ that governs the inversion cost. Since the bounded QSVT inverse polynomial attains the optimal degree $O(\kappa_A\log(\kappa_A/\varepsilon_{\rm inv}))$ with $\kappa_A=\alpha_A/s_D$, and one coherent polynomial shares its degree and inverse-amplitude scale across all branches, the smallest retained spectral nodes determine the cost of the whole joint inversion.
We therefore apply the coherent inversion only above a certified threshold $k_{\rm ret}$: the nodes below it are solved classically, and their data then evolve via $r_R(k,t)=\ee^{8\ii k^3t}r_R(k,0)$.
\end{remark}

\subsubsection{Block encoding of the LS system}

To approximate the inverse in Eq.~\eqref{eq:ls-qsvt} by QSVT, we first encode the discrete LS operator.
We then construct the block encodings of the two factors of $\mathcal A(k)=I-T(k)U$ and assemble $\mathcal A(k)/\alpha_{A}$ by the product rule and a linear combination of unitaries (LCU).

The diagonal potential matrix $U = \operatorname{diag}(u_0,\cdots,u_{N-1})$ is encoded first.
For $\alpha_U\ge\max_j|u_j|>0$, put $\rho_j=|u_j|/\alpha_U$ and $\varphi_j=\arg u_j$ (take $\varphi_j=0$ if $u_j=0$).
The required rotation is
\begin{equation}
 B_U=\sum_{j=0}^{N-1} \kb jj\otimes R_j(u_j)=
 \begin{pmatrix} U/\alpha_U & -\ee^{\ii\Phi}\sqrt{I-\rho^2}\\
 \sqrt{I-\rho^2} & \rho\end{pmatrix},\qquad
 R_j(u_j)=\begin{pmatrix}\ee^{\ii\varphi_j}&0\\0&1\end{pmatrix}
 \begin{pmatrix}\rho_j&-\sqrt{1-\rho_j^2}\\\sqrt{1-\rho_j^2}&\rho_j\end{pmatrix},
 \label{eq:potential-encoding}
\end{equation}
with $\rho=\operatorname{diag}(\rho_j)$ and $\Phi=\operatorname{diag}(\varphi_j)$.
The multiplexer uses one potential value ancilla and $O(N)$ gates with $O(N)$ stored angles; if $U=0$, the encoding is skipped and $r_R\equiv0$ is used directly.

Next, the outgoing Green matrix $T(k)$ is embedded exactly in a circulant. Let $C$ be the $2N\times2N$ circulant matrix with first column $\mathbf c$,
\begin{equation}
 \mathbf c=(t_0,t_1,\ldots,t_{N-1},0,t_{N-1},\ldots,t_1)^\mathsf T,
 \qquad t_j=\frac{h\,\ee^{\ii khj}}{2\ii k},\quad 0\le j<N,
 \label{eq:green-embedding}
\end{equation}
whose entries are $C_{jl}=\mathbf{c}_{(j-l)\bmod 2N}$.
The second half of the first column is $(0,t_{N-1},\dots,t_1)$, so $C_{jl}=t_{|j-l|}$ for $0\le j,l<N$ and the leading principal block of $C$ is the Toeplitz matrix $T(k)$.
The construction is summarized by
\begin{equation}
 T(k)=J^\dagger C J,\qquad
 J=|0\rangle_{\rm pad}\otimes I_N=\begin{pmatrix}I_N\\0\end{pmatrix}, \qquad
 C=\mathcal F_{2N}^\dagger\operatorname{diag}(\widehat t)\,\mathcal F_{2N},\qquad
 \widehat t_l=\sum_{j=0}^{2N-1}c_j\,\omega^{-lj},\quad \omega=\ee^{2\pi\ii/2N},
 \label{eq:green-circulant}
\end{equation}
where the padding isometry $J$ is implemented by initializing one padding qubit to $\ket0$, which then addresses the first half of the $2N$ grid, and circulants are diagonalized by the $2N$-point QFT. 
With one Green-value ancilla qubit, the Green matrix $T(k)$ is encoded by
\begin{equation}
  B_{T(k)}=(\mathrm{QFT}^\dagger\otimes I)\, B_{\operatorname{diag}(\hat t)}\, (\mathrm{QFT}\otimes I)
  \label{eq:green-encoding}
\end{equation}
with
\begin{equation}
  B_{\operatorname{diag}(\hat t)} = \sum_{l=0}^{2N-1}\kb ll\otimes R_l(\hat{t}_l) =
 \begin{pmatrix} \operatorname{diag}(\hat t)/\alpha_T & \cdot \\
 \cdot & \cdot \end{pmatrix},
 \qquad
 R_l(\hat{t}_l)=\begin{pmatrix}\ee^{\ii\phi_l}&0\\0&1\end{pmatrix}
 \begin{pmatrix}r_l&-\sqrt{1-r_l^2}\\\sqrt{1-r_l^2}&r_l\end{pmatrix},
 \label{eq:green-block}
\end{equation}
where $\phi_l=\arg \hat{t}_l$ (with $\phi_l=0$ if $\hat{t}_l=0$) and $r_l=|\hat{t}_l|/\alpha_T$.
The isometry $J$ enters only through the padding initialization, and the top-left block of $B_T$ with the padding and Green-value ancillas in $\ket0$ is $T(k)/\alpha_T$; the QFT costs $O(n^2)$ gates and the eigenvalue tabulation stores $O(N)$ angles.

\begin{remark}[Fourier coefficients of the circulant embedding]
The eigenvalues $\widehat t_l$ of the circulant admit a division-free evaluation useful near resonances:
\begin{equation}
 \widehat t_l=\frac{h}{2\ii k}\left[S_N(\ee^{\ii(kh+\theta_l)})+
 S_N(\ee^{\ii(kh-\theta_l)})-1\right],\quad
 S_{2a}(z)=S_a(z)(1+z^a),\quad S_1=1,\quad\theta_l=\pi l/N.
 \label{eq:geometric-green}
\end{equation}
Thus $S_N$ needs $n$ doubling levels and remains well defined at $z=1$.
Coherent inversion requires a common final scale, so the uniform bound $\alpha_T\ge h(2N-1)/(2k_{\rm ret})$ is used throughout.
\end{remark}

The two encodings are then combined by the product rule and a two-term LCU of $I$ and $-T(k)U$ with weights $1/\sqrt{\alpha_A}$ and $\sqrt{\alpha_T\alpha_U/\alpha_A}$, where $\alpha_A=1+\alpha_T\alpha_U$.
The LCU step adds one further ancilla.
In block form, the product rule via $B_{-U}$ (constructing $B_{-U}$ requires only shifting each phase by $\pi$, since $-u_j=|u_j|\ee^{\ii(\varphi_j+\pi)}$) and $B_{T}$ gives
\begin{equation}
 B_{-T(k)U}=\begin{pmatrix} -T(k)U/(\alpha_T\alpha_U) & \cdot\\ \cdot & \cdot\end{pmatrix},
 \qquad (B_{-T(k)U})_{000}=-T(k)U/(\alpha_T\alpha_U),
 \label{eq:product-block}
\end{equation}
with ancillas (pad, Green-value, potential-value), and the LCU combines it with the identity to
\begin{equation}
 B_{\mathcal{A}(k)} = \mathrm{RY}(-\theta) \begin{pmatrix}
 I & \\  & B_{-T(k)U}\end{pmatrix} \mathrm{RY}(\theta) = \begin{pmatrix}
 \frac{I-T(k)U}{\alpha_A} & \cdot\\ \cdot & \cdot\end{pmatrix},\qquad
 (B_{\mathcal{A}(k)})_{0000}=\mathcal A(k)/\alpha_A,
 \label{eq:lcu-block}
\end{equation}
with $\theta = 2\arcsin \sqrt{\alpha_T \alpha_U/\alpha_A}$.

\begin{figure}[htbp]\centering
\includegraphics[width=0.5\textwidth]{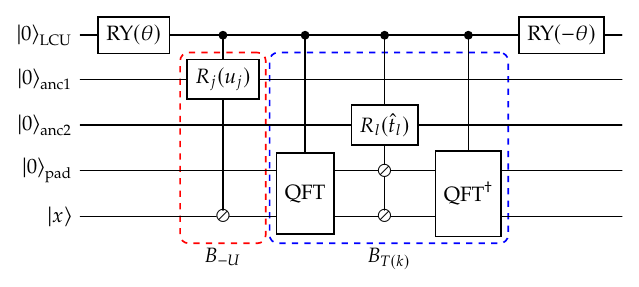}
\caption{Block-encoding circuit of the discrete LS operator $\mathcal A(k)/\alpha_A=(I-T(k)U)/\alpha_A$ (Eqs.~\eqref{eq:potential-encoding}--\eqref{eq:lcu-block}). The $\oslash$ symbol denotes uniform control on every computational-basis state of the position and padding qubits, i.e., the projectors $\ket{j}\bra{j}$ in the SELECT oracle of Eq.~\eqref{eq:potential-encoding}.}
\label{fig:ls-encoding-circuit}
\end{figure}

\begin{proposition}[Block encoding of the discrete LS operator]
\label{prop:ls-encoding}
For $N=2^n$, $k\ge k_{\rm ret}>0$ and a supplied potential table, the construction above (Fig.~\ref{fig:ls-encoding-circuit}) uses four ancillary qubits and has top-left block $\mathcal A(k)/\alpha_A$.
A tabulated implementation requires $O(N+n^2)$ continuously parameterized gates per fixed-$k$ query and $O(N)$ stored angles.
Executing this construction independently for all $N_+$ positive labels therefore requires $O(N_+(N+n^2))$ gates and $O(NN_+)$ stored angles. If the labels are instead kept in coherent superposition, the same SELECT table is shared across branches, but coherent access to its branch-dependent entries is an additional memory cost.
\end{proposition}
\begin{proof}
Fourier conjugation on $2N$ nodes and zero-padding projection give $T(k)/\alpha_T$.
A fresh value ancilla encodes $U/\alpha_U$. Projecting all success flags in the
product gives $-T(k)U/(\alpha_T\alpha_U)$. The two-term LCU weights therefore yield
$\mathcal A(k)/\alpha_A$, without using an inverse matrix.
\end{proof}

\begin{remark}[QSVT inversion of the LS system]
The inversion uses QSVT with an odd inverse polynomial that realizes $\beta_D\mathcal A^{-1}$, as detailed in Appendix~\ref{app:qsvt-inverse}. Applied to the encoding of Proposition~\ref{prop:ls-encoding}, it yields a block encoding of $\beta_D\mathcal A(k)^{-1}$ with five ancilla qubits (the four encoding ancillas plus the QSVT signal qubit) and $O\bigl(C_A(\alpha_A/s_D)\log(1/\varepsilon_{\rm inv})\bigr)$ gates, where $C_A=O(N+n^2)$ and $s_D=\min_\mu\sigma_{\min}(\mathcal A(k_\mu))>0$. The same polynomial inverts the whole joint system over the positive spectral nodes at once,
\begin{equation}
 \widehat{\mathcal A}=\sum_{\mu:k_\mu>0}\kb{\mu}{\mu}\otimes\mathcal A(k_\mu),
 \label{eq:joint}
\end{equation}
with the same ancillas and polynomial; the branch-dependent SELECT table contains $O(NN_+)$ stored values, and its coherent access cost is accounted separately.
Let $U_{\widehat{\mathcal A}^{-1}}$ denote the resulting block encoding of $\beta_D\widehat{\mathcal A}^{-1}$, used as the linear-systems step of Eq.~\eqref{eq:ls-qsvt}.
\end{remark}

\subsubsection{Bound-state eigenvalues and norming constants}
\label{sec:qpe}

For the discrete scattering data, the self-adjointness of the KdV spectral operator allows quantum phase estimation (QPE) to be applied directly. 
The interface acts on a truncated Hamiltonian: truncating the spectral problem of Eq.~\eqref{eq:laxpair} to a finite interval and imposing homogeneous Dirichlet boundary conditions gives the self-adjoint finite-difference operator $H_N=-L_2+U$ with $(L_2v)_j=(v_{j-1}-2v_j+v_{j+1})/h^2$, closed by ghost values.
Write $H_N\ket{v_j}=E_j\ket{v_j}$ with $\|\ket{v_j}\|=1$, then negative $E_j$ approximate bound-state eigenvalues of the whole-line operator.
The shift decomposition is $-L_2=(2I-S-S^\dagger)/h^2$, where $S$ is the noncyclic increment operator: $S\ket{j}=\ket{j+1}$ for $j=0,\dots,N-2$, $S\ket{N-1}=0$.
For the complexity accounting, let $\alpha_H=4/h^2+\alpha_U$ denote the norm bound and $C_H$ the gate cost of one Hamiltonian-simulation query. The controlled time evolution $\ee^{-\ii H_Ns}$ can then be realized by qubitization at $\widetilde O(\alpha_H s+\log(1/\varepsilon_{\rm qpe}))$ queries~\cite{low_2019_hamiltonian,gilyen_2019_quantum}.

The input to the interface is a prepared trial state $\ket{\psi_{\rm trial}}$, together with a $p$-qubit phase register.
The trial state is chosen as a normalized Gaussian wave packet centered near the expected bound-state location. Since bound states are themselves localized, a well-placed Gaussian retains an $O(1)$ overlap with the nearby target eigenstates, whereas uniform computational-basis sampling yields a mean overlap of only $1/N$.
Its center and width are inexpensive classical parameters to sweep, and its preparation is a standard smooth state-preparation task with cost $C_{\rm trial} = O(N)$.
The interface then transforms the input as
\begin{equation}
 \ket{0}^{\otimes p}\otimes\ket{\psi_{\rm trial}}
 \xrightarrow{\text{controlled }\ee^{-\ii H_Ns} \& \mathrm{QFT}^\dagger}
 \sum_j\sqrt{p_j}\,\ket{\widetilde E_j}\ket{v_j}+\ket{\perp},
 \label{eq:qpe-state}
\end{equation}
where $p_j=|\langle v_j|\psi_{\rm trial}\rangle|^2$ is the overlap probability of the trial state with the $j$-th eigenstate, $\widetilde E_j$ is the binned estimate of $E_j$, $\delta E$ is the energy resolution (the bin width), and $\ket{\perp}$ collects the orthogonal components.

Measuring the phase register then yields $\widetilde E_j$ with probability $\simeq p_j$, and classical postprocessing gives $\kappa_j=\sqrt{-E_j}$.
The interface cost separates into the per-trial QPE and the sampling repetitions.
To energy precision $\delta E$, the sparse-LCU simulation costs $\widetilde O(\alpha_H/\delta E)$ queries (i.e., $\widetilde O(C_H\alpha_H/\delta E)$ gates) per trial, on a phase register of $p=O(\log(\alpha_H/\delta E))$ qubits with a specified spectral shift and range; $\delta E$ must resolve the relevant gaps so that $\delta\kappa_j\simeq\delta E/(2\kappa_j)$.
A trial lands on the target eigenstate with probability $p_j$, so independent sampling repeats $O(1/p_j)$ preparation calls.
Coherent amplitude amplification would require a separately specified marking oracle and is not included in the present accounting.

\begin{remark}[Sampling all resolved bound-state energies]
\label{rem:qpe-completeness}
Assume a known bound-state count $N_s$, negative eigenvalues separated from zero and each other by $\Delta_E>0$, and a preparation ensemble whose per-trial target probability is at least $p_{\min}>0$.
Choose the QPE precision $\delta E<\Delta_E/4$, and let $q_0$ be a lower bound on the probability of assigning a target eigenstate to its resolved window.
Independent trials miss a particular target with probability at most $(1-q_0p_{\min})^R$.
Consequently
\begin{equation}
 R\ge\frac{1}{q_0p_{\min}}\log\frac{N_s}{\delta_B}
 \label{eq:qpe-completeness}
\end{equation}
trials suffice to encounter every promised target with failure probability at most $\delta_B$ by independent trials and the union bound.
An even trial state has zero overlap with odd bound states, so a parity-mixed or off-center trial state is required to resolve those.
\end{remark}

It remains to extract the norming constants from the eigenstate tails. 
For a normalized discrete bound state with grid amplitudes $a_m$ and $a_l$ at right and left tail matching points $x_m$ and $x_l$, respectively,
\begin{equation}
 c_{R,j}\simeq\frac{|a_m|}{\sqrt h}\ee^{\kappa_jx_m},\qquad
 c_{L,j}\simeq\frac{|a_l|}{\sqrt h}\ee^{-\kappa_jx_l}.
 \label{eq:tail-readout}
\end{equation}
The matching point must lie in a resolved asymptotic tail, away from the truncation boundary; small tail amplitudes, matching bias, and eigenvalue errors then enter the norming-constant error budget.
Each such measurement reprepares and energy-filters the target eigenstate at the inverse-target-probability cost, and estimates $|a_m|^2$ with a square root, adding the small-amplitude precision cost.

\begin{remark}[Decay exponent of a discrete bound-state tail]
\label{rem:discrete-tail}
The continuum exponent used above is itself an approximation of the discrete one.
For the three-point free difference operator, the discrete decay exponent is
\begin{equation}
 \gamma_h=\frac2h\operatorname{asinh}\frac{\kappa h}{2}
 =\kappa-\frac{\kappa^3h^2}{24}+O(h^4).
 \label{eq:discrete-tail}
\end{equation}
Using $\ee^{\kappa x_m}$ instead of $\ee^{\gamma_hx_m}$ introduces an additional relative factor $\ee^{(\kappa-\gamma_h)x_m}-1$.
A Dirichlet boundary at distance $d_b$ from the matching point contributes a reflected-tail relative term of order $\ee^{-2\gamma_hd_b}$ in an exactly free tail.
\end{remark}

\subsection{Time evolution of the scattering data}
\label{sec:evolution}

On the quantum side, the time evolution is realized by the diagonal unitary $U_{\mathrm{evo}}(t) = \sum_\mu \ee^{8\ii k_\mu^3 t}\kb{\mu}{\mu}$ on the spectral register of the LS output of Eq.~\eqref{eq:ls-qsvt}.
The bound-state parameters $\kappa_j$ remain constant; the right norming constants $c_{R,j}(t)=c_{R,j}(0)\ee^{4\kappa_j^3t}$ are updated separately when assembling the Marchenko input kernel.
The action of $U_{\mathrm{evo}}(t)$ on the success block is
\begin{equation}
    \frac{\beta_D}{\sqrt{N_+}}\sum_{\mu:k_\mu>0}\ket{\mu}\mathcal A(k_\mu)^{-1} \ket{e_{-k_\mu}}\ket{0}_{\rm anc}+\ket{\perp} \xrightarrow{U_{\mathrm{evo}}(t) \otimes I}
    \frac{\beta_D}{\sqrt{N_+}}\sum_{\mu:k_\mu>0}\ee^{8\ii k_\mu^3t}\ket{\mu} \mathcal A(k_\mu)^{-1}\ket{e_{-k_\mu}}\ket{0}_{\rm anc}+\ket{\perp(t)},
 \label{eq:evo-output}
\end{equation}
where $\ket{\perp(t)}=(U_{\mathrm{evo}}(t)\otimes I)\ket{\perp}$; the spectral phase acts on the failure component as well, which remains orthogonal to the success subspace.

Expanding $k^3$ on the affine grid $k = k_{\min} + \delta k\sum_l k_l 2^l$ using $k_l^2 = k_l$ gives
\begin{align}
  k^3 = k_{\min}^3
  &+ \sum_l k_l\left(3k_{\min}^2\,\delta k\,2^l + 3k_{\min}\,\delta k^2\,2^{2l} + \delta k^3 2^{3l}\right)\notag\\
  &+ \sum_{j<l} k_j k_l\left(6k_{\min}\,\delta k^2\,2^{j+l}
     + 3\delta k^3\left(2^{2j+l} + 2^{j+2l}\right)\right)
   + 6\delta k^3\!\!\sum_{i<j<l} k_i k_j k_l\,2^{i+j+l},
  \label{eq:k3expand}
\end{align}
so the evolution operator factorizes exactly into
\begin{equation}
  U_{\mathrm{evo}}(t) =
  P(8tk_{\min}^3)
  \left[ \prod_{l=0}^{m-1} P_l(\phi_l) \right]
  \left[ \prod_{j,l=0,j<l}^{m-1} \mathrm{CP}^{[j,l]}(\phi_{j,l}) \right]
  \left[ \prod_{i,j,l=0,i<j<l}^{m-1} \mathrm{CCP}^{[i,j,l]}(\phi_{i,j,l}) \right],
  \label{eq:devo}
\end{equation}
with angles given by the coefficients in Eq.~\eqref{eq:k3expand}.
Here $P(\phi)$ is the global phase gate and $P_l(\phi_l)$ is the phase gate on spectral qubit $l$; $\mathrm{CP}^{[j,l]}(\phi_{j,l})$ and $\mathrm{CCP}^{[i,j,l]}(\phi_{i,j,l})$ denote the controlled and doubly controlled phase gates $\operatorname{diag}(1,\dots,1,\ee^{\ii\phi})$ on the indicated spectral qubits.
The gate count of $U_{\mathrm{evo}}(t)$ is $1+m+\binom{m}{2}+\binom{m}{3}=O(m^3)$ (each $p$-fold controlled phase decomposes further into $O(p)$ Toffoli and phase gates).
More generally, any polynomial dispersion $\omega(k)$ of degree $d$ admits the same exact decomposition into $O(m^d)$ controlled-phase gates.

\begin{figure}[htbp]
    \centering
    \includegraphics[width=0.7\textwidth]{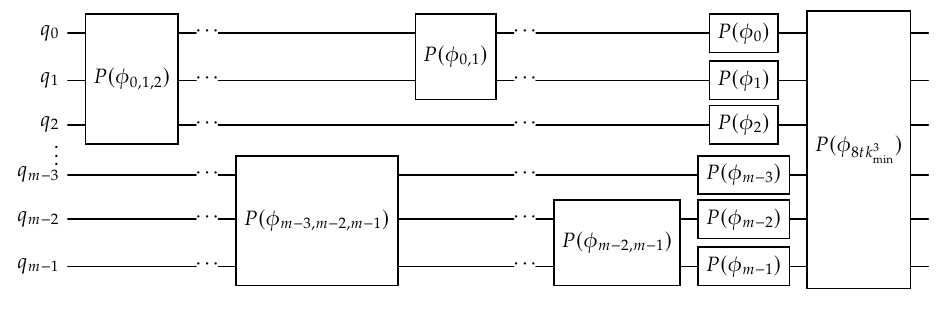}
    \caption{Circuit decomposition of the spectral time-evolution operator $U_{\mathrm{evo}}(t)$ into single-qubit phase gates, controlled-phase gates, and doubly controlled phase gates on the spectral register, and a global phase gate, following Eq.~\eqref{eq:devo}.}
    \label{fig:time_evolution}
\end{figure}

\subsection{Readout of the complex right reflection coefficient}
\label{sec:overlap}
 
After the spectral time evolution, the potential encoding $B_U$ is first applied to the evolved LS output of Eq.~\eqref{eq:evo-output} as $I^{\otimes m}\otimes B_U$, multiplying the solution by $U/\alpha_U$ uniformly across branches; the branchwise preparation of the reference plane wave is then inverted, $\sum_{\mu:k_\mu>0}\kb{\mu}{\mu}\otimes\mathrm{PREP}^\dagger\bigl(\ket{e_{k_\mu}}\bigr)$, since the plane-wave pattern depends on the branch wavenumber:
\begin{equation}\label{eq:overlap-state}
\begin{aligned}
    &\frac{\beta_D}{\sqrt{N_+}}\sum_{\mu:k_\mu>0}\ee^{8\ii k_\mu^3t}\ket{\mu} \mathcal A(k_\mu)^{-1}\ket{e_{-k_\mu}}\ket{0}_{\rm anc}+\ket{\perp} \\
    \xrightarrow{I^{\otimes m}\otimes B_U}
    &\frac{\beta_D}{\alpha_U\sqrt{N_+}}\sum_{\mu:k_\mu>0}\ee^{8\ii k_\mu^3t}\ket{\mu}\,
    U\mathcal A(k_\mu)^{-1}\ket{e_{-k_\mu}}\ket{0}_{\rm anc}+\ket{\perp} \\
    \xrightarrow{\sum_{\mu:k_\mu>0}\kb{\mu}{\mu}\otimes\mathrm{PREP}^\dagger(\ket{e_{k_\mu}})}
    &\frac1{\sqrt{N_+}}\sum_{\mu:k_\mu>0} \left( a_{k_\mu}(t) \ket{\mu} \ket{0}^{\otimes n} + \sqrt{P_\mu-|a_{k_\mu}(t)|^2}\ket{\mu}\ket{\perp_\mu} \right)\ket{0}_{\rm anc} + \ket{\perp}.
\end{aligned}
\end{equation}
Here $P_\mu$ is the probability of the all-zero ancilla block in branch $\mu$ before the final reference readout, and $\ket{\perp_\mu}$ is the normalized component orthogonal to the target reference within that block.
For a fixed branch with $k>0$, the ideal branch amplitude is
\begin{equation}
 a_k(t)=\frac{\beta_D}{\alpha_U}\bra{e_k}U\mathcal A(k)^{-1}\ket{e_{-k}}
 \ee^{8\ii k^3t}=\frac{\beta_D}{\alpha_U}\frac{2\ii k}{hN}r_R(k,t),
 \label{eq:overlap}
\end{equation}
The readout below extracts this branch amplitude and rescales it to give $r_R(k,t)$.

The branch amplitude can be extracted by a Hadamard test.
Let $\mathcal V_t$ be the complete unitary for the fixed-index branch and $\ket b$ its input; the test measures the overlap of $\mathcal V_t\ket b$ with a fixed reference $\ket j$, and control measurements after the reference phases $\phi=0$ and $\phi=-\pi/2$ give
\begin{equation}
 p_0^{(R)}=\frac{1+\operatorname{Re}\langle j|\mathcal V_t|b\rangle}{2},\qquad
 p_0^{(I)}=\frac{1+\operatorname{Im}\langle j|\mathcal V_t|b\rangle}{2}.
 \label{eq:complex-readout}
\end{equation}
The two probabilities determine the real and imaginary parts of the branch amplitude $a_k(t)=\langle j|\mathcal V_t|b\rangle$; both quadratures are needed, since $|a_k(t)|^2$ alone would discard the evolution phase.

The readout acts on the $m+n$ system qubits inherited from the scattering interface, the Hadamard control qubit, and the encoding ancillas of Section~\ref{sec:lsqsvt}.
By Hoeffding's bound, estimating each probability of Eq.~\eqref{eq:complex-readout} to precision $\eta_p$ with failure probability at most $\delta_p$ requires $\lceil\log(2/\delta_p)/(2\eta_p^2)\rceil$ shots. The complex amplitude error is then at most $2\sqrt2\,\eta_p$, and restoring the physical value $r_R(k,t)$ multiplies it by the known scale $R_k=hN\alpha_U/(2k\beta_D)$ of Eq.~\eqref{eq:overlap}; achieving a physical precision $\varepsilon_r$ therefore requires $\eta_p=O(\varepsilon_r/R_k)$ and costs $O\bigl((R_k/\varepsilon_r)^2\bigr)$ shots per spectral point.
Amplitude estimation~\cite{brassard_2002_quantum} replaces this by $O(1/\eta_p)$ calls of the controlled branch circuit, leaving $\max\{1,R_k/\varepsilon_r\}$ calls per spectral point---linear rather than quadratic in $R_k/\varepsilon_r$.

\subsection{Quantum solution of the Marchenko integral equation}
\label{sec:qinverse}

After obtaining the scattering data $\{r_R(k,t),\kappa_j,c_{R,j}(t)\}$, the Marchenko equation of Eq.~\eqref{eq:glm} is formulated as a linear system and can be solved by QSVT.
On a quadrature grid of $d$ nodes via an integral strategy, identity-padded to $N_G=2^{n_G}$ register slots as in Proposition~\ref{prop:glm-encoding}, with a positive diagonal quadrature-weight matrix $D=\operatorname{diag}(w_p)$ of quadrature weights $w_p$ and a spacing chosen independently of the scattering grid, the discrete system reads
\begin{equation}
 A_q\mathbf K_q=-\mathbf F_q,\qquad A_q=I+\widehat F_qD,\qquad
 (\widehat F_q)_{pr}=F(2x_q+y_p+y_r).
 \label{eq:glmdiscrete}
\end{equation}
Next, the interface solves for the derivative directly.
Differentiating Eq.~\eqref{eq:glmdiscrete} in $x_q$ leaves the coefficient matrix $A_q$ unchanged and modifies only the right-hand side, so the unknown $L_q=\partial_xK_q$ of Eq.~\eqref{eq:glm-derivative} obeys
\begin{equation}
 A_q\mathbf L_q=-2\mathbf F'_q-2(\widehat F'_qD)\mathbf K_q,
 \qquad (\widehat F'_q)_{pr}=F'(2x_q+y_p+y_r),
 \label{eq:glmdiscrete-deriv}
\end{equation}
with the differentiated kernel $F'$ of Eq.~\eqref{eq:kernel-prime}, and the field follows from the first component, $u(x_q,t)=-2(\mathbf L_q)_0$, via Eq.~\eqref{eq:glm-derivative-recovery}.
With the Marchenko kernel of Eq.~\eqref{eq:kernel} assembled classically from the scattering data, the interface prepares the normalized right-hand-side vector $\ket{F_q} = \mathbf F_q/f_q$ with $f_q = \|\mathbf F_q\|_2$ by tabulated rotations at $O(N_G)$ gates, charged to $C_{F,q}$.
For the second solve, the differentiated right-hand side of Eq.~\eqref{eq:glmdiscrete-deriv} is instead generated coherently from the coherent $\ket{\mathbf K_q}$ produced by the first solve, so $\mathbf K_q$ is neither prepared nor read out classically.
On a uniform grid $y_p=ph_G$, the entries $(\widehat F_q)_{pr}=F(2x_q+(p+r)h_G)$ depend only on $p+r$, so $\widehat F_q$ is a Hankel matrix (constant along anti-diagonals); the differentiated $\widehat F'_q$ shares this structure and is encoded by the same construction.

Concretely, writing the Hankel sequence $g_m=F(2x_q+mh_G)$ ($m=0,\dots,2N_G-2$), the coordinate-reversal permutation $\Pi$, $\Pi_{ij}=\delta_{i,N_G-1-j}$, brings $\widehat F_q$ to Toeplitz form (so $(\Pi v)_j=v_{N_G-1-j}$; since $N_G-1=2^{n_G}-1$ is all ones in binary, this is the bitwise complement $\Pi=X^{\otimes n_G}$ on the register, needing no ancilla). The resulting Toeplitz matrix is embedded in a circulant matrix of size $2N_G$ with first column
\begin{equation}
 \mathbf c_q=\bigl(g_{N_G-1},\,g_{N_G},\,\dots,\,g_{2N_G-2},\,0,\,g_0,\,g_1,\,\dots,\,g_{N_G-2}\bigr)^{\mathsf T},
 \qquad \widehat f_l=\sum_{m=0}^{2N_G-1}c_{q,m}\,\omega^{-lm},\quad \omega=\ee^{2\pi\ii/2N_G},
 \label{eq:glm-circulant}
\end{equation}
diagonalized by the QFT: $\widehat F_q = J^\dagger\,\bigl(\mathcal F_{2N_G}^\dagger\operatorname{diag}(\widehat f)\,\mathcal F_{2N_G}\bigr)\,J\,\Pi$ with $J=\ket{0}_{\rm pad}\otimes I_{N_G}$, so the eigenvalues $\widehat f$ are the DFT of the padded Hankel sequence.
The block encoding of $\widehat F_q$ combines a Fourier-space SELECT operation with the QFT and coordinate reversal:
\begin{equation}
 B_{\widehat F_q}=(\mathrm{QFT}^\dagger\otimes I)\,B_{\operatorname{diag}(\widehat f)}\,(\mathrm{QFT}\otimes I)\,\Pi, \qquad
 B_{\operatorname{diag}(\widehat f)}=\sum_{l=0}^{2N_G-1}\kb ll\otimes R_l(\widehat f_l)
 =\begin{pmatrix}\operatorname{diag}(\widehat f)/\alpha_F & \cdot\\ \cdot & \cdot\end{pmatrix},
 \label{eq:glm-block}
\end{equation}
with $\alpha_F=\max_l|\widehat f_l|$ and $R_l(\widehat f_l)$ denoting the two-by-two value rotations of the form of Eq.~\eqref{eq:potential-encoding}.

\begin{figure}[htbp]\centering
\includegraphics[width=0.5\textwidth]{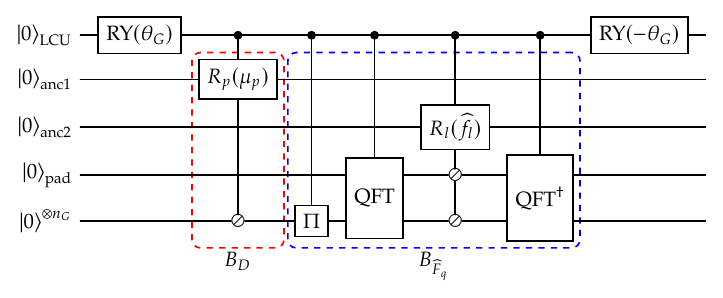}
\caption{Block-encoding circuit of the discrete Marchenko operator $A_q/\alpha_G=(I+\widehat F_qD)/\alpha_G$ (Eqs.~\eqref{eq:glm-circulant}--\eqref{eq:glm-lcu-block}); the same circuit serves the differentiated kernel $B_{\widehat F'_qD}$ with the SELECT eigenvalues $\widehat f_l$ replaced by $\widehat f'_l$.}
\label{fig:glm-encoding-circuit}
\end{figure}

The diagonal weight matrix $D$ is encoded with its own value ancilla by
\begin{equation}
 B_D=\sum_{p=0}^{N_G-1}\kb pp\otimes R_p(\mu_p)
 =\begin{pmatrix} D/\alpha_D & \cdot\\ \cdot & \cdot\end{pmatrix},
 \qquad
 R_p(\mu_p)=\begin{pmatrix}\mu_p&-\sqrt{1-\mu_p^2}\\\sqrt{1-\mu_p^2}&\mu_p\end{pmatrix},
 \label{eq:glm-weight-block}
\end{equation}
with $\mu_p=w_p/\alpha_D$ the normalized weights, $\alpha_D=\max_pw_p$, and the rotations $R_p$ taking the same form as those of Eq.~\eqref{eq:potential-encoding}, giving the weighted-kernel block encoding $B_{\widehat F_qD}=B_{\widehat F_q}B_D$ shown in Fig.~\ref{fig:glm-encoding-circuit}. The corresponding scales are $\alpha_{F'}=\max_l|\widehat f'_l|$ and $\alpha_{F'D}=\alpha_{F'}\alpha_D$. The product $\widehat F_qD$ is combined with the identity by the two-term LCU
\begin{equation}
 B_{A_q}=\mathrm{RY}(-\theta_G)\begin{pmatrix} I & \\ & B_{\widehat F_qD}\end{pmatrix}\mathrm{RY}(\theta_G)
 =\begin{pmatrix} A_q/\alpha_G & \cdot\\ \cdot & \cdot\end{pmatrix},
 \qquad \theta_G=2\arcsin\sqrt{\alpha_F\alpha_D/\alpha_G},
 \label{eq:glm-lcu-block}
\end{equation}
whose top-left block, with the encoding ancillas in $\ket{0}$, is $A_q/\alpha_G$. The differentiated-kernel block encoding for Eq.~\eqref{eq:glmdiscrete-deriv} has the same structure with $F'$ in place of $F$ (Fig.~\ref{fig:glm-encoding-circuit}).

\begin{proposition}[Block encoding of the weighted Marchenko matrix]
\label{prop:glm-encoding}
Let the Marchenko quadrature grid have $d$ equally spaced nodes, identity-padded to $N_G=2^{n_G}$ register slots.
The construction of Eqs.~\eqref{eq:glm-circulant}--\eqref{eq:glm-lcu-block}---the circulant embedding of the Hankel $\widehat F_q$, the SELECT-oracle value encoding, and the two-term LCU with the identity, with an active-row mask restoring the identity on the $N_G-d$ padding rows---gives the encoding unitary $B_{A_q}$, whose $\ket{0}_{\rm anc}$-flagged top-left block is $A_q/\alpha_G$ with scale $\alpha_G=1+\alpha_F\alpha_D$.
The encoding uses four encoding ancillas---the padding qubit, the kernel value ancilla, the weight-$D$ value ancilla, and the LCU ancilla (Fig.~\ref{fig:glm-encoding-circuit}).
A tabulated query costs $O(N_G+n_G^2)$ gates, while right-hand-side preparation costs $O(N_G)$ gates; neither is polylogarithmic for arbitrary input values.
\end{proposition}
\begin{proof}
By Eq.~\eqref{eq:glm-circulant} the Hankel $\widehat F_q$ becomes Toeplitz under the reversal $\Pi$ and is embedded in a $2N_G\times2N_G$ circulant matrix diagonalized by the QFT; the SELECT oracle of Eq.~\eqref{eq:glm-block} encodes $\widehat F_q$, right multiplication by $\Pi$ and the weight matrix gives $\widehat F_qD$, and the LCU of Eq.~\eqref{eq:glm-lcu-block} yields $A_q/\alpha_G$ on the active block, with the padding rows restored to the identity by the mask.
An arbitrary length-$N_G$ normalized vector can be prepared with $O(N_G)$ rotations and controlled gates, whose synthesis and inverse are included in $C_{F,q}$.
\end{proof}

Fix $q$ and suppose the preparation and inversion oracles are constructed. The interface then transforms the input state as
\begin{equation}\label{eq:glm-state}
\begin{aligned}
 \ket{0}^{\otimes n_G}\ket{0}_{\rm anc}\ket{0}
 &\xrightarrow{I \otimes RY(\theta_L)}
 \cos\frac{\theta_L}{2} \ket{0}^{\otimes n_G}\ket{0}_{\rm anc}\ket{0} + \sin\frac{\theta_L}{2}\ket{0}^{\otimes n_G}\ket{0}_{\rm anc}\ket{1}\\
 &\xrightarrow{\mathrm{PREP}(\ket{F_q}) \otimes \ket{0}\bra{0} + I \otimes \ket{1}\bra{1}}
 \cos\frac{\theta_L}{2}\ket{F_q}\ket{0}_{\rm anc}\ket{0} + \sin\frac{\theta_L}{2}\ket{0}^{\otimes n_G}\ket{0}_{\rm anc}\ket{1}\\
 &\xrightarrow{\mathrm{inv}(A_q) \otimes \ket{0}\bra{0} + I \otimes \ket{1}\bra{1}}
 -\frac{k_q\,\beta_G}{f_q}\cos\frac{\theta_L}{2}\ket{\mathbf K_q}\ket{0}_{\rm anc}\ket{0} + \sin\frac{\theta_L}{2}\ket{0}^{\otimes n_G}\ket{0}_{\rm anc}\ket{1} + \ket{\perp}\\
 &\xrightarrow{B_{\widehat F'_q D} \otimes \ket{0}\bra{0} + \mathrm{PREP}(\ket{F'_q}) \otimes \ket{1}\bra{1}}
 -\frac{g_q\,\beta_G}{f_q\,\alpha_{F'D}}\cos\frac{\theta_L}{2}\ket{\mathbf g_q}\ket{0}_{\rm anc}\ket{0} + \sin\frac{\theta_L}{2}\ket{F'_q}\ket{0}_{\rm anc}\ket{1} +\ket{\perp}\\
 &\xrightarrow{I \otimes RY(-\theta_L)}
 \frac{f_q^L\,\beta_G}{2f_q\,\alpha_{F'D}}\cos^2\frac{\theta_L}{2}\ket{\mathbf{rhs}^{L}_q}\ket{0}_{\rm anc}\ket{0}+\ket{\perp}\\
 &\xrightarrow{\text{inv}(A_q) \otimes I}
 \frac{l_q\,\beta_G^2}{2f_q\,\alpha_{F'D}}\cos^2\frac{\theta_L}{2}\ket{\mathbf L_q}\ket{0}_{\rm anc}\ket{0}+\ket{\perp},
\end{aligned}
\end{equation}
\begin{figure}[htbp]\centering
\includegraphics[width=0.6\textwidth]{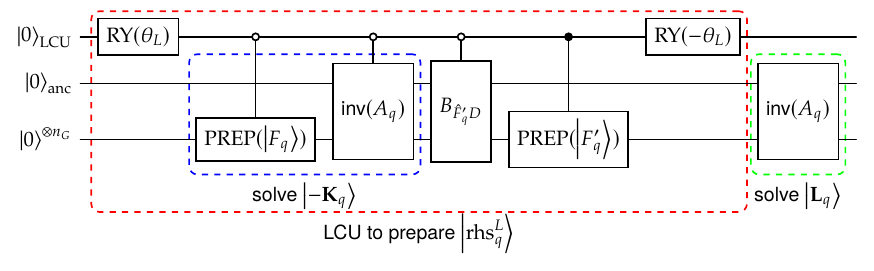}
\caption{Circuit for solving the Marchenko equation from $K_q$ to $L_q$ (Eq.~\eqref{eq:glm-state}), in three stages: an inverse-QSVT solve for the coherent $\ket{-\mathbf K_q}$, a two-term LCU ($\mathrm{RY}(\pm\theta_L)$ on the LCU ancilla) preparing the differentiated right-hand side $\ket{\mathbf{rhs}^L_q}$ coherently, and a second inverse-QSVT solve for $\ket{\mathbf L_q}$.}
\label{fig:glm-solve-circuit}
\end{figure}
where $\ket{F'_q}=-\mathbf F'_q/f'_q$ with $f'_q=\|\mathbf F'_q\|_2$ is the normalized right-hand-side vector prepared by tabulated rotations, $\ket{\mathbf K_q}=\mathbf K_q/k_q$ with $k_q=\|\mathbf K_q\|_2$ is the normalized solution vector of Eq.~\eqref{eq:glmdiscrete}, $\mathbf g_q:=(\widehat F'_qD)\mathbf K_q$ with $g_q=\|\mathbf g_q\|_2$ and $\ket{\mathbf g_q}=\mathbf g_q/g_q$, $\mathbf{rhs}^L_q:=-2\mathbf F'_q-2\mathbf g_q=2f'_q\ket{F'_q}-2g_q\ket{\mathbf g_q}$ with $f_q^L=\|\mathbf{rhs}^L_q\|_2$ and $\ket{\mathbf{rhs}^L_q}=\mathbf{rhs}^L_q/f_q^L$, and $\ket{\mathbf L_q}=\mathbf L_q/l_q$ with $l_q=\|\mathbf L_q\|_2$.
Here $\ket{0}_{\rm anc}$ denotes the zero flag of the ancillas present at each stage---the four encoding ancillas after $B_{A_q}$, the three encoding ancillas after $B_{\widehat F'_qD}$, and one additional QSVT signal qubit after the inversion---and the separate $\ket{0}_{\rm LCU}$ is the LCU ancilla used to prepare the differentiated right-hand side.
The chain then realizes the three-stage solve of Eq.~\eqref{eq:glmdiscrete-deriv} coherently, generating the differentiated right-hand side in the two oracle steps shown in the oracle-level circuit of Fig.~\ref{fig:glm-solve-circuit} while the $\ket{\mathbf K_q}$ register is never measured: one query of the differentiated-kernel block encoding $B_{\widehat F'_qD}$, with normalization scale $\alpha_{F'D}$, acts on the coherent $\ket{\mathbf K_q}$ and produces the kernel-weighted $\ket{\mathbf g_q}$ at amplitude $-g_q\beta_G/(f_q\alpha_{F'D})$, and the two-term LCU ($\mathrm{RY}(\pm\theta_L)$ on the LCU ancilla, $\theta_L=2\arctan\sqrt{f'_q\beta_G/(f_q\alpha_{F'D})}$) then combines the freshly prepared $\ket{F'_q}$ with $\ket{\mathbf g_q}$ into the normalized $\ket{\mathbf{rhs}^{L}_q}$.
The second inverse-QSVT application then yields $\ket{\mathbf L_q}$ at amplitude $l_q\beta_G^2/[2(f_q\alpha_{F'D}+f'_q\beta_G)]$, whose first component, restored by the physical scale $2(f_q\alpha_{F'D}+f'_q\beta_G)/\beta_G^2$, gives $(\mathbf L_q)_0$.
For the $K$-stage alone, the target block carries the first-component amplitude $-\beta_G (\mathbf K_q)_0/f_q$, since $A_q^{-1}\mathbf F_q=-\mathbf K_q$.
Restoring the scale $-f_q/\beta_G$ by signed-amplitude readout fixes the physical value, since the normalized success state alone does not determine $(\mathbf K_q)_0$.
Both inverse QSVT solves reuse the block encoding of $A_q$.
Including the intermediate differentiated-kernel query $B_{\widehat F'_qD}$, one circuit execution at a fixed output point requires $O((\alpha_G/s_G)\log(1/\varepsilon_{{\rm inv},G}))$ block-encoding queries, where $s_G>0$ is a lower bound on the smallest singular value of the unscaled matrix $A_q$.
With $C_G=O(N_G+n_G^2)$ gates per tabulated query and $C_{F,q}=O(N_G)$ gates for right-hand-side preparation, the gate cost per execution is
\begin{equation}
  O\!\left(C_G\frac{\alpha_G}{s_G}
  \log\frac{1}{\varepsilon_{{\rm inv},G}}\right)+C_{F,q}.
\end{equation}
The additional circuit calls needed to reach the prescribed readout precision are accounted for in the following sections.

\section{Error and complexity analysis}
\label{sec:complexity}

In this section, we bound the error in the reconstructed KdV solution at the requested grid points, and separate errors in the scattering data and the Marchenko input kernel from errors in the reference-to-physical coordinate map.
After fixing the map from kernel tolerances to the physical error, we count the gates and classical operations required to obtain all requested values, compare these costs with dense classical solves, and finally assess the conditional quantum advantage.

\subsection{From the reference solution to the physical field}
Let $A=\sigma^2/g$ and $X=\sigma\chi-d$.
With exact coordinate maps, the physical field error is $E_{\rm phys}:=\|v-\widetilde v\|_\infty=|A|\|u-\widetilde u\|_\infty$ on corresponding windows, and for sufficiently smooth solutions and small parameter perturbations it decomposes as
\begin{equation}
 E_{\rm phys}\lesssim |A|E_{\rm ref}+|\Delta A|\|u\|_\infty
 +|A|\left(\|u_X\|_\infty|\Delta X|+\|u_\tau\|_\infty|\Delta\tau|\right)
 +E_{\rm interp}.
 \label{eq:physical-error}
\end{equation}
Here $\Delta X\simeq\chi\Delta\sigma+\sigma\Delta\chi-\Delta d$ and $\Delta A/A\simeq2\Delta\sigma/\sigma-\Delta g/g$; norms refer to the specified output interval, and $E_{\rm interp}$ is the coordinate-map interpolation error.
The physical error therefore enters through two channels. First, the reference-field error $E_{\rm ref}$ accumulates errors from spatial and spectral truncation, quadrature near zero energy, LS discretization, bound-state tail matching, Marchenko quadrature, quantum approximation, and readout. Second, the remaining terms measure errors in the change of variables.
Coefficient-integration errors enter through the high-frequency cubic phase, $|\ee^{8\ii k^3\tilde\tau}-\ee^{8\ii k^3\tau}|\le 8k_{\max}^3|\Delta\tau|$, so $|\Delta\tau|\le\varepsilon_{\mathrm{ph}}/(8k_{\max}^3)$ must be enforced---by a closed-form primitive when available, and otherwise by error-controlled quadrature.
We reconstruct the field from the differentiated Marchenko equation~\eqref{eq:glm-derivative} by reading $u_q=-2(\mathbf L_q)_0$.
This eliminates both the $O(h_o^2)$ stencil truncation and the $1/h_o$ readout amplification of the centered-difference alternative at the price of inheriting the $K$-error through the differentiated right-hand side.
Since only $(\mathbf L_q)_0$ is read, $\eta_L=O(\varepsilon_v)$ suffices with no $h_o$-dependent tightening.
For the right norming constant, $\Delta\log c_j(t)$ includes $12\kappa_j^2t\Delta\kappa_j$; logarithmic storage prevents overflow but does not remove this sensitivity.
Already a single soliton has $\Delta x_c\simeq8\kappa t\Delta\kappa$, so no time-independent bound at fixed physical accuracy is available without additional assumptions: any usable exponent budget for the bound-state factors must retain its explicit time factor.

\subsection{Error bound for the discrete inverse scattering transform}
\label{sec:finite-guarantee}
Here we target the errors of specified finite LS systems, spectral sums and the discrete Marchenko systems, instead of those of an undiscretized whole-line PDE.
We first assemble an error bound for the Marchenko input kernel, with separate contributions from the bound-state terms and the reflection-coefficient quadrature, under the following standing assumptions: $\ell_j=\log c_{R,j}(0)$, the reference time satisfies $|\tau|\le T$, and every kernel argument satisfies $|s|\le S$; the bound-state data satisfy $\kappa_j\le K$, $|\Delta\kappa_j|\le e_\kappa$ and $|\Delta\ell_j|\le e_\ell$ with the same number of bound states and a fixed matching of their indices.
For $|\Delta\tau|\le e_\tau$, the exponent perturbation in $2\ell_j+8\kappa_j^3\tau-\kappa_js$ is at most
\begin{equation}
 \epsilon^{\rm exp}_j=2e_\ell+\left[24T(K+e_\kappa)^2+S\right]e_\kappa
       +8(K+e_\kappa)^3e_\tau.
 \label{eq:bound-exponent-budget}
\end{equation}
With spectral quadrature weights $\omega_\mu$, reflection errors $e_{r,\mu}$,
and a priori bounds $|r_\mu|\le \varrho_\mu$, a uniform finite-kernel error bound is
\begin{equation}
 e_F\le\sum_\mu|\omega_\mu|
       \left(e_{r,\mu}+8|k_\mu|^3\varrho_\mu e_\tau\right)
       +\sum_j B_j(\ee^{\epsilon^{\rm exp}_j}-1)+e_{\rm assembly},
 \label{eq:finite-kernel-bound}
\end{equation}
where $B_j$ bounds the exact exponential term on the argument/time domain and $e_{\rm assembly}$ includes finite-arithmetic kernel assembly.
For the derivative of the input kernel, multiply each continuous-spectrum node error in the sum by $|k_\mu|$.
Replace each bound-state term by $B_j[(K+e_\kappa)(\ee^{\epsilon^{\rm exp}_j}-1)+e_\kappa]$ and use the assembly error for $F'$.
This bound follows on subtracting the factors $-\widetilde\kappa_j \ee^{\widetilde a_j}$ and $-\kappa_j \ee^{a_j}$, where $a_j=2\ell_j+8\kappa_j^3\tau-\kappa_js$.
The negative-wavenumber half of the grid is counted in the quadrature sum through the conjugation symmetry of Eq.~\eqref{eq:reality}, although only positive nodes are measured; spectral truncation and quadrature-to-integral errors lie outside this finite-sum comparison.

\begin{lemma}[Perturbation of the discrete Marchenko equation]
\label{lem:glm-stability}
Set $W=\sum_p w_p$, $\rho_q=\|A_q^{-1}\|_\infty$ and $K_q^*=\|\mathbf K_q\|_\infty$.
If $\rho_qWe_F<1$, the kernel-perturbed system is invertible and its exact solution obeys
\begin{equation}
 \|\widetilde{\mathbf K}_q-\mathbf K_q\|_\infty
 \le\frac{\rho_qe_F(1+WK_q^*)}{1-\rho_qWe_F}=:E_{K,q}^{\rm data}.
 \label{eq:glm-finite-perturbation}
\end{equation}
\end{lemma}
\begin{proof}
Subtracting $A_q\mathbf K_q=-\mathbf F_q$ from the perturbed equation gives $(A_q+\Delta A_q)(\widetilde{\mathbf K}_q-\mathbf K_q)=-\Delta\mathbf F_q-\Delta A_q\mathbf K_q$.
Each row sum of $\Delta A_q$ is at most $We_F$, so $\|\Delta A_q\mathbf K_q\|_\infty\le We_FK_q^*$, while $\|\Delta\mathbf F_q\|_\infty\le e_F$; since $\rho_qWe_F<1$, the Neumann series gives $\|(A_q+\Delta A_q)^{-1}\|_\infty\le\rho_q/(1-\rho_qWe_F)$, and combining the three bounds yields Eq.~\eqref{eq:glm-finite-perturbation}.
\end{proof}

\begin{lemma}[Perturbation of the differentiated Marchenko equation]
\label{lem:glm-derivative-stability}
Let $\mathbf L_q$ solve the differentiated system
$A_q\mathbf L_q=-2\mathbf F'_q-2(\widehat F'_qD)\mathbf K_q$
in Eq.~\eqref{eq:glmdiscrete-deriv}. Let
$W_{F'}:=\max_p\sum_r |F'(2x_q+y_p+y_r)|\,w_r$ be the weighted row
sum of the unperturbed differentiated kernel at $x_q$, let $e_{F'}$
be the derivative-kernel error, and set
$L_q^*=\|\mathbf L_q\|_\infty$. Under the assumptions of
Lemma~\ref{lem:glm-stability}, the perturbed solution satisfies
\begin{equation}
 \|\widetilde{\mathbf L}_q-\mathbf L_q\|_\infty
 \le
 \frac{\rho_q\bigl[
  2e_{F'}(1+WK_q^*)
  +2(W_{F'}+We_{F'})E_{K,q}^{\rm data}
  +We_FL_q^*
 \bigr]}{1-\rho_qWe_F}
 =:E_{L,q}^{\rm data}.
 \label{eq:glm-derivative-perturbation}
\end{equation}
\end{lemma}

\begin{proof}
The change in the right-hand side is
\begin{equation}
 \Delta\mathbf{rhs}^L_q
 =-2\Delta\mathbf F'_q
  -2\Delta(\widehat F'_qD)\mathbf K_q
  -2\bigl(\widehat F'_qD+\Delta(\widehat F'_qD)\bigr)
      (\widetilde{\mathbf K}_q-\mathbf K_q). 
\end{equation}
The first two terms are bounded in the infinity norm by $2e_{F'}(1+WK_q^*)$.
Since $\|\Delta(\widehat F'_qD)\|_\infty\le We_{F'}$, the perturbed operator has norm at most $W_{F'}+We_{F'}$.
Hence the last term is bounded by $2(W_{F'}+We_{F'})E_{K,q}^{\rm data}$.
Subtracting the two systems gives $(A_q+\Delta A_q)(\widetilde{\mathbf L}_q-\mathbf L_q)=\Delta\mathbf{rhs}^L_q-\Delta A_q\mathbf L_q$.
Using $\|\Delta A_q\mathbf L_q\|_\infty\le We_FL_q^*$ and the Neumann-series inverse bound from Lemma~\ref{lem:glm-stability} yields Eq.~\eqref{eq:glm-derivative-perturbation}.
\end{proof}

\begin{theorem}[Field error on the prescribed finite grid]
\label{thm:finite-output}
Assume the stated finite matrices are invertible and their encoding scales and singular-value lower bounds are supplied or certified.
Use inverse scales $\beta_D=c_Ds_D$ and $\beta_G=c_Gs_G$ with fixed $c_D,c_G\in(0,1)$; the Marchenko lower bound applies to the actual perturbed matrix. Let $\epsilon_{a,D}$ bound each complete LS/overlap success-amplitude error, including inverse-polynomial, compiled-unitary and state-preparation error.
Let the two reference probabilities entering the readout each have estimation error at most $\eta_{p,D}$.
Then
\begin{equation}
 e_{r,k}\le e_{r,k}^{\rm input}
 +R_k\left(\epsilon_{a,D}+2\sqrt2\eta_{p,D}\right).
 \label{eq:reflection-budget}
\end{equation}
Here $e_{r,k}^{\rm input}$ bounds errors in the supplied LS data relative to the chosen finite target.
Use $e_F$ by Eq.~\eqref{eq:finite-kernel-bound}, and assume $\rho_qWe_F<1$. Let $\epsilon_{a,G,q}$ be the complete Marchenko success-amplitude error and $\eta_{p,G,q}$ its real-reference probability error; for the $L$-stage, $\epsilon_{a,G,q}$ is understood as the complete amplitude error of the whole two-stage circuit, thereby including the $K$-stage's quantum errors, while only the $K$-stage's data error enters separately through the differentiated right-hand side.
With the known readout scale $\widetilde R_{G,q}=\|\widetilde F_q\|_2/\beta_G$, set
\begin{equation}
 E_K=\max_q\left[E_{K,q}^{\rm data}
 +\widetilde R_{G,q}(\epsilon_{a,G,q}+2\eta_{p,G,q})
 +e_{{\rm scale},q}\right],
 \label{eq:component-budget}
\end{equation}
This component bound is used in the stencil comparison below.
For the exactly differentiated field of Eq.~\eqref{eq:glm-derivative-recovery}, the $L$-stage reads the field off directly and inherits the $K$-stage error through the differentiated right-hand side (Lemma~\ref{lem:glm-derivative-stability}); with the $L$-stage readout scale $\widetilde R^L_{G,q}=2(\widetilde f_q\alpha_{F'D}+\widetilde f'_q\beta_G)/\beta_G^2$ accounting for the coherent two-stage (product) amplitude in Eq.~\eqref{eq:glm-state}, set
\begin{equation}
 E_L=\max_q\left[E_{L,q}^{\rm data}
 +\widetilde R^L_{G,q}(\epsilon_{a,G,q}+2\eta_{p,G,q})
 +e_{{\rm scale},q}\right].
 \label{eq:component-budget-L}
\end{equation}
The last term bounds scale-recovery rounding.
At corresponding reference nodes, the physical finite-grid field error is at most
\begin{equation}
 E_{v,\rm finite}\le 2|A+\Delta A|E_L+E_{\rm map},\qquad A=\sigma^2/g,
 \label{eq:finite-output-bound}
\end{equation}
For comparison, a centered-difference stencil with spacing $h_o$,
\begin{equation}
 u_q\simeq-\frac{K(x_q+h_o,0)-K(x_q-h_o,0)}{h_o},\qquad
 |\delta u_q|\le\frac{2\eta_K}{h_o}+O(h_o^2),
 \label{eq:derivative-error}
\end{equation}
instead gives $|A|\,(2E_K/h_o+O(h_o^2))+E_{\rm map}$, where $\eta_K$ denotes the readout tolerance on $(\mathbf K_q)_0$ entering through $E_K$ of Eq.~\eqref{eq:component-budget}; this forces the tightened readout $\eta_K=O(h_o\varepsilon_v)$.
Here $E_L$ is the Marchenko solve error and $E_{\rm map}$ is the map error of the decomposition of Eq.~\eqref{eq:physical-error}, $E_{\rm interp}$ being the interpolation part of $E_{\rm map}$.
If all failure probabilities, including failure to recover the prescribed bound-state data, sum to at most $\delta_{\rm fail}$, the statement holds with probability at least $1-\delta_{\rm fail}$.
Reconstruction from left scattering data satisfies the same bound through the mirrored problem of Section~\ref{sec:ist}, with constants evaluated for that side. 
\end{theorem}

\begin{proof}
A normalized reference matrix element changes by at most the state/operator error, and the two probability estimates of Eq.~\eqref{eq:complex-readout} add at most $2\sqrt2\eta_{p,D}$ to the complex amplitude; rescaling by $R_k$ gives Eq.~\eqref{eq:reflection-budget}, and the triangle inequality together with $|\ee^{a+\Delta a}-e^a|\le e^a(\ee^{|\Delta a|}-1)$ then gives Eq.~\eqref{eq:finite-kernel-bound}.
Lemma~\ref{lem:glm-stability} propagates the kernel error to the $K$-stage solution, and restoring the physical scale $\widetilde R_{G,q}$ with its rounding term $e_{{\rm scale},q}$ gives Eq.~\eqref{eq:component-budget}; for comparison, subtracting two stenciled values at spacing $h_o$ amplifies the same budget by a factor of $1/h_o$ in Eq.~\eqref{eq:derivative-error}.
For the adopted exactly differentiated field, Lemma~\ref{lem:glm-derivative-stability} replaces the stencil difference, and the $L$-stage error of Eq.~\eqref{eq:component-budget-L} inherits the $K$-stage error through $(\widehat F'_qD)$.
Assembling Eqs.~\eqref{eq:finite-kernel-bound}, \eqref{eq:glm-derivative-perturbation} and the readout scales yields Eq.~\eqref{eq:finite-output-bound}, and collecting all failure events into $\delta_{\rm fail}$ by the union bound, which does not require independence, completes the proof.
\end{proof}

For a singular-value lower bound $s_G$ valid for both the reference and perturbed Marchenko matrices, $\rho_q\le\sqrt d/s_G$ and $K_q^*\le\rho_q\|\mathbf F_q\|_\infty$, with $d$ the active Marchenko dimension, while in the weak-kernel regime $\|\widehat F_qD\|_\infty<1$ the cheaper certificate $\rho_q\le(1-\|\widehat F_qD\|_\infty)^{-1}$ suffices.
These bounds are evaluated once on the specified finite grid; they certify that grid only, and no dense singular-value computation enters the quantum query cost.
Finally, the map error is bounded through the same first-order decomposition, with $V_0=\|u\|_\infty$, $V_X=\|u_X\|_\infty$ and $V_\tau=\|u_\tau\|_\infty$ on the intervening domain,
$E_{\rm map}\le|\Delta A|V_0+|A+\Delta A|(V_X|\Delta X|+V_\tau|\Delta\tau|) +E_{\rm interp}$, provided these bounds hold on the intervening domain.

The LS data perturbation can also be bounded on the fixed input grid.
For unchanged grids and incident/reference plane waves, let $\|\Delta U\|_2\le e_U$, $\|\Delta T\|_2\le e_T$ and $a=\|T\|_2e_U+\|U\|_2e_T+e_Te_U<s_D$; then the resolvent identity gives
\begin{equation}
 \|\Delta\psi\|_2\le\frac{a}{s_D(s_D-a)},\qquad
 e_{r,k}^{\rm input}\le\frac{hN}{2k}
 \left[\frac{e_U}{s_D}+(\|U\|_2+e_U)\frac{a}{s_D(s_D-a)}\right].
 \label{eq:ls-input-certificate}
\end{equation}
If each implemented encoding or adjoint is within full-unitary norm error $\zeta_U$ of the ideal one, $d_q$ queries contribute at most $d_q\zeta_U$; including projected-rotation, preparation and overlap errors gives, conservatively,
\begin{equation}
 \epsilon_a\le\epsilon_{\rm poly}+d_q\zeta_U+
 \sum_{j=0}^{d_q}|\Delta\phi_j|+\epsilon_{\rm prep}+\epsilon_{\rm overlap}.
 \label{eq:compiled-error}
\end{equation}

\begin{lemma}[Spectral truncation and quadrature defects]
\label{lem:consistency-defects}
Let $F_c$ denote the Fourier integral in Eq.~\eqref{eq:kernel} and approximate it by a midpoint sum on $[-k_{\max},k_{\max}]$ with spacing $\delta k$.
Use Simpson weights with spacing $h_G$ on $[0,Y_q]$ for the Marchenko system.\\
(i) If an independent tail estimate gives $|r(k,t)|\le C_r\ee^{-\gamma_r|k|}$ for $|k|>k_{\max}$, the spectral truncation contributes
\begin{equation}
 e_{F,\rm trunc}\le\frac{C_r}{\pi\gamma_r}\ee^{-\gamma_r k_{\max}}.
 \label{eq:spec-trunc}
\end{equation}
(ii) If $r(\cdot,t)\in C^2([-k_{\max},k_{\max}])$ and $|s|\le S$, the midpoint quadrature contributes
\begin{equation}
 e_{F,\rm quad}\le\frac{k_{\max}\,\delta k^2}{24\pi}
 \bigl(\|r''\|_\infty+2S\|r'\|_\infty+S^2\|r\|_\infty\bigr).
 \label{eq:spec-quad}
\end{equation}
(iii) Let $\mathcal Q_q$ be composite Simpson quadrature on $[0,Y_q]$ with spacing $h_G$ and an even number of subintervals.
Hold the auxiliary grid fixed during differentiation.
For $a_p=2x_q+y_p$, set
\begin{equation}
  \phi_{K,p}(z)=K(x_q,z)F(a_p+z),\qquad
  \phi_{L,p}(z)=L(x_q,z)F(a_p+z)+2K(x_q,z)F'(a_p+z).
\end{equation}
For $J\in\{K,L\}$, define $(\mathbf r_{J,q})_p=\mathcal Q_q[\phi_{J,p}] -\int_0^\infty\phi_{J,p}(z)\,\dd z$.
Let $\mathcal D_{4,J,q}$ bound $|\partial_z^4\phi_{J,p}|$ on $[0,Y_q]$ uniformly over the rows, and let $M_{K,q}$ and $M_{L,q}$ bound $|K(x_q,z)|$ and $|L(x_q,z)|$ for $z\ge Y_q$.
Then
\begin{equation}
\begin{aligned}
 \|\mathbf r_{K,q}\|_\infty
 &\le \frac{Y_qh_G^4}{180}\mathcal D_{4,K,q}
      +M_{K,q}\mathcal T_F(Y_q),\\
 \|\mathbf r_{L,q}\|_\infty
 &\le \frac{Y_qh_G^4}{180}\mathcal D_{4,L,q}
      +M_{L,q}\mathcal T_F(Y_q)+2M_{K,q}\mathcal T_{F'}(Y_q),
\end{aligned}
\label{eq:glm-quad}
\end{equation}
where $\mathcal T_H(Y_q)=\sup_{a\ge a_0}\int_{Y_q}^\infty |H(a+z)|\,\dd z$ for $H\in\{F,F'\}$ and $a_0=2\min_q x_q$.
If $|F_c(s)|\le C_F\ee^{-\gamma_Fs}$ and $|F_c'(s)|\le C_{F'}\ee^{-\gamma_{F'}s}$ separately for $s\ge a_0+Y_q$, with $\gamma_F,\gamma_{F'}>0$, then
\begin{equation}
  \begin{aligned}
   \mathcal T_F(Y_q)
 &\le \frac{C_F}{\gamma_F}\ee^{-\gamma_F(a_0+Y_q)}
      +\sum_j\frac{c_j^2}{\kappa_j}\ee^{-\kappa_j(a_0+Y_q)},\\
 \mathcal T_{F'}(Y_q)
 &\le \frac{C_{F'}}{\gamma_{F'}}\ee^{-\gamma_{F'}(a_0+Y_q)}
      +\sum_j c_j^2\ee^{-\kappa_j(a_0+Y_q)},
  \end{aligned}
\end{equation}
where $c_j$ is evaluated at the reconstruction time.
\end{lemma}

\begin{proof}
(i) is the triangle inequality on the two discarded tails under the decay certificate.
(ii) is the composite midpoint error $(b-a)\delta k^2\|g''\|_\infty/24$ applied to $g(k)=r(k)\ee^{\ii ks}$, with $g''=\ee^{\ii ks}(r''+2\ii sr'-s^2r)$ and $|s|\le S$.
For (iii), split each residual at $Y_q$.
The composite Simpson bound on $[0,Y_q]$ and the absolute tail integrals give Eq.~\eqref{eq:glm-quad}; integrating the exponential envelopes yields the bounds for $\mathcal T_F$ and $\mathcal T_{F'}$.
With the discrete operators fixed, removing the two residuals gives
\begin{equation}
 A_q\Delta\mathbf K_q=-\mathbf r_{K,q},\qquad
 A_q\Delta\mathbf L_q
 =-\mathbf r_{L,q}-2(\widehat F'_qD)\Delta\mathbf K_q.
\end{equation}
Thus $\|\Delta\mathbf K_q\|_\infty\le
\rho_q\|\mathbf r_{K,q}\|_\infty$ and $\|\Delta\mathbf L_q\|_\infty
 \le \rho_q\bigl(\|\mathbf r_{L,q}\|_\infty
       +2W_{F'}\rho_q\|\mathbf r_{K,q}\|_\infty\bigr)$.
These consistency errors are separate from kernel perturbations,
which are controlled by Lemmas~\ref{lem:glm-stability}
and~\ref{lem:glm-derivative-stability}. A continuum field estimate
also requires LS consistency and spectral approximation bounds for
$F$ and $F'$.
\end{proof}

\begin{remark}[Choosing a target tolerance]
The budget chain allocates the field tolerance $\varepsilon_v$ from the top down: allocating $E_L\le\varepsilon_v/(2|A|)$ suffices for the finite-grid target under the exactly differentiated field for an exact map, and when comparing with a continuous field the independently bounded consistency error of Lemma~\ref{lem:consistency-defects} is added.
Within $E_L$, the two-stage propagation enters through $(W_{F'}+We_{F'})E_{K,q}^{\rm data}$ in Lemma~\ref{lem:glm-derivative-stability}, so it suffices that $E_{K,q}$ and the derivative-kernel error $e_{F'}$ each receive a fixed fraction of the budget.
\end{remark}

\subsection{Resource cost of the full quantum inverse scattering pipeline}

Here we consider the resource cost of the interface chain for full classical output, including solving the LS system coherently at the initial time, retaining the spectral register, and applying the spectral evolution $U_{\rm evo}(t)$ before the interference readout, so that the reflection coefficient $r_R(k,t)$ is extracted at the requested reference time; the Marchenko input kernel is then assembled classically from the readout scattering data.

Let $C_A,C_G$ be gate costs per LS and Marchenko block-encoding query, including their controlled forms, and let $C_{\rm phase}=O(m^3)$ be the cubic-phase evolution cost of Eq.~\eqref{eq:devo}. The evolution phases are synthesized to a gate-phase tolerance $\varepsilon_{\rm syn}$, with a per-gate allocation of $O(\varepsilon_{\rm syn}/m^3)$ over the $O(m^3)$ gates; the resulting total phase error enters the reflection-coefficient budget $e_{r,\mu}$ of Eq.~\eqref{eq:finite-kernel-bound} as a fixed fraction of $\varepsilon_v$.
Let $\alpha_A/s_D$ and $\alpha_G/s_G$ be the relevant uniform encoding-to-smallest-singular-value ratios over the retained branches ($k>k_{\rm ret}$ on the LS side).
With right-hand-side preparation included, the gate costs per complete coherent circuit call are
\begin{equation}
\begin{aligned}
  Q_D&=C_{\rm pw}+O\bigl(C_A(\alpha_A/s_D)\log(1/\varepsilon_{{\rm inv},D})\bigr)+C_U+C_{\rm phase}+C_{\rm overlap}, \\
  Q_{G,q}&=C_{F,q}+O\bigl(C_G(\alpha_G/s_G)\log(1/\varepsilon_{{\rm inv},G})\bigr)
\end{aligned}
 \label{eq:query-costs}
\end{equation}
where $C_{\rm pw}=O(mn+m+n)$ is the gate cost of the plane-wave preparation in Section~\ref{sec:lsqsvt}, $C_U=O(N)$ the gate cost of applying the potential block encoding during readout in Section~\ref{sec:overlap}, $C_{\rm overlap}=O(N)$ the reference-interference circuit cost, $C_{F,q}=O(N_G)$ an upper bound on the gate cost of either right-hand-side preparation ($\mathbf F_q$ or $\mathbf F'_q$) in Section~\ref{sec:qinverse}, and $\varepsilon_{{\rm inv},D},\varepsilon_{{\rm inv},G}$ the inverse-polynomial synthesis precisions of the two inversions.
The inverse-polynomial synthesis precision (denoted $\varepsilon_{\rm inv}$ in Appendix~\ref{app:qsvt-inverse}) enters the accounting twice: in the amplitude error through $\epsilon_{\rm poly}\le\epsilon_{a,D}$ (Eq.~\eqref{eq:compiled-error}), and in the query count through the explicit factor $\log(1/\varepsilon_{\rm inv})$ per inversion in Eq.~\eqref{eq:query-costs}.
The exactly differentiated Marchenko stage solves two systems with the same operator $A_q$: the block encoding and inverse-QSVT circuit are built once and reused for $\mathbf K_q$ and $\mathbf L_q$, and the differentiated right-hand side is generated coherently from $\ket{\mathbf K_q}$ by one differentiated-kernel block-encoding query plus a two-term LCU, without measuring or tomographically reading $\mathbf K_q$.
Per output point the Marchenko cost and its readout scale become
\begin{equation}
 Q^{\rm der}_{G,q}=2Q_{G,q}+C_{\widehat F'D}+C_{\rm LCU},\qquad
 R^{L}_{G,q}=\frac{2(f_q\alpha_{F'D}+f'_q\beta_G)}{\beta_G^2},
 \label{eq:glm-cost-deriv}
\end{equation}
where $C_{\widehat F'D}$ and $C_{\rm LCU}$ are the costs of the differentiated-kernel block-encoding query and the two-term LCU, $f_q^L=\|\mathbf{rhs}^{L}_q\|_2$, and $\alpha_{K,q}=\frac{f_q^L\beta_G}{2(f_q\alpha_{F'D}+f'_q\beta_G)}$ is the coherent right-hand-side preparation amplitude of Eq.~\eqref{eq:glm-state}: the coherent two-stage (product) amplitude raises the readout scale by the single factor $1/\alpha_{K,q}$ relative to a standalone solve.
The number of calls required to estimate an amplitude also depends on the readout scale.
Define the physical readout scales
\begin{equation}
 R_k=\frac{hN\alpha_U}{2k\beta_D},\qquad R_{G,q}=\frac{f_q}{\beta_G}.
 \label{eq:readout-scales}
\end{equation}
For fixed-index reference interference and quantum amplitude estimation, a conservative cost for 
the reflection coefficients at all retained positive spectral nodes $k>k_{\rm ret}$ (the threshold and smaller nodes are solved classically and charged to $C_{\rm pre}$) and $N_o$ classical field outputs is
\begin{equation}
 C_{\rm qc}=C_{\rm pre}+C_{\rm kernel}+C_{\rm bound}
 +\sum_{k>k_{\rm ret}}Q_D\max\{1,R_k/\varepsilon_r\}
 +\sum_{q=1}^{N_o}Q^{\rm der}_{G,q}\max\{1,R^{L}_{G,q}/\eta_L\},
 \label{eq:cqc}
\end{equation}
where $\varepsilon_r$ is the per-node reflection precision target and $\eta_L$ the readout tolerance on $(\mathbf L_q)_0$; no stencil spacing $h_o$ enters the differentiated readout. Let $N_{\rm fb}$ denote the number of spectral nodes handled by the classical dense fallback. The one-time preprocessing complexity is $C_{\rm pre}=O(N_kN\,n)+O(N_{\rm fb}N^3)$, collecting only the classical construction of the oracles, whose execution costs are charged per query in Eq.~\eqref{eq:query-costs}: the coordinate maps and resampling of Section~\ref{sec:unified-en} at $O(N)$ per grid, the joint value tabulation of Section~\ref{sec:quantum} storing $O(N_kN)$ angles at $O(n)$ each, and the threshold-split classical dense solves at the $N_{\rm fb}$ fallback spectral nodes at $O(N_{\rm fb}N^3)$. The cubic-phase table of $O(m^3)$ angles and the inverse-polynomial phase synthesis are charged downstream at per-node and per-shot rates. The kernel complexity is $C_{\rm kernel}=O\bigl(S_F(N_k+N_s)\bigr)$, assembling and loading the scattering-derived kernel on $S_F$ sample points. The discrete-spectrum complexity reads
\begin{equation}
 C_{\rm bound}
 = O\!\left(
 \sum_{j=1}^{N_s}
 \frac{N+C_H\alpha_H/\delta E_j}{p_j}
 \left[\log\frac{N_s}{\delta_B}+\frac{\log(2/\delta_j)}{e_\ell^2 |a_{m,j}|^4}\right]
 \right).
\end{equation}
with $p_j$ the trial-overlap lower bound, $\delta E_j$ the target energy resolution, $C_H$ the gate count for one Hamiltonian block-encoding query on the bound-state grid, $\delta_B$ the completeness failure budget and $\delta_j$ the readout failure budget of bound state $j$ in Section~\ref{sec:qpe}, and the second bracket term the norming-constant tail readout, in which each eigenstate sample costs one amplified QPE run and the log-norming tolerance $e_\ell$ requires precision $O(e_\ell|a_{m,j}|^2)$ on the matching-node probability $|a_{m,j}|^2$ (Section~\ref{sec:qpe}).
Substituting the per-query gate counts of the tabulated construction, $C_A=O(N+n^2)$, $C_G=O(N_G+n_G^2)$ and $C_{F,q}=O(N_G)$, and writing $R=\max_k R_k$ and $R^L=\max_q R^L_{G,q}$, gives the following summary.
\begin{theorem}[Quantum-resource complexity of full classical output]
\label{thm:quantum-complexity}
Under the interface constructions of Propositions~\ref{prop:ls-encoding} and \ref{prop:glm-encoding} and the budgets of Theorem~\ref{thm:finite-output}, the total quantum-resource cost of producing the scattering table over the retained spectral nodes and the field at $N_o$ output points is
\begin{equation}
\begin{aligned}
 C_{\rm qc}={}&O(N_kN\,n)+O(N_{\rm fb}N^3)+O\bigl(S_F(N_k+N_s)\bigr)+O\!\left(
 \sum_{j=1}^{N_s}
 \frac{N+C_H\alpha_H/\delta E_j}{p_j}
 \left[\log\frac{N_s}{\delta_B}+\frac{\log(2/\delta_j)}{e_\ell^2 |a_{m,j}|^4}\right]
 \right)\\
 &+O\!\left(
 N_kN\,\frac{\alpha_A}{s_D}\log\frac{1}{\varepsilon_{{\rm inv},D}}\max\Bigl\{1,\frac{R}{\varepsilon_r}\Bigr\}
 +N_o\,N_G\,\frac{\alpha_G}{s_G}\log\frac{1}{\varepsilon_{{\rm inv},G}}\max\Bigl\{1,\frac{R^L}{\eta_L}\Bigr\}
 \right),
\end{aligned}
 \label{eq:cqc-expanded}
\end{equation}
with the one-time components defined below Eq.~\eqref{eq:cqc} and the readout scales of Eq.~\eqref{eq:readout-scales}.
\end{theorem}
\begin{proof}
Assemble the per-interface costs of Eq.~\eqref{eq:query-costs}, the two-stage Marchenko cost of Eq.~\eqref{eq:glm-cost-deriv}, the readout amplifications of Section~\ref{sec:overlap} and the one-time costs defined below Eq.~\eqref{eq:cqc}; the factor of two from the shared-operator $K$- and $L$-stage solves and the downstream phase-synthesis terms are absorbed into the $O$ notation.
\end{proof}
Failure probabilities introduce logarithmic factors: each probability estimated to tolerance $\eta_p$ with failure probability $\delta_p$ requires $\lceil\log(2/\delta_p)/(2\eta_p^2)\rceil$ shots by Hoeffding's bound. If ordinary sampling replaces amplitude estimation, the probability-precision cost becomes quadratic rather than linear, and if normalized success states are prepared instead, their amplification or repetition costs must be included separately.
The accounting above is developed for a single output time. For $N_t$ output times, the coherent pipeline---direct scattering, cubic-phase evolution and readout---is repeated at each time because the readout state cannot be cloned. Bound-state data already read into a classical table can be reused; the following classical table mode is cheaper.

\begin{remark}[Classical evolution of tabulated scattering data]
\label{rem:table-mode}
A cheaper alternative for $N_t$ output times is to read out the initial scattering data at $t=0$ into a classical table and update it classically, $r_R(k,t)=r_R(k,0)\ee^{8\ii k^3t}$ and $c_j(t)=c_j(0)\ee^{4\kappa_j^3t}$, at cost $O(N_t(N_k+N_s))$.
The costs of computing the initial reflection coefficients and bound-state data are then paid once, while the kernel-assembly, Marchenko and output costs are summed over $N_t$.
This classical table decouples the direct and inverse stages and replaces the quantum evolution by a classical phase update.
\end{remark}

Given Theorem~\ref{thm:finite-output} together with fixed stability and scale bounds, the allocation $e_{r,k}=\eta_L=O(\varepsilon_v)$ is sufficient when all other contributions receive fixed budget fractions. With the per-node precision targets $\varepsilon_r$ and $\eta_L$, the readout factors in Eq.~\eqref{eq:cqc} scale as $O(R_k/\varepsilon_r)$ and $O(R^L_{G,q}/\eta_L)$, hence as $O(R_k/\varepsilon_v)$ and $O(R^L_{G,q}/\varepsilon_v)$ for amplitude estimation, and as their squares for ordinary sampling, with logarithmic failure-probability factors.
The accounting retains two structural costs---input loading at least linear in the number of supplied table values and the $\Omega(N_o)$ output operations of full classical output---while a quantum-state output or a few observables would constitute a separate, cheaper task. Concrete gate instances for the tabulated construction are listed in Section~\ref{app:gate-instances}.

\subsection{Conditional quantum advantage}
\label{subsec:quantum speedup}
Here we compare the quantum and classical computational costs of executing the same task, namely the full classical field output at the stated accuracy, taking the dense implementation of the same IST pipeline as the classical reference; the detailed comparison against the more efficient classical methods is deferred to Appendix~\ref{app:stronger-classical}.

For a direct comparison, the classical reference solves the LS system $\mathcal A(k)\psi=e_{-k}$ independently at the $N_k$ spectral nodes and the Marchenko system $A_q\mathbf K_q=-\mathbf F_q$ independently at the $N_o$ output points; a dense $d\times d$ solve costs $O(d^3)$, so the direct and inverse stages cost $O(N_kN^3)$ and $O(N_oN_G^3)$, respectively, giving the classical cost
\begin{equation}
 C_{\rm cc}=O(N_kN^3)+O(N_oN_G^3).
 \label{eq:cc-dense}
\end{equation}
With the quantum cost $C_{\rm qc}$ of Theorem~\ref{thm:quantum-complexity}, the complexity ratio between the classical and quantum procedures is
\begin{equation}
 \mathcal S=\frac{C_{\rm cc}}{C_{\rm qc}}
 =O\!\left(
 \frac{N_kN^3+N_oN_G^3}
 {N_kN\,\frac{\alpha_A}{s_D}\log\frac1{\varepsilon_{{\rm inv},D}}\max\{1,R/\varepsilon_r\}
 +N_oN_G\,\frac{\alpha_G}{s_G}\log\frac1{\varepsilon_{{\rm inv},G}}\max\{1,R^L/\eta_L\}
 }
 \right),
 \label{eq:speedup-ratio}
\end{equation}
where $R=\max_kR_k$ and $R^L=\max_qR^L_{G,q}$; the terms not amplified by the readout factors, namely the preprocessing, kernel and bound-state terms, are omitted from the display.

The ratio is favorable in the refinement regime of a fixed physical problem: at fixed domain, spectral window and potential, the LS encoding ratio $\alpha_A/s_D$ is grid-independent (the uniform bound of Remark~\ref{rem:ls-conditioning} tends to $2L/k_{\rm ret}$, and $s_D$ converges to its continuum Fredholm value), and the LS readout scale $R_k=L\alpha_U/(k\beta_D)$ is likewise grid-independent; the same holds for $\alpha_G/s_G$ on the Marchenko side, while the differentiated readout scale $R^L_{G,q}$ grows only as $\sqrt{N_G}$ through $f_q^L=\|\mathbf{rhs}^L_q\|_2$.
With moderate conditioning and amplitude estimation for the readout, the query-side ratio therefore scales as $N^2$ for the direct stage and as $N_G^{3/2}$ for the inverse stage. This is a query-side comparison; the preprocessing term is subleading only under the additional assumption $N_{\rm fb}=O(1)$.
A practical quantum advantage is thus expected once $N^2\gg(\alpha_A/s_D)\log(1/\varepsilon_{{\rm inv},D})\max\{1,R/\varepsilon_r\}$ and $N_G^2\gg(\alpha_G/s_G)\log(1/\varepsilon_{{\rm inv},G})\max\{1,R^L/\eta_L\}$, that is, for sufficiently large grids $N$ and $N_G$ in this regime, or when the quantum output is retained for a few observables, avoiding point-by-point readout.

Several qualifications clarify the scope of the complexity ratio. First, the encoding ratios quoted above are worst-case estimates: the actual inversion cost is governed by the projection of the right-hand side onto the active singular values, and the effective ratios can be substantially smaller. Second, the ill-conditioned small-$k$ nodes are handled by the certified classical fallback of Remark~\ref{rem:ls-conditioning}.
Independently of these qualifications, the cubic-phase circuit performs the spectral evolution in the spectral domain with $O(m^3)$ continuously parameterized gates, so the query-side complexity is independent of the evolution time.

\section{Numerical experiments}
\label{sec:numerics}

In this section we validate the quantum framework of Sections~\ref{sec:quantum} and \ref{sec:complexity}.
The experiments distinguish circuit verification from finite-grid accuracy: small systems test individual components and their closed-loop composition, larger grids assess the standard KdV cases and reduction maps, and refinement diagnostics probe the error sources of Section~\ref{sec:complexity}. 

All circuits are evaluated in statevector simulation by applying explicit unitary matrices and reading exact probabilities, except in the finite-shot test; the QSVT phases are synthesized numerically for the polynomial of Appendix~\ref{app:quantum-verification}, the value oracles use tabulated rotations, and the large-grid simulations classically evaluate the same bounded inverse polynomials implemented by the ideal QSVT success blocks, as described in Section~\ref{sec:num-kdv}.

\subsection{Small-scale quantum verification}
\label{sec:closed-loop}

We verify the quantum algorithms of Section~\ref{sec:quantum} at small scale: the closed loop and the finite-shot and phase-rounding tests share one test potential; the component tests use a separate small system; and the QPE test targets the discrete-spectrum branch of a separate Dirichlet problem.

\subsubsection{Block encoding, QSVT inversion and amplitude readout}
We first verify each component in isolation on the test potential
\begin{equation}
 u_{\rm comp}(x)=0.12\,\ee^{-(x+0.7)^2}+0.08\,\ee^{-2(x-1)^2},
 \qquad x\in[-3,3),\quad N=8,
 \label{eq:test-component}
\end{equation}
an asymmetric double Gaussian, with the scattering problem evaluated at $k=0.8$; the non-Hermitian LS matrix is small enough that the explicit unitaries can be compared entrywise. Its dilation uses $\alpha_A=1.05\,\|\mathcal A\|_2$ in Eq.~\eqref{eq:dilation}, the inverse polynomial uses smoothing parameter $\beta_{\rm sm}=32$, and the interference test uses the normalized incident plane wave as input and the basis state $\ket{2}$ as reference.
Table~\ref{tab:component} collects the results on this system:
the unitary dilation, the circulant embedding of the outgoing Green matrix and the reference-interference readout agree with their respective targets to machine precision, while the inverse-operator error decreases with the polynomial degree and the circuit success block matches the chosen polynomial to the reported precision.

\begin{table}[htbp]\centering\small
\caption{Block-encoding, inversion and readout errors for the system of Eq.~\eqref{eq:test-component}, grouped by purpose.
Here $B_d$ denotes the degree-$d$ QSVT success block, $\beta=\delta\alpha_A/(2s_{\max})$ its inverse-amplitude scale, where $\delta=s_D/\alpha_A$ is the spectral-window endpoint and $s_{\max}$ the polynomial rescaling factor of Section~\ref{app:qsvt-inverse}, $\|\cdot\|_{\max}$ the entrywise maximum norm, and $\|\cdot\|_2$ the spectral norm.}
\label{tab:component}
\begin{tabular}{@{}ll@{}}\toprule
Value & Quantity \\\midrule
\multicolumn{2}{@{}l}{\emph{Unitary dilation and Green matrix embedding}}\\
$2.7\times10^{-15}$ & $\|B_{\mathcal A}^\dagger B_{\mathcal A}-I\|_{\max}$ of the block-encoding $B_{\mathcal A}$ of Eq.~\eqref{eq:dilation} \\
$4.2\times10^{-16}$ & $\|J^\dagger CJ-T(k)\|_{\max}$ against the exact block of Eq.~\eqref{eq:green-circulant} \\\midrule
\multicolumn{2}{@{}l}{\emph{QSVT inversion}}\\
$7.82\times10^{-1}$ & $\|\beta^{-1}B_d-\mathcal A^{-1}\|_2$ at degree $d=7$ \\
$2.22\times10^{-1}$ & the same at $d=15$ \\
$4.63\times10^{-3}$ & the same at $d=31$ \\
$7.4\times10^{-15}$ & $\|B_{31}-Wp(\Sigma)V^\dagger\|_{\max}$ against the target of Eq.~\eqref{eq:test-inverse-polynomial} \\\midrule
\multicolumn{2}{@{}l}{\emph{Success probability and amplitude readout}}\\
$0.0195$ & $\|B_{31}\ket{e_{-k}}\|^2$, success probability for the prescribed input \\
$4.7\times10^{-15}$ & $|(2p_0^{(R)}-1)+\ii(2p_0^{(I)}-1)-a|$, the readout error against the target amplitude $a$ \\
\bottomrule\end{tabular}\end{table}

\subsubsection{Scattering and reconstruction on a finite grid}

With the components verified in isolation, the closed loop chains these quantum interfaces---the LS and Marchenko block encodings, the QSVT inversion, and the reference-interference readout---end to end on
\begin{equation}
 u_{\rm cl}(x)=0.008\,\ee^{-(x+0.6)^2}+0.004\,\ee^{-2(x-1)^2},
 \qquad x\in[-3,3),\quad N=N_k=8,\quad k_\mu=0.8(\mu-3.5),
 \label{eq:test-closedloop}
\end{equation}
a nonnegative asymmetric potential without negative eigenvalues, so that the chain exercises the continuous spectrum alone and only the four positive spectral points are measured, the negative ones being obtained by conjugation; its weakness keeps the encoding ratios moderate enough for four polynomial degrees.
At $t=0.1$ the Marchenko reconstruction is evaluated at $x_q=-0.5,0,0.5$, using seven Simpson nodes of spacing $0.3$ on $[0,1.8]$. From the measured reflection table we assemble $F$ and $F'$ by the same finite spectral sum, with the factor $\ii k_\mu$ in the latter. The two inverse-QSVT applications share the encoded $A_q$; between them, the circuit coherently combines the differentiated-kernel block encoding with the prepared state $\ket{F'_q}$ as in Eq.~\eqref{eq:glm-state}, tracking the two success flags separately and never measuring $\mathbf K_q$. The final signed readout gives $u=-2(\mathbf L_q)_0$ without a difference stencil.

We compare against classical direct solves of the same two differentiated finite-grid systems. Table~\ref{tab:closedloop} shows that increasing the inverse-polynomial degree reduces the total field error to $1.71\times10^{-9}$ at degree 63. This isolates the error of the differentiated circuit readout on its discrete target.

\begin{table}[htbp]\centering\small
\caption{Finite-grid closed loop with coherent differentiated Marchenko readout. The reflection error is the maximum complex-coefficient error over the spectral nodes. The Marchenko error compares circuit and classical inverse stages with identical numerical reflection inputs. The total field error uses classical direct solves for both stages as the reference; the Marchenko and total field errors are maxima over the three output nodes.}
\label{tab:closedloop}
\begin{tabular}{@{}rrrr@{}}\toprule
Degree & Reflection error & Marchenko error & Total field error \\\midrule
7 & $1.16\times10^{-2}$ & $2.10\times10^{-3}$ & $5.87\times10^{-3}$ \\
15 & $1.74\times10^{-3}$ & $5.38\times10^{-4}$ & $5.21\times10^{-4}$ \\
31 & $2.82\times10^{-6}$ & $1.16\times10^{-6}$ & $2.80\times10^{-6}$ \\
63 & $3.20\times10^{-9}$ & $2.14\times10^{-10}$ & $1.71\times10^{-9}$ \\
\bottomrule\end{tabular}\end{table}

\subsubsection{Sampling error and QSVT phase rounding}
We next vary the shot count and the precision of the QSVT signal phases separately.
For the finite-shot test, the reflection probabilities come from the degree-63 LS circuits, and for each noisy reflection table the final differentiated-readout probabilities are computed by singular-value evaluation of the same degree-31 inverse polynomial implemented by the ideal QSVT success block; this evaluation reproduces the circuit field to within $1.2\times10^{-15}$ on the unrounded input.
Each positive spectral node uses two Bernoulli probabilities, and each output point uses one final real-reference probability.
The RMS error decreases approximately as the inverse square root of the shot count; at $10^5$ shots per probability no realization exceeds the field tolerance of $0.01$, and the observed 97.5\% quantile is consistent with the Hoeffding allocation of Section~\ref{sec:overlap}.

\begin{table}[htbp]\centering\small
\caption{Finite-shot differentiated readout, with 64 realizations per shot count. RMS errors use all realizations and all three output nodes. The quantile and the fraction exceeding $0.01$ are based on the maximum field error in each realization.}
\label{tab:sampling}
\begin{tabular}{@{}rrrr@{}}\toprule
Shots per probability & Field RMS error & 97.5\% max-error quantile & Failure fraction \\\midrule
1000 & $1.14\times10^{-2}$ & $3.25\times10^{-2}$ & 0.688 \\
10000 & $3.48\times10^{-3}$ & $9.68\times10^{-3}$ & 0.031 \\
100000 & $1.12\times10^{-3}$ & $2.52\times10^{-3}$ & 0.000 \\
\bottomrule\end{tabular}\end{table}

For phase rounding, we use degree 31 in the LS and Marchenko circuits and round each QSVT signal phase to multiples of $2\pi/2^p$, where $p$ is the number of fractional-turn bits. Table~\ref{tab:phase} reports the error against the classical finite-grid field and the change from the unrounded degree-31 circuit.
\begin{table}[htbp]\centering\small
\caption{Degree-31 phase rounding: maximum field errors against the classical finite-grid solution and maximum differences from the unrounded circuit.}
\label{tab:phase}
\begin{tabular}{@{}rrr@{}}\toprule
Fractional turn bits & Total field error & Difference from unrounded \\\midrule
8 & $2.08\times10^{-3}$ & $2.08\times10^{-3}$ \\
12 & $3.29\times10^{-5}$ & $3.42\times10^{-5}$ \\
16 & $4.24\times10^{-6}$ & $2.58\times10^{-6}$ \\
\bottomrule\end{tabular}\end{table}

\subsubsection{QPE interface test}
To test the bound-state part of the scattering data separately, we apply QPE to the finite Dirichlet discretization of the P\"oschl--Teller problem
\begin{equation}
 u_{\rm qpe}(x)=-2\operatorname{sech}^2x,
 \qquad x\in[-8,8],\quad N=32\ \text{grid nodes including the endpoints, with homogeneous Dirichlet ghost values at $\pm(8+h)$ and $h=16/31$},
 \label{eq:test-qpe}
\end{equation}
whose bound-state eigenvalue and eigenfunction provide targets for the energy and tail readouts.
The QPE test uses a normalized trial state proportional to $\ee^{-x^2/2}$, controlled exact finite-Hamiltonian exponentials and an inverse QFT, with 6, 8 and 10 phase qubits; the encoded energy window is $[E_{\min}-1,E_{\max}+1]$ for the extremal finite-matrix eigenvalues $E_{\min}$ and $E_{\max}$.
The state conditioned on the ground-state bin is compared with the normalized exact finite-grid eigenvector, and the norming constant is evaluated using the discrete decay exponent $\gamma_h$ of Eq.~\eqref{eq:discrete-tail} at the grid node closest to $x=3$ ($x\simeq2.839$).

\begin{table}[htbp]\centering\small
\caption{QPE for the finite Dirichlet system of Eq.~\eqref{eq:test-qpe}. With $p$ phase qubits, the bin width is $(E_{\max}-E_{\min}+2)/2^p$. The energy error is the absolute deviation from the exact finite-matrix ground-state energy, and the state error is one minus the squared overlap with the exact eigenvector. The relative tail error compares norming constants obtained with the same discrete tail rule.}
\label{tab:qpe}
\begin{tabular}{@{}rrrrr@{}}\toprule
Phase qubits & Bin width & Energy error & State infidelity & Rel.\ tail error \\\midrule
6 & 0.2792 & 0.1166 & $1.02\times10^{-4}$ & 0.1116 \\
8 & 0.0698 & 0.0229 & $2.65\times10^{-6}$ & 0.0250 \\
10 & 0.0174 & 0.0055 & $1.71\times10^{-7}$ & 0.0060 \\
\bottomrule\end{tabular}\end{table}

\subsection{Large-scale simulations for standard KdV cases}
\label{sec:num-kdv}

We test the finite-grid scattering and reconstruction pipeline on five standard KdV cases: one and two solitons, pure radiation, a mixed spectrum, and a near-threshold potential with two bound states, one of them shallow.
Table~\ref{tab:kdv-settings} gives the grids and the number of dense LS fallbacks. The spectral grid follows Eq.~\eqref{eq:kgrid}, the two incidences share the same LS matrix at each positive wavenumber, and the negative-wavenumber data are obtained by conjugation.
On the retained LS branches, we classically evaluate by singular-value decomposition the common bounded inverse polynomial implemented by the ideal QSVT success block, so the retained branches realize the same operator polynomial as the corresponding QSVT inversion.
We switch to a classical dense solve when $\operatorname{cond}_2(\mathcal A(k))>3\times10^3$ according to Remark~\ref{rem:ls-conditioning}; the Marchenko inverse polynomials use the same QSVT-polynomial realization.
For each retained branch family, the production implementation uses $\delta=1/\kappa_{\max}$, degree $\max\{256,\lceil25\kappa_{\max}\rceil\}$ and the SVD rescaling factor $s_{\max}$, as implemented in \texttt{kdv\_scattering\_core.py}.
For computational convenience, we obtain the bound-state eigenpairs with a classical tridiagonal solver on the finer bound-state grids where a QPE simulation would be impractical; the QPE interface is verified separately in Table~\ref{tab:qpe}.
The number of bound states is supplied in advance, and we interpolate the initial potential cubically on a grid spanning the first and last LS sample nodes and estimate each norming constant at a tail node where the eigenvector exceeds $10^{-6}$ of its maximum and which lies at least $6/\kappa_j$ from the corresponding boundary.

All five cases recover the field from the analytically differentiated Marchenko system, using $N_G=127$ active Simpson nodes (128 padded register slots in the corresponding encoding). With $C_j=(2\log c_{R,j}(t)-\log(2\kappa_j))/(2\kappa_j)$ the estimated center of the $j$th soliton, the right kernel is used at and to the right of their mean, and the left kernel is used elsewhere; for pure radiation, the switch is at $x=0$. The one- and two-soliton snapshots use the local window $[\min_j C_j-6.5,\max_j C_j+8]$ intersected with the LS grid. For the nonsoliton reference runs, a dealiased Fourier ETDRK4 solution~\cite{kassam_2005_fourth-order} is interpolated cubically to the specified output nodes.

\begin{table}[htbp]\centering\small
\caption{Discretization of the five standard KdV cases. The bound-state column gives the supplied count followed by the number of eigenproblem grid points. Every Marchenko interval uses $127$ active Simpson nodes. The last column counts dense LS solves among the positive spectral nodes.}
\label{tab:kdv-settings}
\begin{tabular}{@{}llccccc@{}}\toprule
Case & LS interval & $N$ & $N_k$ & Bound states / grid points & Marchenko interval & Dense LS \\\midrule
One soliton & $[-12,12)$ & 256 & 256 & $1/1024$ & $[0,10]$ & $1/128$ \\
Two solitons & $[-16,16)$ & 256 & 256 & $2/1024$ & $[0,10]$ & $1/128$ \\
Pure radiation & $[-24,24)$ & 256 & 256 & $0$/--- & $[0,20]$ & $0/128$ \\
Mixed spectrum & $[-24,24)$ & 256 & 256 & $1/2048$ & $[0,15]$ & $1/128$ \\
Near threshold & $[-64,64)$ & 512 & 512 & $2/4096$ & $[0,20]$ & $7/256$ \\
\bottomrule\end{tabular}\end{table}

Table~\ref{tab:results} summarizes the resulting errors. For the two reflectionless cases, the computed $\max|r_R|$ values are discretization artifacts of the LS-based reflection computation rather than physical content.

\begin{table}[htbp]\centering\small
\caption{Summary of the five standard KdV reference cases.
Errors are discrete window maxima against exact tau functions (the soliton cases) or independent PDE references (the remaining cases).
$E_{\infty,\mathrm{win}}$ is the discrete window maximum of $|u-u_{\rm ref}|$ against the stated reference $u_{\rm ref}$, and $E_{\mathrm{rel}}$ is its ratio to the reference peak; $\max|r_R|$ is the maximum reflection magnitude over the spectral grid.}
\label{tab:results}
\begin{tabular}{@{}lrrrr@{}}\toprule
Case & $t$ & $E_{\infty,\mathrm{win}}$ & $E_{\mathrm{rel}}$ & $\max|r_R|$ \\\midrule
\multirow{2}{*}{one soliton} & 1 & $4.30\times10^{-3}$ & $2.15\times10^{-3}$ & \multirow{2}{*}{$5.91\times10^{-3}$} \\
 & 2 & $4.40\times10^{-3}$ & $2.20\times10^{-3}$ & \\
\multirow{2}{*}{two solitons} & 1.5 & $4.72\times10^{-3}$ & $2.03\times10^{-3}$ & \multirow{2}{*}{$3.09\times10^{-2}$} \\
 & 3 & $4.77\times10^{-3}$ & $1.66\times10^{-3}$ & \\
pure radiation & 0.3 & $1.86\times10^{-4}$ & $9.33\times10^{-4}$ & $9.98\times10^{-1}$ \\
mixed spectrum & 0.3 & $2.15\times10^{-3}$ & $1.07\times10^{-3}$ & $9.18\times10^{-1}$ \\
near threshold & 1 & $1.94\times10^{-3}$ & $8.09\times10^{-4}$ & $9.93\times10^{-1}$ \\
\bottomrule\end{tabular}\end{table}

\subsubsection{Single-soliton translation}
\label{subsubsec:single-soliton}

\begin{figure}[htbp]\centering
\includegraphics[width=0.96\textwidth]{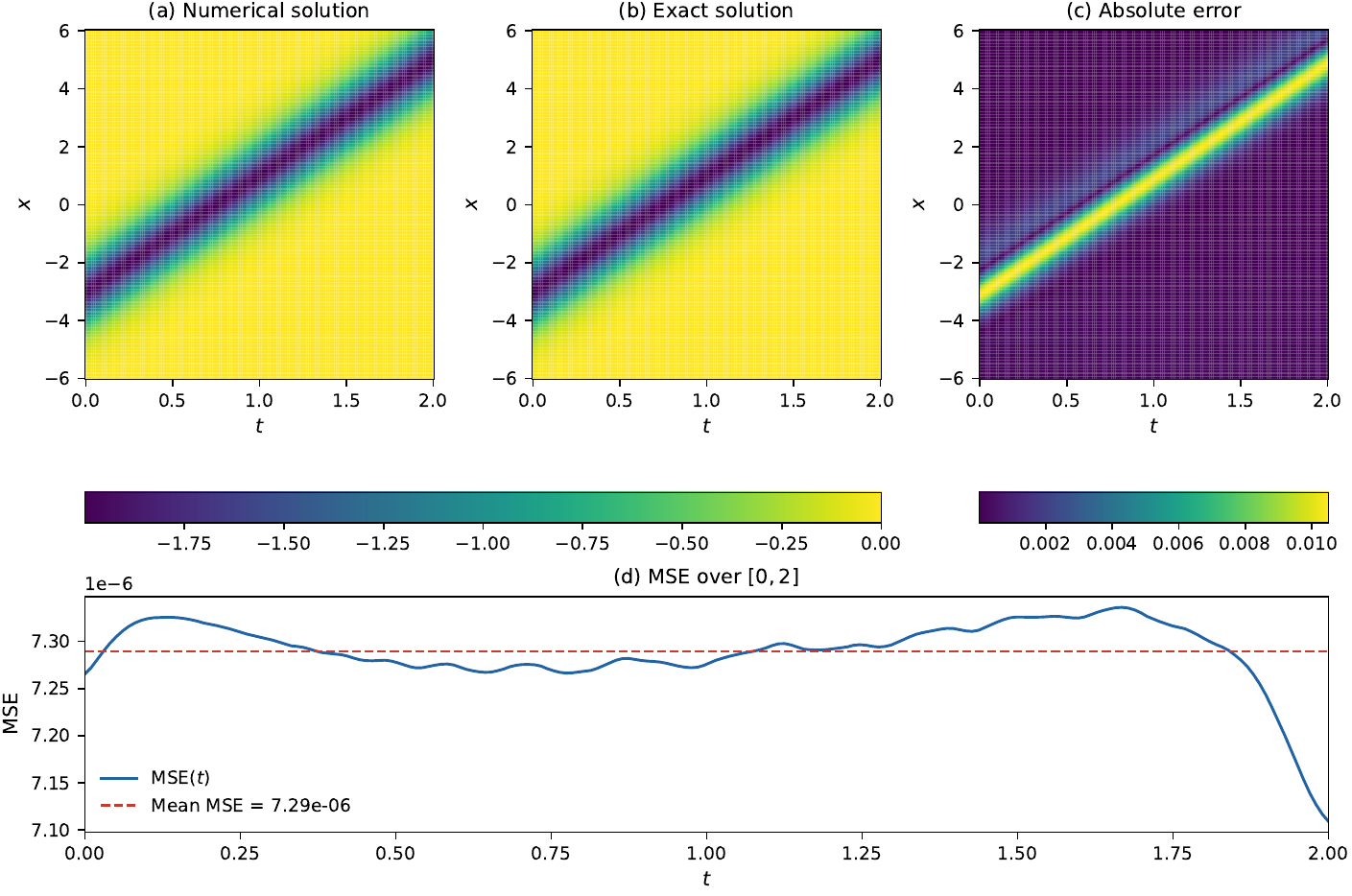}
\caption{Archived spacetime run for one soliton, with 200 equally spaced times in $[0,2]$ and 256 output nodes in $[-6,6]$. (a) Numerical solution; (b) exact solution; (c) absolute error; (d) spatial mean square error at each time, with its temporal mean (dashed).}
\label{fig:case1-spacetime}
\end{figure}

\begin{figure}[htbp]\centering
\includegraphics[width=0.64\textwidth]{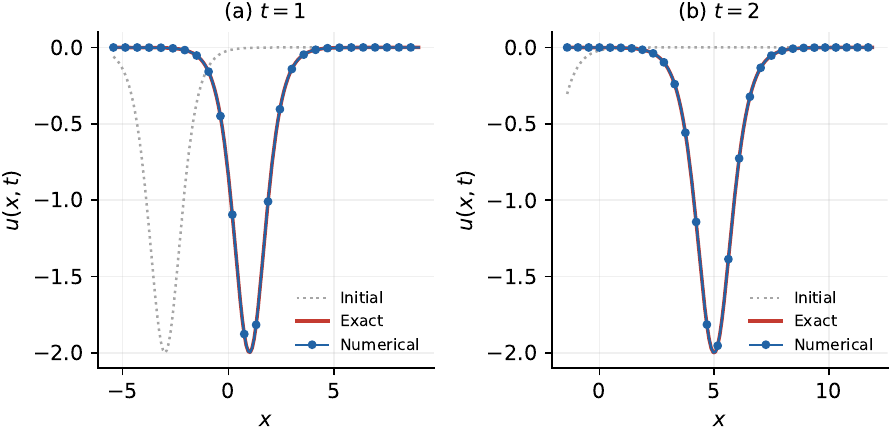}
\caption{One soliton reconstructed from the same initial scattering data at (a) $t=1$ (center $1$) and (b) $t=2$ (center $5$). The gray dotted curve is the initial profile restricted to each output window.}
\label{fig:case1}
\end{figure}

The single-soliton translation test uses the initial condition and reference solution
\begin{equation}
 u_0(x)=-2\kappa^2\operatorname{sech}^2(\kappa(x-x_0)),\qquad
 u(x,t)=-2\kappa^2\operatorname{sech}^2(\kappa(x-x_0-4\kappa^2t)),
 \label{eq:case1}
\end{equation}
with $\kappa=1$ and $x_0=-3$; the extracted value is $\widehat\kappa=1.000010$.
The snapshots at $t=1$ and $t=2$ reuse the same initial scattering data, with 155 and 143 output nodes and pulse centers $1$ and $5$, respectively (Fig.~\ref{fig:case1}); the fixed-window spacetime plot in Fig.~\ref{fig:case1-spacetime} shows the full evolution over $t\in[0,2]$.

\subsubsection{Two-soliton interaction}
\label{subsubsec:two-soliton}

\begin{figure}[htbp]\centering
\includegraphics[width=0.96\textwidth]{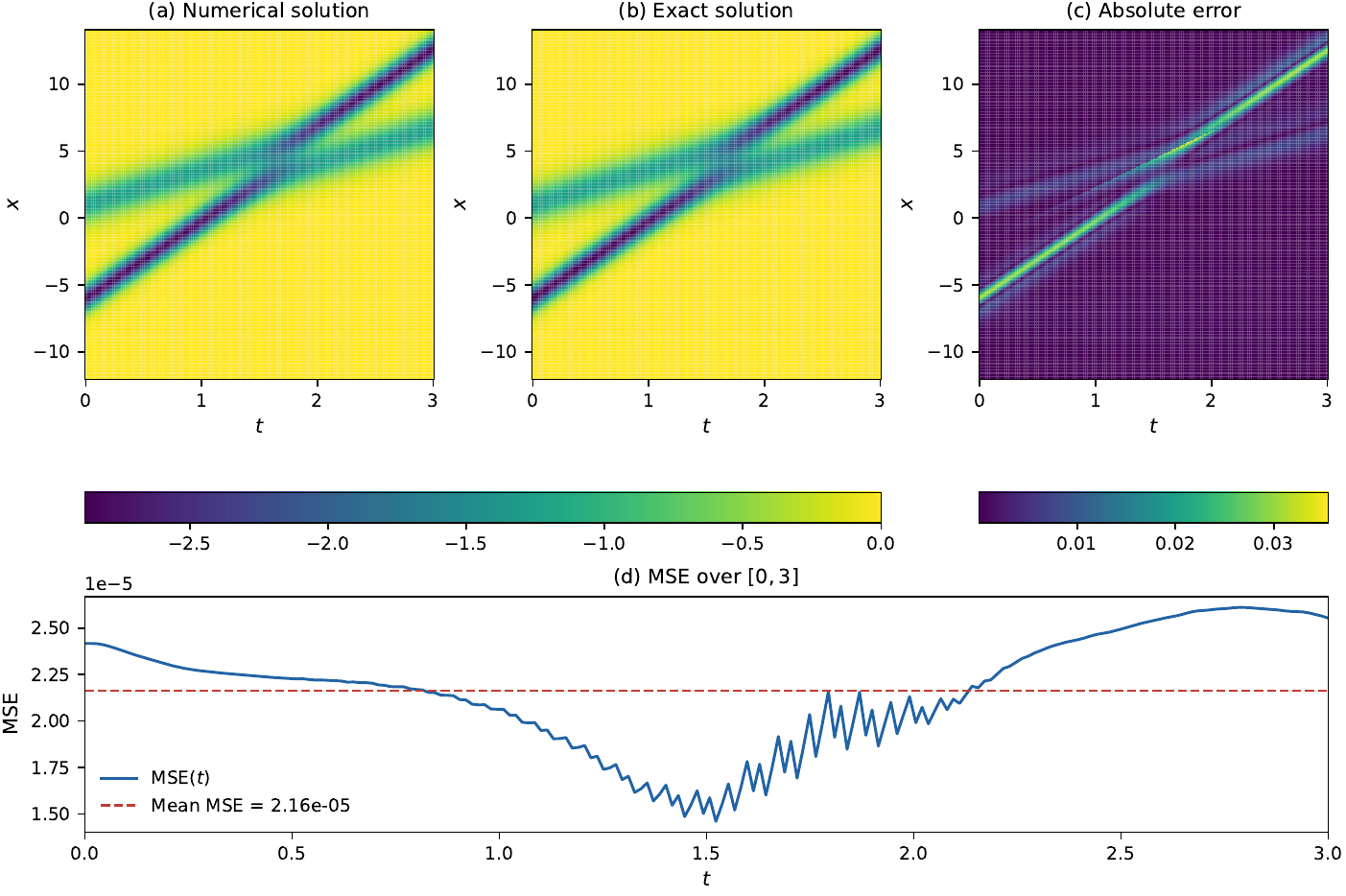}
\caption{Archived spacetime run for the two-soliton collision, with 200 equally spaced times in $[0,3]$ and 256 output nodes in $[-12,14]$. (a) Numerical solution; (b) exact solution; (c) absolute error; (d) spatial mean square error at each time, with its temporal mean (dashed).}
\label{fig:case2-spacetime}
\end{figure}

\begin{figure}[htbp]\centering
\includegraphics[width=0.64\textwidth]{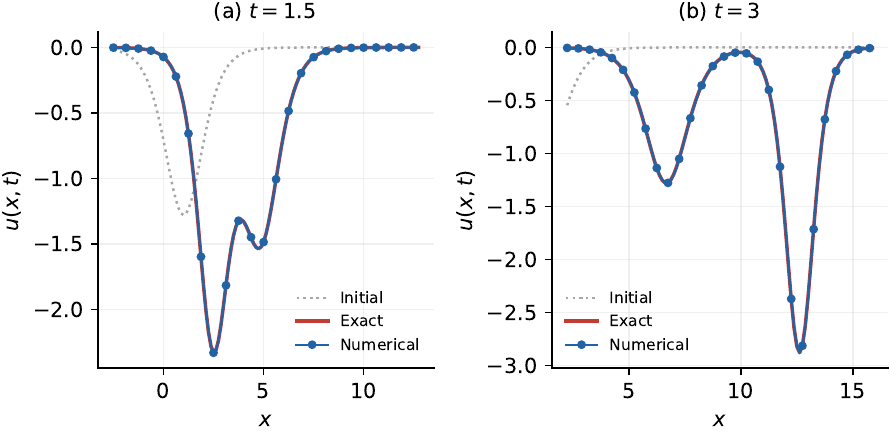}
\caption{Two-soliton reconstruction (a) at $t=1.5$, near the interaction, and (b) at $t=3$, after the collision. The exact reference includes the interaction-induced shifts. The gray dotted curve is the initial profile restricted to each output window.}
\label{fig:case2}
\end{figure}

The two-soliton collision tests the pipeline through a nonlinear interaction with phase shifts.
We denote the tau function by $\mathcal T$ to distinguish it from the effective time $\tau$. The exact field and tau function are
\begin{equation}
 u=-2\partial_x^2\log\mathcal T,\qquad
 \mathcal T=1+\ee^{\eta_1}+\ee^{\eta_2}+A_{12}\ee^{\eta_1+\eta_2},\quad
 A_{12}=\left(\frac{\kappa_1-\kappa_2}{\kappa_1+\kappa_2}\right)^2,
 \label{eq:tau}
\end{equation}
where $\eta_i=2\kappa_i(x-x_i)-8\kappa_i^3t$, with $\kappa_1=1.2$, $\kappa_2=0.8$, $x_1=-6$ and $x_2=-1$. Setting $t=0$ gives the initial field.
The snapshots at $t=1.5$ and $t=3$ use 123 nodes on $[-2.5,12.75]$ and 110 nodes on $[2.25,15.875]$, respectively, and are compared with the exact solution in Fig.~\ref{fig:case2}. Figure~\ref{fig:case2-spacetime} illustrates the collision on a fixed window from a separate archived run.

\subsubsection{Pure radiation without bound states}
\label{subsubsec:radiation}
\begin{figure}[htbp]\centering
\includegraphics[width=0.64\textwidth]{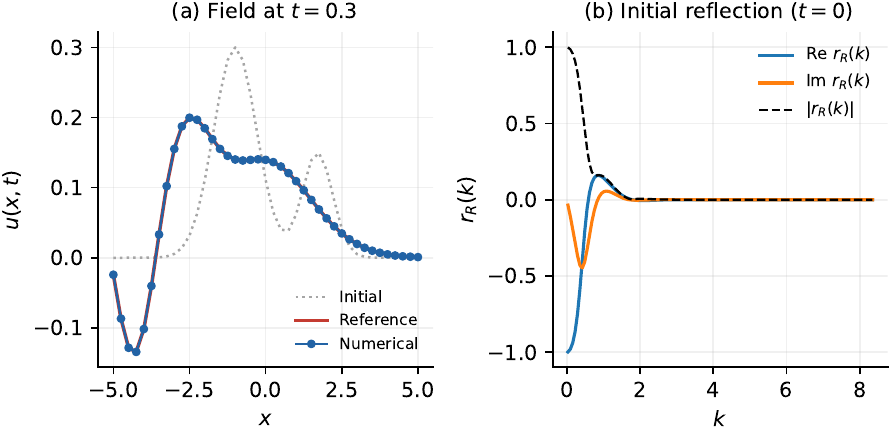}
\caption{Pure radiation without bound states at $t=0.3$.
(a) IST reconstruction against the independent ETDRK4 reference, with the initial profile in gray dots; (b) real part, imaginary part and magnitude of $r_R(k,0)$.}
\label{fig:case3}
\end{figure}

To test the continuous spectrum independently of soliton fitting, we take the asymmetric, nonnegative potential
\begin{equation}
    u_0(x)=0.3\ee^{-(x+1)^2}+0.15\ee^{-2(x-1.7)^2}.
\end{equation}
Its Schr\"odinger operator has no negative eigenvalues, so no bound-state data are inserted and the Marchenko input kernel contains only the inverse Fourier transform of the reflection coefficient, whose magnitude is nearly unity.
At $t=0.3$ we compare on 41 points in $[-5,5]$, spaced by $0.25$, against a periodic ETDRK4 reference that uses 1024 points on $[-32,32)$ and a time step of $10^{-3}$; on the common PDE grid, increasing the resolution to 2048 points changes the reference by $5.55\times10^{-17}$, and comparing time steps $2\times10^{-3}$ and $10^{-3}$ gives a difference of $4.69\times10^{-9}$.
The initial reconstruction error, in the same discrete window norm as $E_{\infty,\mathrm{win}}$, is $2.72\times10^{-4}$. At $t=0.3$, evaluating the left and right reconstructions separately, without the automatic kernel switch, gives a maximum absolute difference of $2.85\times10^{-3}$ over the same 41 nodes, a diagnostic separate from the automatically selected reconstruction of Table~\ref{tab:results}; Figure~\ref{fig:case3} pairs the latter field with the initial complex reflection coefficient.

\subsubsection{One bound state with nonzero reflection}
\label{subsubsec:mixed-spectrum}

\begin{figure}[htbp]\centering
\includegraphics[width=0.64\textwidth]{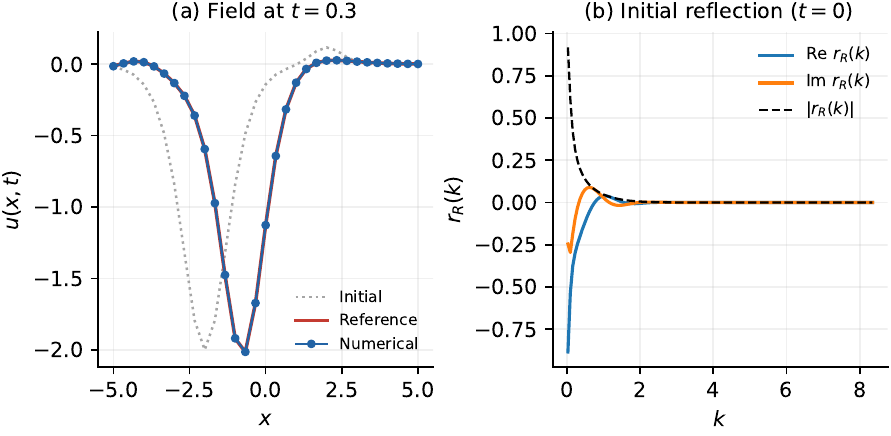}
\caption{One bound state with nonzero reflection at $t=0.3$.
(a) IST reconstruction against the independent ETDRK4 reference, with the initial profile in gray dots; (b) real part, imaginary part and magnitude of $r_R(k,0)$.}
\label{fig:case4}\end{figure}

The profile
\begin{equation}
    u_0(x)=-2\operatorname{sech}^2(x+2)+0.12\ee^{-2(x-2)^2}
\end{equation}
produces one bound state and a nonzero radiation tail within a single initial datum, so that discrete and continuous contributions both enter the Marchenko input kernel.
The extracted bound-state parameter is $\widehat\kappa=0.99993$. At $t=0.3$ we compare on 31 equally spaced points in $[-5,5]$ with an ETDRK4 reference on $[-32,32)$ using 2048 points and a time step of $5\times10^{-4}$; evaluating the left and right reconstructions separately, without the automatic kernel switch, gives a maximum absolute difference of $2.25\times10^{-3}$ over these same nodes.
A separate conditioning scan at $x\in\{-3,0,3\}$ uses a right-sided rectangle-rule Marchenko matrix on 32 equally spaced nodes with spacing $10/32$ on the half-open interval $[0,10)$, a coarser diagnostic than the 127-node Simpson matrix used for the field. At $x=-3$, the $2$-norm condition numbers $\operatorname{cond}_2$ are $9.56$, $91.55$ and $2.32\times10^{4}$ at $t=0$, $0.3$ and $1$, respectively, illustrating the sensitivity of the right-sided representation away from its favorable region. Figure~\ref{fig:case4} shows the reconstructed field at $t=0.3$ and the initial reflection coefficient.

\subsubsection{Near-threshold shallow bound state}
\label{subsubsec:near-threshold}

\begin{figure}[htbp]\centering
\includegraphics[width=0.64\textwidth]{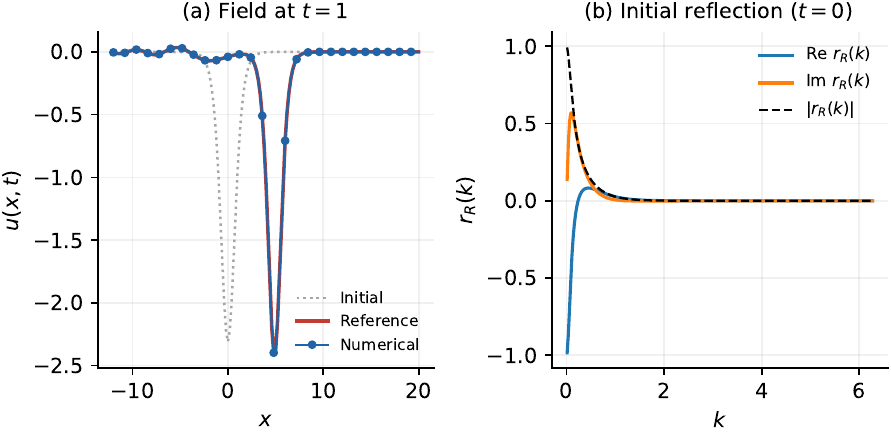}
\caption{Near-threshold shallow bound state ($\nu=1.1$) at $t=1$.
(a) IST reconstruction against the independent ETDRK4 reference, with the initial profile in gray dots; (b) real part, imaginary part and magnitude of $r_R(k,0)$.}
\label{fig:case5}\end{figure}

The P\"oschl--Teller profile
\begin{equation}
    u_0(x)=-\nu(\nu+1)\operatorname{sech}^2x
\end{equation}
with $\nu=1.1$ has exactly two bound states at $-(\nu-n)^2$, $n=0,1$, and the shallow one ($\kappa=0.1$) lies close to the continuum edge with a long tail, so the grid is retuned for this test.
The extracted bound-state parameters are $1.10001$ and $0.10008$, with absolute errors $1.1\times10^{-5}$ and $7.8\times10^{-5}$ against $1.1$ and $0.1$; a second calculation that keeps the 512-point LS spatial grid fixed and halves the spectral node count and the bound-state grid size changes them by at most $1.7\times10^{-4}$ in absolute value.
At $t=1$ we compare on 161 equally spaced points in $[-12,20]$. The ETDRK4 reference uses 2048 points on $[-64,64)$ and a time step of $10^{-3}$. Figure~\ref{fig:case5} shows this field comparison alongside the initial reflection coefficient.

\subsection{Tests of the four reductions to the standard KdV equation}
\label{sec:transform-check}

The four reduction tests use the same single- and two-soliton initial data, reference grids, bound-state grids and Marchenko quadrature as the first two rows of Table~\ref{tab:kdv-settings}. At each observation time listed in Table~\ref{tab:class-params}, we reconstruct on the reference nodes and map the resulting values and coordinates back to physical space; the reference curves in Appendix~\ref{app:class-waveforms} apply the same maps to the analytic solitons, so that the comparison tests the reconstruction at the mapped nodes, while the auxiliary checks in Table~\ref{tab:transform-check} test phase conventions, map identities and independent physical-coordinate solves.
The class-IV experiments use the test family $q_\eta(x)=1+\eta\tanh x$ ($|\eta|<1$), whose explicit coordinate (verifiable by $\chi'=1/q$) reads
\begin{equation}
  \chi(x) = \frac{x - \eta\log(\cosh x + \eta\sinh x)}{1-\eta^2}.
  \label{eq:chi-tanh-en}
\end{equation}
The class-IV initial field is sampled on 256 uniform physical nodes spanning the inverses of the first and last reference nodes, then interpolated by a cubic spline at the inverse images of the reference nodes; we show a single soliton with $\eta=0.9$ at $t=1$ and two solitons with $\eta=0.5$ at $t=2$, with a separate single-soliton run at $\eta=0.2$ and $t=1$ supplying the mild-distortion comparison. The initial resampling error is appreciable at $\eta=0.9$ but much smaller than the final field error at $\eta=0.2$.

The independent class-II and class-III PDE tests use the analytic one-soliton initial condition on $[-20,20)$: for class II the Fourier DOP853~\cite{dormand_1980_a} reference at $t=0.3$ uses 512 points and relative tolerance $10^{-10}$, while the class-III refinement at $t=0.15$ uses 128 and 256 points with relative tolerances $10^{-8}$ and $10^{-9}$, respectively; both are compared with the corresponding transformed analytic solutions.
As a separate manufactured-solution check of the unified equation, we map the analytic soliton with $\kappa=1$ and $x_0=-3$ using $q=1+0.3\tanh x$, $c=0.12$, $\delta=0.2$, $b=1+0.1\cos t$ and $g=1+0.2\sin t$; the residual at $t=0.6$ is evaluated on 31 equally spaced points in $[-3,3]$, with the derivatives approximated by seven-point centered stencils of equal spatial and temporal step size, and Table~\ref{tab:residual-ref} reports the maximum residual as the step size decreases.

\begin{table}[htbp]\centering\small
\caption{Unified-model physical-coordinate residual maxima at $t=0.6$ on $[-3,3]$.}
\label{tab:residual-ref}
\begin{tabular}{@{}lc@{}}\toprule
Step size & Maximum absolute residual \\\midrule
$0.04$ & $7.47\times10^{-4}$ \\
$0.02$ & $3.47\times10^{-5}$ \\
$0.01$ & $2.13\times10^{-6}$ \\
\bottomrule\end{tabular}
\end{table}

\begin{table}[htbp]\centering\footnotesize
\caption{Reduction maps and parameters used for the physical-coordinate waveforms. The last two columns give the observation times for the one- and two-soliton initial data, respectively.}
\label{tab:class-params}
\begin{tabular}{@{}lllcc@{}}\toprule
Class & Reduction map & Parameter choices & One soliton & Two solitons \\\midrule
I & $v=u(x,\tau_1)$ & $a=1+0.5\cos(2t)$, $\tau_1=t+0.25\sin(2t)$ & $2$ & $2.5$ \\
II & $v=u(x-d,\tau_2)/g$ & $g=1+0.3\sin t$, $d=0.4\sin t$, $\tau_2=t+0.2\sin t$ & $1.5$ & $2$ \\
III & $v=\sigma^2u(\sigma x,\tau_3)$ & $\sigma=\ee^{-0.3t}$, $\tau_3=(1-\ee^{-0.9t})/0.9$ & $1.5$ & $2$ \\
IV & $v=u(\chi(x),t)$ & $q_\eta(x)=1+\eta\tanh x$, Eq.~\eqref{eq:chi-tanh-en} & $1$ ($\eta=0.9$) & $2$ ($\eta=0.5$) \\
\bottomrule\end{tabular}\end{table}

\begin{table}[htbp]\centering\small
\caption{Auxiliary checks of the evolution and reduction maps. Each entry reports a maximum absolute discrepancy for the indicated test; multiple errors follow the order given in the middle column.}
\label{tab:transform-check}
\begin{tabular}{@{}>{\raggedright\arraybackslash}p{0.1\linewidth}>{\raggedright\arraybackslash}p{0.57\linewidth}>{\raggedright\arraybackslash}p{0.25\linewidth}@{}}\toprule
Test & Verification setup & Measured error \\\midrule
Evolution & Standard KdV radiation, ETDRK4 over $[-32,32)$ with 1024 points and step $10^{-3}$: forward to $0.3$ and back to zero & $2.53\times10^{-11}$ \\
Phase & Negative effective time $-0.4$; class-III frozen-label phase at $t=1.5$ with $\sigma=\ee^{-0.3t}$. Both use 256 spectral nodes. & $6.32\times10^{-11}$ / $1.30\times10^{-10}$ \\
II & Right and left reflection phase laws, Eq.~\eqref{eq:translation-contract}, for the radiation potential translated by $1.125$ on its LS grid & $6.68\times10^{-16}$ / $5.88\times10^{-16}$ \\
II & Independent physical-coordinate DOP853 solution versus the transformed one-soliton reference, at $t=0.3$ & $2.39\times10^{-14}$ \\
III & Co-scaling of the Marchenko kernel and weights (Remark~\ref{rem:scaling}): $\sigma=\ee^{-0.45}$, 64 reference nodes on $[0,10]$ & $2.78\times10^{-17}$ \\
III & Independent 256-point stretching-equation solution versus the transformed one-soliton reference, at $t=0.15$ & $8.81\times10^{-9}$ \\
IV & One-soliton initial resampling through $\chi$ at $\eta=0.9$ and $0.2$, with 256 physical samples and 256 reference nodes & $6.04\times10^{-3}$ / $1.46\times10^{-5}$ \\
\bottomrule\end{tabular}
\end{table}

\subsection{Discretization errors and sensitivity of the reconstruction}
\label{sec:resource-benchmarks}

This subsection tests the truncation, quadrature and conditioning error channels budgeted by Section~\ref{sec:complexity}, through resolution refinement of the radiation benchmark, reference-domain enlargement, tail matching, and Marchenko perturbation stability.

\subsubsection{Spatial, spectral and Marchenko grid refinement}

Table~\ref{tab:resolution} varies the LS spatial grid, spectral node count and Marchenko node count $d$ separately on the radiation benchmark. The first three sweeps share the same 41 output nodes and the ETDRK4 reference of Section~\ref{subsubsec:radiation}, while the fourth panel isolates class-IV initial resampling.

\begin{table}[htbp]
\centering\small
\caption{One-parameter grid refinements.
The first three panels report the maximum absolute reconstruction error at the output nodes in $[-5,5]$ at $t=0.3$ for the pure-radiation benchmark, while the fourth reports the initial spatial resampling error of the class-IV transformation at $\eta=0.9$ and $t=0$.}
\label{tab:resolution}

\begin{tabular}[t]{@{}rr@{}}
\multicolumn{2}{c}{LS spatial grid} \\
\toprule
$N$ & $E_{\infty,\mathrm{win}}$ \\
\midrule
128 & $1.52\times10^{-1}$ \\
256 & $1.86\times10^{-4}$ \\
512 & $9.17\times10^{-5}$ \\
\bottomrule
\end{tabular}
\qquad
\begin{tabular}[t]{@{}rr@{}}
\multicolumn{2}{c}{Spectral grid} \\
\toprule
$N_k$ & $E_{\infty,\mathrm{win}}$ \\
\midrule
128 & $3.64\times10^{-3}$ \\
256 & $8.44\times10^{-5}$ \\
512 & $4.14\times10^{-5}$ \\
\bottomrule
\end{tabular}
\qquad
\begin{tabular}[t]{@{}rr@{}}
\multicolumn{2}{c}{Marchenko quadrature} \\
\toprule
$d$ & $E_{\infty,\mathrm{win}}$ \\
\midrule
 31 & $1.13\times10^{-4}$ \\
 63 & $9.17\times10^{-5}$ \\
127 & $9.17\times10^{-5}$ \\
\bottomrule
\end{tabular}
\qquad
\begin{tabular}[t]{@{}rr@{}}
\multicolumn{2}{c}{Class-IV resampling} \\
\toprule
$N_{\rm phys}$ & $E_{\rm res}$ \\
\midrule
128 & $1.27\times10^{-1}$ \\
256 & $6.04\times10^{-3}$ \\
512 & $1.91\times10^{-4}$ \\
\bottomrule
\end{tabular}

\par\smallskip
\begin{minipage}{0.96\linewidth}
\footnotesize\raggedright
The LS interval is $[-24,24)$ and the Marchenko interval is $[0,20]$ in all three radiation sweeps.
The spatial sweep fixes $N_k=256$ using Eq.~\eqref{eq:kgrid} and $d=127$.
The spectral sweep fixes $N=512$ and $d=127$, sampling the band $[-8,8]$ at midpoint nodes.
The Marchenko sweep fixes $N=512$ and the same $N_k=256$ grid as the spatial sweep.
The class-IV sweep fixes 256 reference nodes in $[-12,12)$ for the single-soliton initial condition and varies the number $N_{\rm phys}$ of physical samples.
\end{minipage}
\end{table}

\subsubsection{Spectral-band sensitivity and spatial aliasing}

The following diagnostics use a separate ETDRK4 reference on $[-64,64)$ with 2048 points and time step $10^{-3}$, compared at $t=0.3$ on 31 equally spaced nodes in $[-5,5]$, where $h$ denotes the LS spatial spacing. With 128 LS spatial points in $[-24,24)$ and 128 spectral nodes, increasing the spectral half-band from 4 to 8 doubles the wavenumber spacing and increases the error from $5.93\times10^{-4}$ to $7.22\times10^{-2}$. The largest backscattering phase increment $2|k|h$ then exceeds $\pi$. Refining the spatial grid to 256 points at half-band 8 reduces the error to $3.67\times10^{-3}$, consistent with spatial aliasing contributing to the coarse-grid error.

\subsubsection{Marchenko endpoint and reference-domain checks}

In a separate joint endpoint-and-node test not listed in Table~\ref{tab:resolution}, the Marchenko endpoints $10$, $20$ and $30$ are paired with $63$, $127$ and $255$ nodes, respectively, giving errors of $1.63\times10^{-3}$, $1.58\times10^{-4}$ and $1.59\times10^{-4}$ at $N=N_k=256$; enlarging the LS half-domain from 12 to 24 and 36 while retaining spacing $h=0.1875$ and the same spectral grid has little effect on this localized potential.

\subsubsection{Domain truncation in the KdV reference solver}

We compare periodic ETDRK4 reference solutions on radiation domains with half-lengths 32, 48, 64 and 96, using 1024, 1536, 2048 and 3072 points, respectively, so that the spatial spacing stays at $0.0625$ and the time step at $10^{-3}$; the differences in Table~\ref{tab:domain-ref} are evaluated at $t=0.3$ on the same 31 observation nodes in $[-5,5]$. Half-length 32 is the main radiation reference setting, while the independent diagnostics above use half-length 64.

\begin{table}[htbp]\centering\small
\caption{Maximum window differences between radiation reference solutions on successively enlarged periodic domains.}
\label{tab:domain-ref}
\begin{tabular}{@{}lc@{}}\toprule
Half-lengths & Window difference \\\midrule
48 vs.\ 32 & $1.06\times10^{-5}$ \\
64 vs.\ 48 & $2.91\times10^{-7}$ \\
96 vs.\ 64 & $1.96\times10^{-8}$ \\
\bottomrule\end{tabular}
\end{table}

\subsubsection{Bound-state tail matching}

We test tail matching on the shallow one-soliton potential of Eq.~\eqref{eq:case1} with $\kappa=0.4$ and $x_0=-2$, sampled on 512 and 1024 points in $[-30,30]$, where the lowest eigenpair of the three-point Hamiltonian gives $\widehat\kappa$ and the Euclidean-normalized grid amplitudes $a_m$. At the grid nodes nearest $x=12$, $15$ and $18$, we multiply $|a_m|/\sqrt h$ by either $\ee^{\widehat\kappa x_m}$ or $\ee^{\gamma_h(\widehat\kappa)x_m}$, with $\gamma_h$ given by Eq.~\eqref{eq:discrete-tail}; the two tail estimates are compared with the same analytic right norming constant, and Table~\ref{tab:tail-matching} reports $|\widehat\kappa-\kappa|$ and the largest relative norming-constant error across the three nodes for each exponent.

\begin{table}[htbp]\centering\small
\caption{Tail matching for a shallow soliton ($\kappa=0.4$, $x_0=-2$). The last two columns are maximum relative errors in the same analytic right norming constant, using the continuum and discrete decay exponents, respectively.}
\label{tab:tail-matching}
\begin{tabular}{@{}rccc@{}}\toprule
Grid points & $|\widehat\kappa-\kappa|$ & Continuum exponent & Discrete exponent \\\midrule
512 & $1.72\times10^{-5}$ & $2.96\times10^{-4}$ & $3.67\times10^{-4}$ \\
1024 & $4.28\times10^{-6}$ & $5.46\times10^{-5}$ & $1.39\times10^{-4}$ \\
\bottomrule\end{tabular}
\end{table}

\subsubsection{Marchenko perturbation stability}

For the Marchenko perturbation test, we set $x_q=0$ and $F(s)=0.01\,\ee^{-s}$ and solve $A_q\mathbf K_q=-\mathbf F_q$ on seven Simpson nodes $y_p=0.2p$, $p=0,\dots,6$, with $A_q=I+\widehat F_qD$, $(\widehat F_q)_{pr}=F(y_p+y_r)$ and $(\mathbf F_q)_p=F(y_p)$. A single uniformly distributed perturbation sequence $\xi_j\in[-e_F,e_F]$, with $e_F=10^{-5}$ and random seed 147, is applied to the kernel samples, so that $(\Delta\widehat F_q)_{pr}=\xi_{p+r}$ and $(\Delta\mathbf F_q)_p=\xi_p$ use the same samples for the matrix and the right-hand side.
For this realization, the measured change $\|\widetilde{\mathbf K}_q-\mathbf K_q\|_\infty=9.75\times10^{-6}$ lies below the bound $E_{K,q}^{\rm data}=1.02\times10^{-5}$ of Eq.~\eqref{eq:glm-finite-perturbation}, with $W=1.2$ and $\rho_q=\|A_q^{-1}\|_\infty$.

\subsection{Discussion}
\label{sec:num-discussion}

The small-scale circuit tests verify the differentiated readout against the same finite-grid equations, and the five standard KdV cases then confirm the finite-grid reconstruction accuracy across the spectral regimes of the whole-line problem, from reflectionless solitons through pure radiation to mixed and near-threshold spectra.
The radiation and mixed cases are the discriminating ones: they carry nonzero complex reflection phases, so the reference-interference readout is exercised in a regime that reflectionless soliton data do not probe, and the reconstruction matches the independent ETDRK4 reference on the reported windows.

The mixed case additionally illustrates the conditioning of the inverse Marchenko problem: its right-sided condition number grows to $2.32\times10^{4}$ at $x=-3$, away from the favorable reconstruction region, where the one-sided representation can become costly. The four subclasses are verified at the mapped nodes, as Table~\ref{tab:transform-check} confirms. Two caveats matter for reading their errors: in classes II and III the amplitude factors $1/g$ and $\sigma^2$ scale the numerical and exact values alike at matched reference nodes, so a smaller absolute error does not by itself indicate a more accurate kernel; and in class IV the accuracy is limited by the initial sampling quality.

The grid, domain, tail and perturbation diagnostics of Section~\ref{sec:resource-benchmarks} provide empirical support for these error channels, separating the spatial, spectral, Marchenko and resampling errors, diagnosing the coarse spatial outlier as aliasing, and confirming the Marchenko perturbation bound of Lemma~\ref{lem:glm-stability}.

\section{Conclusion}
\label{sec:conclusion}

We present a unified quantum framework for solving the standard KdV equation and four reducible variable-coefficient subclasses via inverse scattering.
We detail the reduction map and the block encodings and circuits implementing the LS inversion, spectral evolution, and the two Marchenko solves.
We establish a finite-grid error bound, account for the resources needed to reconstruct classical field values at prescribed grid points, and discuss the conditional quantum advantage of the framework.

Numerical experiments, comprising small-scale component and QPE tests, an LS--Marchenko closed loop with sampling and phase-rounding checks, five larger standard KdV cases, reduction-map tests, and grid and stability diagnostics, agree closely with analytic and independent reference solutions, validating the effectiveness of the framework.
In addition, these experiments form a two-level verification chain: the component and closed-loop tests reach a maximum field error of $1.71\times10^{-9}$ at QSVT polynomial degree 63, while the five standard KdV cases retain window errors below $4.8\times10^{-3}$ across reflectionless, radiative, mixed and near-threshold settings.

Nevertheless, several inherent limitations merit further improvement.
First, the tabulated construction carries a linear data-loading cost and lacks fault-tolerant arithmetic synthesis, so the implementation is validated only in statevector simulation.
Second, the continuum truncation and QPE branches rely on tail, spectral-gap and trial-overlap promises, and the speedup remains conditional on the refinement regime and worst-case encoding ratios.
Third, the present numerical realization is not fully end-to-end: classical bound-state extraction, scattering-data loading, kernel assembly and classical field readout remain, with per-time readout and the $\Omega(N_o)$ output cost.

To address these limitations and further advance the framework, future research directions will focus on:
(1) fault-tolerant arithmetic synthesis and coherent data loading to reduce the tabulated loading overhead;
(2) rigorous continuum truncation bounds and relaxed bound-state promises, covering the tail, gap and trial-overlap assumptions; and
(3) an end-to-end realization with quantum bound-state extraction, coherent kernel assembly and lower-cost readout.
Complementary work should compare the resulting implementation with stronger classical baselines and extend the scattering interface to other integrable systems.

\appendix

\section{QSVT inversion and fixed-wavenumber resource estimates}
\label{app:quantum-verification}

\subsection{The QSVT inverse polynomial and the adjoint-oriented transform}
\label{app:qsvt-inverse}

To invert an invertible matrix $\mathcal A=V\Sigma W^\dagger$, we apply the transformation with the adjoint orientation, yielding $\mathcal A^{-1}=W\Sigma^{-1}V^\dagger$.
On the singular-value interval $[s_D/\alpha_A,1]$, we approximate $\beta_D\mathcal A^{-1}$ by an odd inverse polynomial with $\beta_D=c_Ds_D$ and fixed $0<c_D<1$. A standard bounded inverse approximation then costs $O\bigl((\alpha_A/s_D)\log(1/\varepsilon_{\rm inv})\bigr)$ encoding queries to reach accuracy $\varepsilon_{\rm inv}$~\cite{gilyen_2019_quantum}.
Concretely, we interpolate the smooth odd inverse target of Ref.~\cite{childs_2017_quantum},
\begin{equation}
 g(x)=\frac{\delta}{2}\,\frac{1-\ee^{-\beta_{\rm sm}(x/\delta)^2}}{x},
 \label{eq:test-inverse-polynomial}
\end{equation}
with $\delta=s_D/\alpha_A$ and smoothing parameter $\beta_{\rm sm}>0$ controlling the cutoff sharpness. On $[\delta,1]$, the target approximates $(\delta/2)\,x^{-1}$ with relative error $\ee^{-\beta_{\rm sm}(x/\delta)^2}\le \ee^{-\beta_{\rm sm}}$. Near the origin, $g(x)=(\beta_{\rm sm}/(2\delta))\,x+O(x^3)$; hence $g(0)=0$ and $g$ is odd and smooth on $[-1,1]$.
We Chebyshev-interpolate the target at the chosen odd degree and rescale by the coefficient $\ell_1$ norm $s_{\max}$, so that $c_D=1/(2s_{\max})$.

\subsection{The explicit-unitary QSVT implementation}
\label{app:component-verification}
\begin{figure}[htbp]\centering
\includegraphics[width=0.8\linewidth]{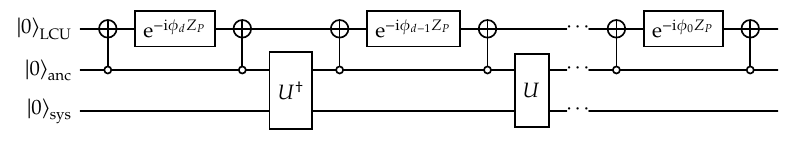}
\caption{Quantum circuit of the projected QSVT sequence $Q_{\boldsymbol\phi}$ of Eq.~\eqref{eq:projected-qsvt-circuit}.}
\label{fig:qsvt-circuit}
\end{figure}

The explicit-unitary construction block-encodes the test matrix $A$ with scale $\alpha$ by the exact unitary dilation~\cite{gilyen_2019_quantum}
\begin{equation}
 B_A=\begin{pmatrix}
 A/\alpha & \sqrt{I-AA^\dagger/\alpha^2}\\ \sqrt{I-A^\dagger A/\alpha^2}&-A^\dagger/\alpha
 \end{pmatrix},\qquad \alpha\ge\|A\|_2.
 \label{eq:dilation}
\end{equation}
whose $(0,0)$ block is $A/\alpha$. On this encoding, the inverse is realized by the bounded odd near-optimal polynomial $p$ obtained by interpolating and rescaling the target in Eq.~\eqref{eq:test-inverse-polynomial}, so that the success block carries the scaled inverse $\beta A^{-1}$ with $\beta=\delta\alpha/(2s_{\max})$ (i.e. $\beta_D=c_Ds_D$).
The signal phases are synthesized by a palindromic-symmetry-constrained least-squares fit~\cite{chao_2020_finding}, exploiting that the odd inverse target admits palindromic phases $\phi_j=\phi_{d-j}$, and are applied through alternating signal operators $B_A^\dagger,B_A$ interleaved with projected phase rotations.
When the same inversion is carried out on the product/LCU encoding of the full interface rather than on this idealized exact dilation, the block-encoding is a product/LCU unitary $U$ whose success is flagged by the projector $P=|0\cdots0\rangle\langle0\cdots0|_{\rm anc}\otimes I_{\rm sys}$ onto the ancilla-zero subspace.
Writing $Z_P=2P-I$, the projected QSVT sequence of odd degree $d$ is
\begin{equation}
 Q_{\boldsymbol\phi}=\ee^{\ii\phi_0Z_P}U^\dagger
 \ee^{\ii\phi_1Z_P}U \ee^{\ii\phi_2Z_P}\cdots U^\dagger \ee^{\ii\phi_dZ_P},
 \label{eq:projected-qsvt-circuit}
\end{equation}
illustrated in Fig.~\ref{fig:qsvt-circuit}. Here each $\ee^{\ii\phi_jZ_P}$ is a ``projected'' rotation, acting within the success-flagged subspace via the $Z_P$ reflection, which is realized by controlling on all ancilla flags jointly so that $Z_P$ reflects the whole flagged subspace; the alternating signal $U^\dagger,U$ realizes the odd inverse polynomial on the singular values.
The two circuits $Q_{\boldsymbol\phi}$ and $Q_{-\boldsymbol\phi}$ are then averaged with one LCU ancilla~\cite{berry_2015_hamiltonian}, giving the real inverse polynomial with the correct singular-vector orientation of Section~\ref{app:qsvt-inverse}.

\subsection{Gate and measurement counts for a fixed wavenumber}
\label{app:gate-instances}

Table~\ref{tab:resources} instantiates the quantum-resource accounting of Theorem~\ref{thm:quantum-complexity} for the LS encoding of Proposition~\ref{prop:ls-encoding} on the weak scattering potential in Eq.~\eqref{eq:test-closedloop}, using $N=8,16,32$ space points on $[-3,3)$ at fixed positive $k=0.4$.
Its QSVT stage uses the degree-31 bounded inverse polynomial of Section~\ref{app:qsvt-inverse}, with inverse-amplitude scale $\beta=s_D/(2s_{\max})$ and rescaling factor $s_{\max}\approx3.2$; the two phase branches of Section~\ref{app:component-verification} then use at most 62 controlled encoding/adjoint queries per reference shot, each carrying two Fourier transforms and the rotations encoding the circulant eigenvalues.
The remaining rows concern readout: the Hoeffding counts attain complex reflection sampling error $10^{-3}$ with failure probability at most $0.001$ for each real/imaginary probability, with polynomial and compilation errors requiring additional budget. Two probabilities are measured per spectral point, with a global failure budget dividing further across points. The table uses direct shot sampling and therefore reports the cost of reading out one right reflection coefficient; the per-$N$ logical qubits, $\alpha_A/s_D$, value entries and Hoeffding shots follow.

\begin{table}[htbp]\centering\small
\caption{Fixed-index reflection resource instances at $k=0.4$ on the weak closed-loop potential of Eq.~\eqref{eq:test-closedloop}. Logical qubits include the two-branch polynomial LCU, potential overlap and reference control; the tabulated gates apply stored value rotations and allocate no quantum arithmetic work registers.}
\label{tab:resources}
\begin{tabular}{@{}rrrrr@{}}\toprule
$N$ & Logical qubits & $\alpha_A/s_D$ & Value entries & Hoeffding shots \\\midrule
8 & 10 & 1.106 & 24 & 4349323 \\
16 & 11 & 1.108 & 48 & 4350787 \\
32 & 12 & 1.111 & 96 & 4563107 \\
\bottomrule\end{tabular}\end{table}

\section{Assessment of quantum advantage against stronger classical baselines}
\label{app:stronger-classical}

Section~\ref{subsec:quantum speedup} compared the quantum pipeline with the dense classical reference. Repeating the comparison against stronger classical methods makes the accounting less favorable: for the direct scattering, the stationary Schr\"odinger equation can be integrated as a Jost ordinary differential equation at each of the $N_k$ spectral nodes, at $O(N)$ per node and hence $O(N_kN)$ in total.
For the inverse stage, the low-rank reduction is available only for reflectionless data $r\equiv0$: a Marchenko system with $N_s$ bound states reduces by its low-rank structure~\cite{ablowitz_1981_solitons} to an $N_s$-dimensional system at $O(N_oN_s^3)$.
Their combined classical cost in this reflectionless case is
\begin{equation}
 C_{\rm cc}^{\rm strong}=O(N_kN)+O(N_oN_s^3),
 \label{eq:cc-strong}
\end{equation}
and the ratio to the quantum accounting of Theorem~\ref{thm:quantum-complexity} is
\begin{equation}
 \mathcal S_{\rm strong}=\frac{C_{\rm cc}^{\rm strong}}{C_{\rm qc}}
 =O\!\left(
 \frac{N_kN+N_oN_s^3}
 {N_kN\,(\alpha_A/s_D)\log(1/\varepsilon_{{\rm inv},D})\max\{1,R/\varepsilon_r\}
 +N_o\,N_G\,(\alpha_G/s_G)\log(1/\varepsilon_{{\rm inv},G})\max\{1,R^L/\eta_L\}}
 \right).
 \label{eq:speedup-strong}
\end{equation}
The dense reference's polynomial advantage therefore disappears: the direct and inverse parts reduce to
\begin{equation}
 \mathcal S_{\rm strong}^{\rm dir}=O\bigl(\frac{s_D}{\alpha_A}\frac{\min\{1,\varepsilon_r/R\}}{\log(1/\varepsilon_{{\rm inv},D})}\bigr),
 \qquad
 \mathcal S_{\rm strong}^{\rm inv}=O\bigl(\frac{N_s^3}{N_G}\frac{s_G}{\alpha_G}\frac{\min\{1,\eta_L/R^L\}}{\log(1/\varepsilon_{{\rm inv},G})}\bigr),
 \label{eq:speedup-strong-parts}
\end{equation}
so no asymptotic speedup is established against the strongest reflectionless-case classical methods.
For general radiative data, the continuum part does not admit this finite-rank reduction.
A dense Marchenko solve costs $O(N_oN_G^3)$, while a Hankel FFT-based iterative solve costs $O(N_oM_{\rm iter}N_G\log N_G)$, with $M_{\rm iter}$ depending on conditioning and target accuracy.
The displayed low-rank ratio therefore applies only to the reflectionless case.

These baselines are themselves accurate, as the field errors of Tables~\ref{tab:baseline-direct} and \ref{tab:baseline-inverse} show.
The direct-scattering baseline is tested on the radiation case of Section~\ref{subsubsec:radiation}, which exercises the continuous spectrum; because the rank-one Marchenko reduction applies only to reflectionless data, the inverse-scattering baseline is instead tested on the one-soliton case of Section~\ref{subsubsec:single-soliton}.

\begin{table}[htbp]\centering\small
\begin{minipage}[t]{0.36\textwidth}\centering
\caption{Direct-scattering solvers for the radiation without bound states of
Section~\ref{subsubsec:radiation}, with 128 spectral nodes.}
\label{tab:baseline-direct}
\begin{tabular}{@{}lc@{}}\toprule
Method & Field error \\\midrule
Dense LS solve ($N=256$) & $2.30\times10^{-4}$ \\
Jost ODE integration & $1.12\times10^{-4}$ \\
\bottomrule\end{tabular}
\end{minipage}\hfill
\begin{minipage}[t]{0.6\textwidth}\centering
\caption{Inverse-scattering solvers on the one-soliton case of Section~\ref{subsubsec:single-soliton}, at $t=0.8$; Marchenko interval $[0,10]$, 127 Marchenko nodes, 61 output points.
Both rows solve the same 127-node Simpson Marchenko system; the rank-one row uses the Sherman--Morrison formula. Their maximum mutual difference is $7.94\times10^{-14}$.}
\label{tab:baseline-inverse}
\begin{tabular}{@{}lc@{}}\toprule
Method & Field error \\\midrule
Dense Marchenko solve & $8.33\times10^{-6}$ \\
Rank-one Marchenko solve & $8.33\times10^{-6}$ \\
\bottomrule\end{tabular}
\end{minipage}
\end{table}

\section{Waveform comparisons of the four variable-coefficient classes}
\label{app:class-waveforms}

\begin{figure}[htbp]\centering
\includegraphics[width=0.64\textwidth]{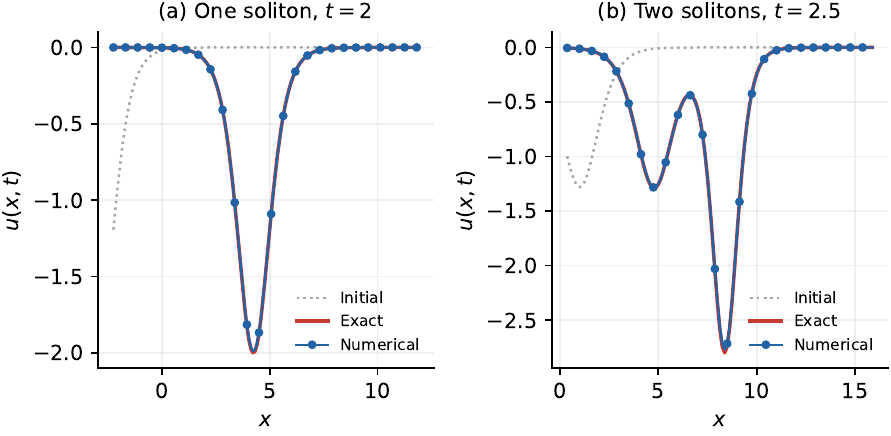}
\caption{Class I waveforms for the physical field $v(x,t)$. (a) One soliton at $t=2$ with
effective time $\tau_1=1.8108$; (b) two solitons at $t=2.5$ with effective time
$\tau_1=2.2603$.}
\label{fig:class1}\end{figure}
\begin{figure}[htbp]\centering
\includegraphics[width=0.64\textwidth]{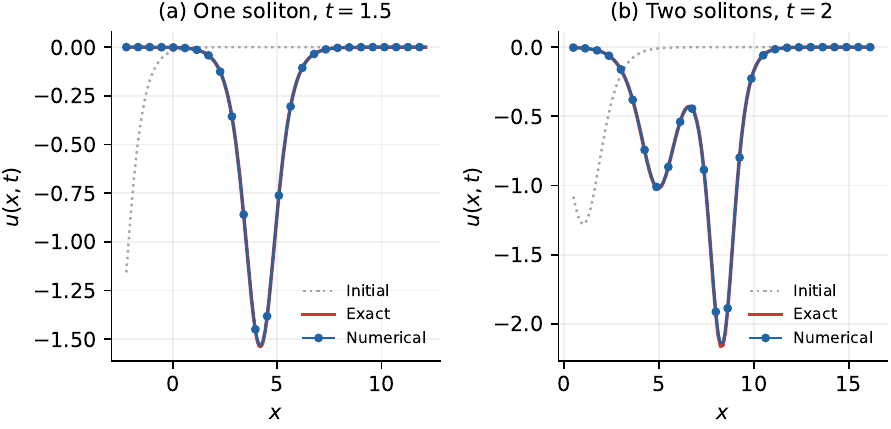}
\caption{Class II waveforms for the physical field $v(x,t)$, including translation and amplitude
rescaling. (a) One soliton at $t=1.5$; (b) two solitons at $t=2$. The gray dotted curve is the
initial field $v(x,0)$.}
\label{fig:class2}\end{figure}
\begin{figure}[htbp]\centering
\includegraphics[width=0.64\textwidth]{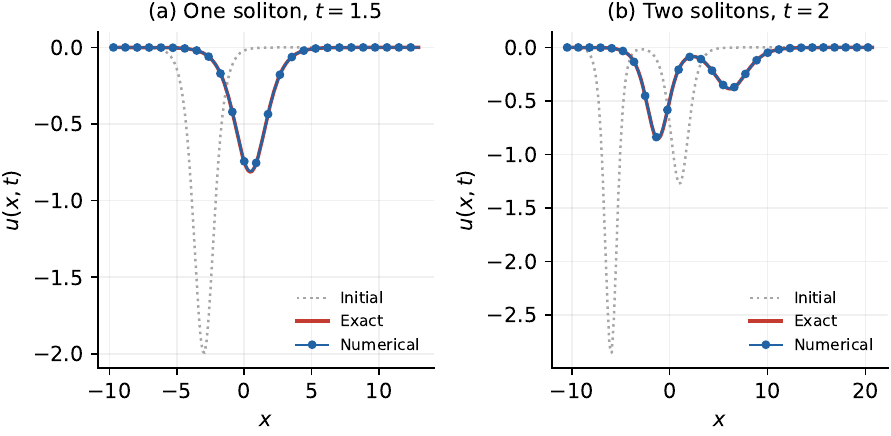}
\caption{Class III waveforms for the physical field $v(x,t)$; its width scales by $1/\sigma$.
(a) One soliton at $t=1.5$; (b) two solitons at $t=2$, shown with the initial field
$v(x,0)$.}
\label{fig:class3}\end{figure}
\begin{figure}[htbp]\centering
\includegraphics[width=0.64\textwidth]{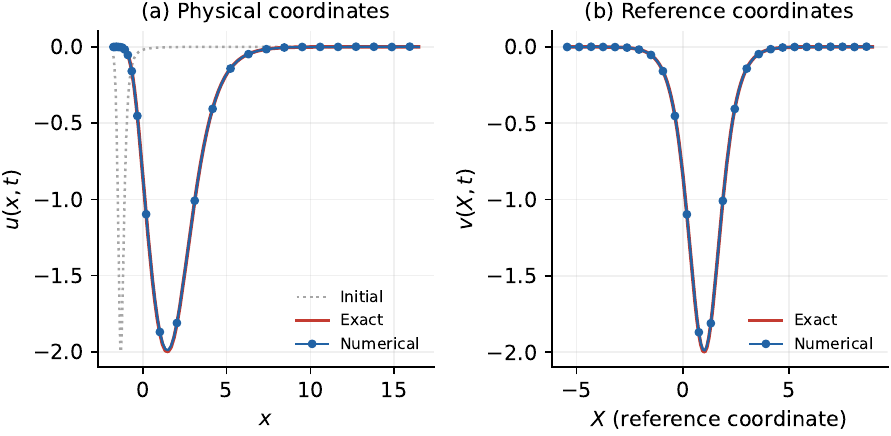}
\caption{Class IV, one soliton at $t=1$, $\eta=0.9$. (a) Physical field $v(x,t)$;
(b) reference field $u(X,t)$. Both panels show the same computed data, not two
independent solves.}
\label{fig:class4-1sol}\end{figure}
\begin{figure}[htbp]\centering
\includegraphics[width=0.64\textwidth]{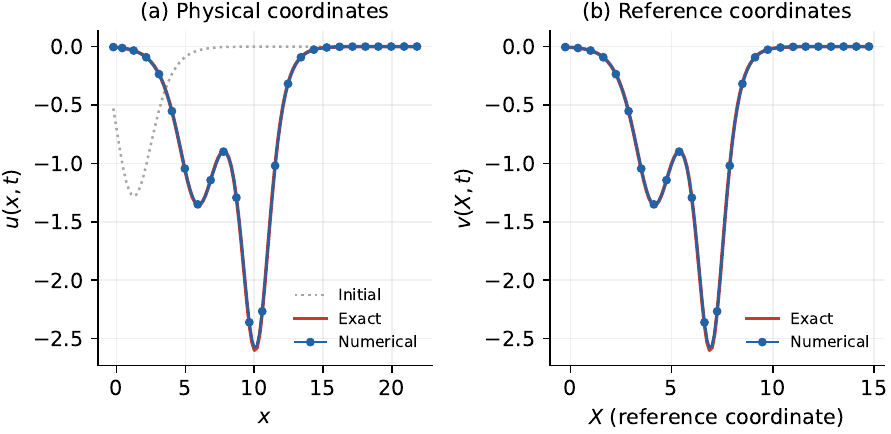}
\caption{Class IV, two solitons at $t=2$, $\eta=0.5$. (a) Physical field $v(x,t)$;
(b) reference field $u(X,t)$. The gray dotted curve in panel (a) is the initial field
$v(x,0)$ in the displayed window.}
\label{fig:class4-2sol}\end{figure}

\bibliographystyle{unsrt}
\bibliography{reference}

\end{document}